\pdfoutput=1
\documentclass[10pt,journal,compsoc]{IEEEtran}

\usepackage{amsmath,amssymb}
\usepackage{graphicx}
\usepackage{booktabs}
\usepackage{placeins}
\makeatletter
\let\mainCombinedFloats\@combinedblfloats
\usepackage{stfloats}
\let\suppCombinedFloats\@combinedblfloats
\let\@combinedblfloats\mainCombinedFloats
\makeatother
\usepackage{multirow}
\usepackage[nocompress]{cite}
\let\citep\cite
\usepackage[table]{xcolor}
\definecolor{CitationBlue}{HTML}{0080AC}
\definecolor{colorNCRNET}{RGB}{198,51,97}
\definecolor{colorET}{RGB}{101,209,248}
\definecolor{colorEdema}{RGB}{235,185,63}
\definecolor{colorRC}{RGB}{88,170,114}
\DeclareRobustCommand{\legendsquare}[1]{%
  \textcolor{#1}{\rule{2ex}{2ex}}%
}
\usepackage{hyperref}
\hypersetup{colorlinks=true,allcolors=black,citecolor=CitationBlue,
  linkcolor=CitationBlue,urlcolor=CitationBlue}

\begin{document}

\title{UniME-V2: Unlocking the Potential of Two-Stage Heterogeneous Learning for Brain Tumor Segmentation with Missing Modalities}

\author{Peibo~Song, Jinshuo~Zhang, Xiaotian~Xue, Zihao~Wang, Jinhua~Liu,
  Shujun~Fu, Jun~Liu, Fangxun~Bao, and~Si~Yong~Yeo%
  \IEEEcompsocitemizethanks{%
    \IEEEcompsocthanksitem Peibo Song, Jinshuo Zhang, Zihao Wang, Shujun Fu, and Fangxun Bao are with the School of Mathematics, Shandong University, 250100, China (e-mail: peibosong@mail.sdu.edu.cn; fxbao@sdu.edu.cn).
    \IEEEcompsocthanksitem Peibo Song, Jinshuo Zhang, Zihao Wang, Jinhua Liu, and Si Yong Yeo are with the Medical Vision and AI Technologies Laboratory and the Lee Kong Chian School of Medicine, Nanyang Technological University, Singapore~308232.
    \IEEEcompsocthanksitem Xiaotian Xue is with the Graduate School of Frontier Sciences, The University of Tokyo, Kashiwa, Chiba 277-8562, Japan.
    \IEEEcompsocthanksitem Jinhua Liu is with the School of Rehabilitation Sciences and Engineering, University of Health and Rehabilitation Sciences, \mbox{266113, China.}
    \IEEEcompsocthanksitem Jun Liu is with the School of Computing and Communications, Lancaster University, Lancaster LA1 4WA, United Kingdom.
    \IEEEcompsocthanksitem Si Yong Yeo is also with the Centre of AI in Medicine, Nanyang Technological University, Singapore 639798 (e-mail: siyong.yeo@ntu.edu.sg).}%
  \thanks{
    This paper is an extension of our CVPR 2026 paper~\citep{song2026uni}. \\
    Corresponding authors: Fangxun Bao and Si Yong Yeo.
  }}

\markboth{}{}

\IEEEtitleabstractindextext{%
  \begin{abstract}
    Accurate brain tumor segmentation from multimodal magnetic resonance imaging  requires modeling cross-modal complementarity while exploiting modality-specific information. In clinical practice, however, one or more modalities are often unavailable, degrading performance and motivating incomplete modality learning. Our previous work, UniME, exemplifies two-stage heterogeneous learning by pretraining a unified Vision Transformer encoder before adding modality-specific convolutional encoders. Despite its empirical success, the mechanism behind this framework remains unclear, as training the same hybrid architecture from scratch notably underperforms UniME. In this paper, we propose and empirically examine a shortcut hypothesis: when trained from scratch, modality-specific skip connections allow the decoder to bypass the unified encoder, reducing its role in representation learning. Our analyses support this view, showing that under two-stage training, the unified encoder drives segmentation, whereas the modality-specific encoders serve mainly for fine-grained refinement. Building on this insight, we reposition unified representation learning at the core and introduce the UniME-V2 family, integrating multi-stream cross-modal modeling, pre-decoding feature enrichment, and continued representation learning during fine-tuning. Moreover, we scale UniME-V2 to four sizes and extensively evaluate it across diverse clinical settings, including treatment stages, tumor types, and patient populations, demonstrating its effectiveness with a favorable accuracy-complexity trade-off. The code is available at \href{https://github.com/Hooorace-S/UniME-V2}{https://github.com/Hooorace-S/UniME-V2}.
  \end{abstract}

  \begin{IEEEkeywords}
    Incomplete modality learning, medical image analysis, representation learning, two-stage heterogeneous learning.
  \end{IEEEkeywords}}

\maketitle
\IEEEdisplaynontitleabstractindextext
\IEEEpeerreviewmaketitle

\section{Introduction}
\label{sec:introduction}
Accurate brain tumor segmentation from multimodal magnetic resonance imaging (MRI) is important for diagnosis, treatment planning, response assessment, and prognosis~\citep{bakas2018identifying, niyazi2023estro, wen2023rano, karschnia2025development}. Different MRI modalities provide complementary information, and their combination offers a more complete view of brain tissue and tumor structures~\citep{wen2020glioblastoma}. For example, in gliomas, disruption of the blood-brain barrier allows contrast agent to enter the tumor tissue, making the enhancing tumor component appear bright on contrast-enhanced T1-weighted (T1ce) images~\citep{boxerman2020consensus}. Fluid-attenuated inversion recovery (FLAIR) suppresses the signal from cerebrospinal fluid, helping to reveal edema and nonenhancing tumor tissue~\citep{ellingson2015consensus}. Therefore, accurate brain tumor segmentation depends on both modeling cross-modal complementarity and exploiting modality-specific information.

\begin{figure*}[t]
    \centering
    \includegraphics[width=0.95\linewidth]{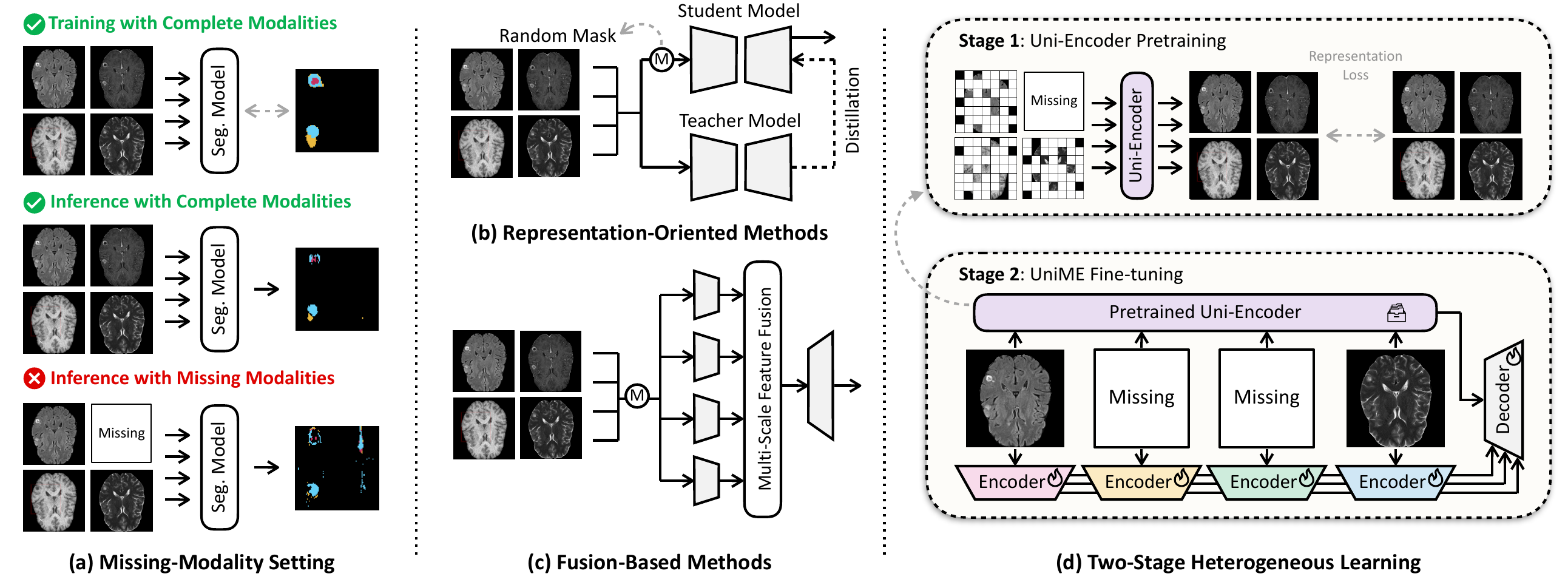}
    \caption{\textbf{(a) Segmentation with missing MRI modalities.} Different colors indicate different tumor regions, and ``Missing'' denotes the unavailable modalities. \textbf{(b) Representation-oriented methods.} Knowledge learned from complete modalities guides representation learning from incomplete inputs. \textbf{(c) Fusion-based methods.} Features from available modalities are extracted separately and fused for segmentation. \textbf{(d) Two-stage heterogeneous learning framework.} It separates representation learning from task-specific modeling in both architecture design and the training stages. \raisebox{-0.18em}{\includegraphics[height=1em]{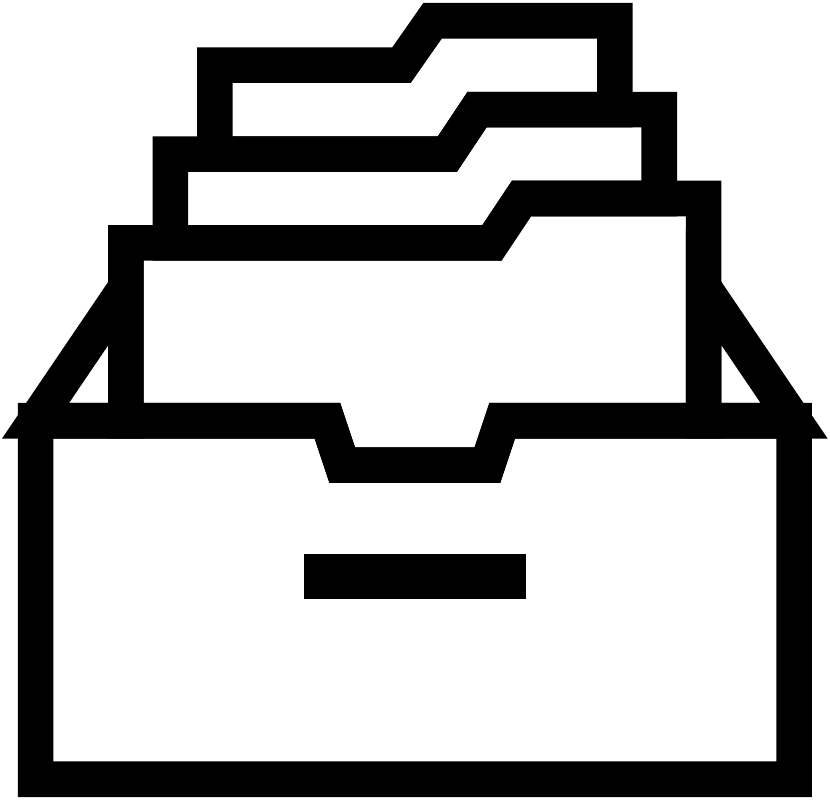}} marks modules initialized from pretrained weights, whereas \raisebox{-0.18em}{\includegraphics[height=1em]{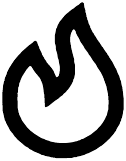}} indicates modules trained from scratch.}
    \label{fig:background}
\end{figure*}

In clinical practice, however, one or more MRI modalities are often unavailable because of patient-related factors, scanner limitations, or resource constraints~\citep{krupa2015artifacts, ruffle2023brain}. For example, T1ce imaging may be omitted in patients with a history of severe reactions to gadolinium-based contrast agents~\citep{van2025hypersensitivity}, while conventional T2-weighted imaging may be replaced by FLAIR to reduce scan time~\citep{essig2012mr}. As shown in Fig.~\ref{fig:background}(a), models trained on complete multimodal inputs can suffer performance degradation when presented with incomplete inputs at inference~\citep{eijgelaar2020robust}. This mismatch between training and inference has motivated recent efforts in \textit{incomplete modality learning}, which aims to train a single model for robust segmentation directly from any combination of available modalities~\citep{havaei2016hemis, dorent2019hetero, wang2021acn, zhang2022mmformer, liu2023m3ae, zhang2025incomplete}.

Recent methods for incomplete modality learning follow two main directions. \textit{(i) Representation-oriented methods} align representations from incomplete inputs with those learned from complete multimodal inputs~\citep{wang2021acn, azad2022smu, liu2023m3ae, zhu2025bridging, li2025simmlm, zhu2026no}. As illustrated in Fig.~\ref{fig:background}(b), these methods typically use a single encoder-decoder backbone with distillation objectives that transfer knowledge from complete modalities or encourage representation consistency across modality subsets. \textit{(ii) Fusion-based methods} use separate encoders to extract features from each modality and combine them through dedicated fusion modules~\citep{havaei2016hemis, ding2021rfnet, zhang2022mmformer, shi2023mftrans, zhang2025incomplete, zhang2025m}. During training, modality-specific features are randomly masked to improve robustness across different modality combinations, as shown in Fig.~\ref{fig:background}(c).

The two paradigms have complementary strengths. Representation-oriented methods learn a unified representation across modalities, but often lack explicit designs for modality-specific modeling. By contrast, fusion-based methods preserve modality-specific features through separate encoders and rely on fusion modules to combine them. However, computational constraints often restrict these modules to limited scales or a few layers, making it difficult to fully model cross-modal complementarity. To combine both strengths, our previous work introduced \textbf{UniME}~\citep{song2026uni}. It first pretrains a unified Vision Transformer (ViT) encoder (i.e., Uni-Encoder) and then adds modality-specific convolutional neural network (CNN) encoders (i.e., Multi-Encoders) for fine-grained segmentation. More broadly, this design exemplifies \textbf{two-stage heterogeneous learning}, a framework that separates representation learning from task-specific modeling in both architectural design and training stages, as shown in Fig.~\ref{fig:background}(d).

Despite the empirical success of UniME, there remains limited understanding of the mechanism behind two-stage heterogeneous learning. An intuitive explanation is architectural complementarity: the Uni-Encoder models global cross-modal relationships, while the Multi-Encoders capture fine-grained structures from each MRI modality. However, this explanation cannot account for why the same hybrid architecture trained from scratch notably underperforms UniME~\citep{song2026uni}. Understanding the mechanism underlying this performance gap is crucial for unlocking the potential of this framework, as it determines how representation learning and task-specific modeling should be unified across stages.

To this end, we propose a shortcut hypothesis: when the hybrid network is trained from scratch, the modality-specific encoders and their skip connections provide a shortcut for information flow, reducing the ViT encoder's responsibility for representation learning~\citep{wald2025primus, song2026structure}. In other words, multi-scale features from the modality-specific encoders can directly reach the decoder through skip connections, and the network can reduce the loss even when the Uni-Encoder has not learned a strong unified representation.

\begin{figure}[t]
    \centering
    \includegraphics[width=1.0\linewidth]{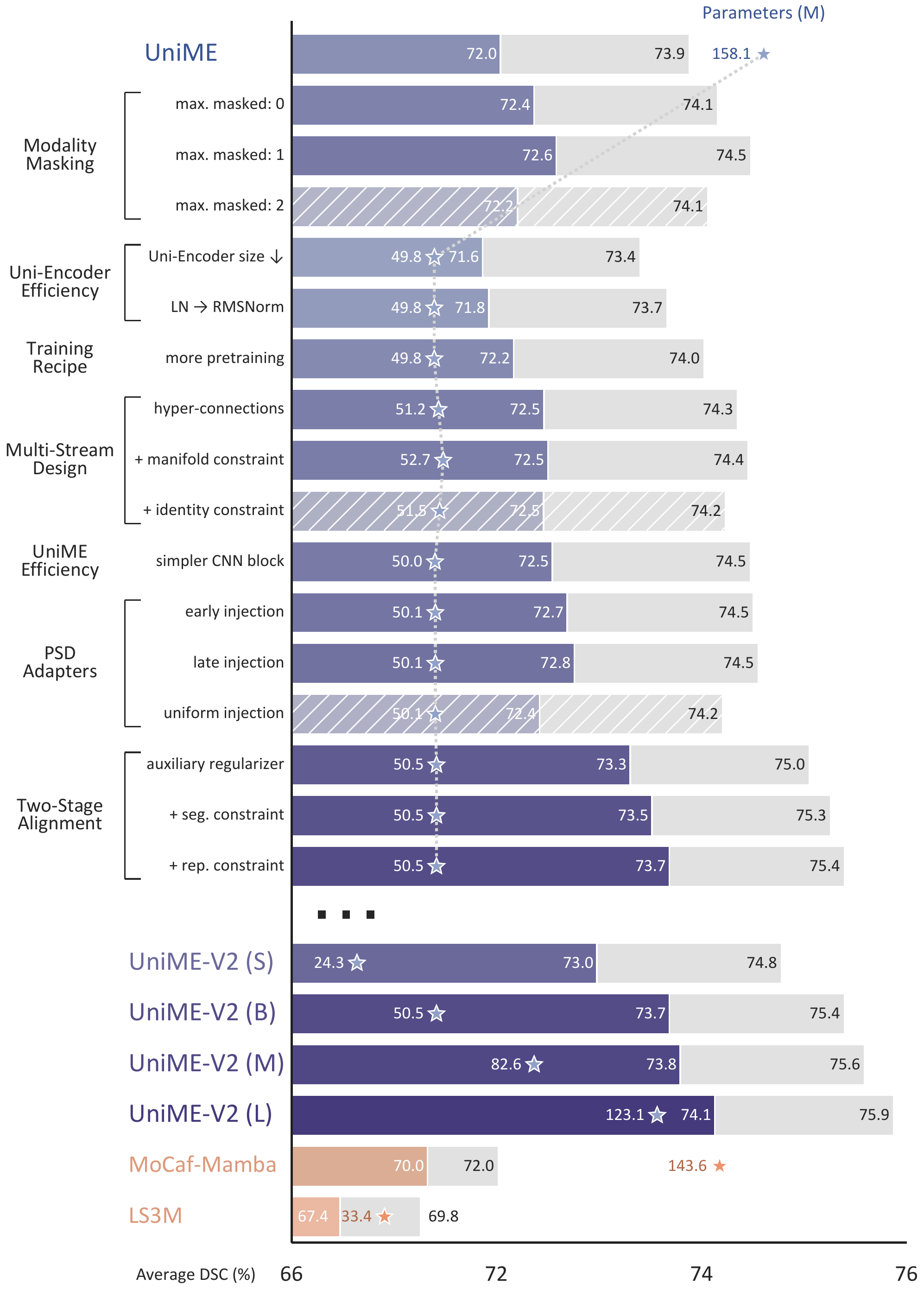}
    \caption{\textbf{Design roadmap from UniME to UniME-V2.} The average Dice similarity coefficient (DSC, \%) is computed on BraTS-2025-GLI by first averaging each region's DSC over all 15 modality combinations and then averaging across regions. Colored bars indicate the mean for the four directly predicted regions: enhancing tumor (ET), resection cavity (RC), nonenhancing tumor core (NETC), and surrounding nonenhancing FLAIR hyperintensity (SNFH). Gray bars extend to the mean for all six evaluation regions, including whole tumor (WT) and tumor core (TC). Stars indicate model parameters in millions (M).}
    \label{fig:roadmap}
\end{figure}

From this perspective, two-stage heterogeneous learning mitigates the shortcut by establishing the ViT encoder's leading role in Stage~1 before modality-specific CNN encoders are introduced. Our subsequent empirical analyses consistently support this view. Specifically, the ViT encoder and its unified representation drive segmentation, whereas the CNN encoders serve mainly for fine-grained refinement. Building on this insight, we reposition unified representation learning at the core of incomplete modality learning. To further unlock the potential of two-stage heterogeneous learning, we follow the step-by-step roadmap in Fig.~\ref{fig:roadmap} to revisit and redesign UniME across architectural design, parameter efficiency, cross-modal complementarity modeling, and objective alignment, leading to the \textbf{UniME-V2} family.

For architectural design, our goal is to strengthen the Uni-Encoder's representation learning capability for multimodal MRI inputs. Instead of merging all modalities into a single token sequence as in UniME, we restructure the Uni-Encoder into \textbf{Uni-Encoder-V2} with multi-stream modeling, using a separate feature stream for each modality. This design explicitly models cross-modal complementarity across shared ViT layers, adaptively aggregates these streams into a unified representation, and improves parameter efficiency while keeping computational cost under control. During fine-tuning, these modality-specific streams also allow multi-scale CNN features to enrich the unified representation before decoding.

For the training strategy, our goal is to extend unified representation learning from Stage~1 pretraining into Stage~2 fine-tuning. In Stage~1, we rethink UniME's aggressive modality masking and relax it to preserve richer cross-modal context during pretraining. In Stage~2, we shift from protecting pretrained weights to continuing representation learning through an auxiliary regularizer. This regularizer directly supervises the unified representation, reducing the objective gap between stages and enabling input-adaptive gating at inference.

Moreover, we scale UniME-V2 to four sizes to meet different computational budgets, achieving a better trade-off between segmentation performance and model complexity. We evaluate the UniME-V2 family on seven public datasets across nine evaluation settings, demonstrating consistent gains in effectiveness, transferability, and scalability. Our main contributions beyond UniME~\citep{song2026uni} are as follows:

\begin{itemize}
    \item We investigate the mechanism behind two-stage heterogeneous learning by proposing and empirically examining the shortcut hypothesis. Our analyses show that the Uni-Encoder drives segmentation, whereas the Multi-Encoders serve mainly for fine-grained refinement. Building on this insight, we introduce the UniME-V2 model family.
    \item We redesign the network architecture for UniME-V2. We restructure the Uni-Encoder into Uni-Encoder-V2 with multi-stream modeling, maintaining a separate stream per modality and a \textbf{G}ated \textbf{S}tream \textbf{M}ixer (\textbf{GSM}) to adaptively aggregate modality streams. We also introduce \textbf{P}rogressive \textbf{S}cale-\textbf{D}epth (\textbf{PSD}) adapters to enrich the unified representation with multi-scale CNN features before decoding.
    \item We rethink the training strategy to extend unified representation learning across both stages. We relax modality masking during pretraining and introduce an auxiliary regularizer during fine-tuning to directly supervise the unified representation and predict tumor-region presence, enabling input-adaptive gating at inference across diverse clinical settings.
    \item We expand the evaluation to pre-treatment, post-treatment, and mixed clinical settings across multiple tumor types. We further assess unified multi-tumor segmentation and external generalization across geographic regions. Extensive experiments validate the effectiveness of UniME-V2.
\end{itemize}

\section{Related Work}
\label{sec:related_work}

\subsection{Incomplete Modality Learning}
Incomplete data are common in practice~\citep{tran2017missing}. In this work, we focus on brain tumor segmentation with missing MRI modalities, a realistic yet challenging setting~\citep{eijgelaar2020robust}. Early approaches centered on synthesizing missing modalities with generative models~\citep{yu20183d, sharma2019missing, conte2021generative, jiang2023cola}. For example, 3D conditional generative adversarial networks (GANs)~\citep{yu20183d} and multimodal GANs~\citep{sharma2019missing} were introduced for cross-modal MRI synthesis to support downstream segmentation. Nevertheless, with limited training data, the discriminator may overfit and provide unreliable feedback to the generator, making training unstable~\citep{karras2020training}. Moreover, training these models adds complexity and computational cost, while synthesis errors may reduce segmentation accuracy~\citep{cohen2018distribution}. These limitations have shifted attention toward single end-to-end models for segmentation from any combination of available modalities~\citep{havaei2016hemis, zhang2022mmformer}.

Recent research on incomplete modality learning generally seeks either to bridge the gap between representations learned from complete and incomplete inputs or to optimize architectural design to better exploit information from available modalities. As noted in Sec.~\ref{sec:introduction}, these correspond to representation-oriented methods~\citep{wang2021acn, azad2022smu, liu2023m3ae, zhu2025bridging, li2025simmlm, zhu2026no} and fusion-based methods~\citep{havaei2016hemis, ding2021rfnet, zhang2022mmformer, shi2023mftrans, zhang2025incomplete, pipoli2025fuse, zhang2025m, nghiem2026remix, zhou2026mocaf, baek2026set}. Representation-oriented methods typically use knowledge distillation to align latent features extracted from incomplete inputs with those extracted from the corresponding complete multimodal inputs. For instance, M$^3$AE encourages consistent bottleneck features across different modality subsets of the same subject through self-distillation within a single network~\citep{liu2023m3ae}. AdaMM uses global style matching and adversarial feature alignment to bridge the representation gap between incomplete and complete multimodal inputs~\citep{zhu2026no}. With this focus on unified semantic representations, these methods typically adopt a single encoder-decoder backbone, which can come at the expense of explicit modality-specific modeling. In contrast, fusion-based methods focus more on modality-specific feature extraction and fusion module design. Havaei et al.~\citep{havaei2016hemis} introduced HeMIS, which uses four modality-specific feature extractors whose outputs are aggregated and passed to a shared segmentation decoder. Subsequent methods largely retain this multi-encoder design while introducing stronger fusion, feature completion, or uncertainty-aware modules~\citep{ding2021rfnet, zhang2022mmformer, shi2023mftrans, zhang2025incomplete, pipoli2025fuse, zhang2025m, nghiem2026remix, zhou2026mocaf, baek2026set}. However, the cost of modeling multiple modalities often restricts feature fusion to a few scales and layers, limiting scalability and making it difficult to fully model cross-modal complementarity.

A natural idea is to combine these two approaches to model cross-modal complementarity and extract modality-specific information when modalities are missing. To this end, our previous work, UniME~\citep{song2026uni}, exemplifies two-stage heterogeneous learning by separating representation learning from task-specific modeling in both architectural design and training stages. However, why training the same hybrid architecture from scratch notably underperforms two-stage training remains unclear, and UniME still faces limitations in parameter efficiency, feature interaction, and two-stage objective alignment. In this work, we investigate this mechanism through a shortcut hypothesis and build on this insight to address these limitations with UniME-V2 across more diverse clinical scenarios.

\subsection{Representation Learning for Medical Imaging}

Recently, self-supervised representation learning has reshaped computer vision~\citep{chen2020simple, he2022masked}. In medical imaging, it enables models to learn transferable representations from unlabeled images, reducing reliance on costly annotations. Existing methods mainly fall into two paradigms: contrastive learning, which models relationships between augmented views or cropped volumes~\citep{azizi2021big, wu2024voco, wu2025large}, and masked image modeling, which reconstructs missing content~\citep{wald2025revisiting, tang2025hi}.

For brain tumor segmentation with missing modalities, several methods also adopt two-stage training strategies. M$^3$AE first pretrains a network through masked image modeling and then fine-tunes it for segmentation~\citep{liu2023m3ae}. Similarly, M$^2$SegMamba masks modality-specific latent features and reconstructs MRI volumes through cross-modal feature interactions~\citep{zhang2025m}. However, using the same architecture for both stages leaves a trade-off between modeling cross-modal complementarity and capturing modality-specific information, which may limit the potential of representation learning in multimodal segmentation. Instead, two-stage heterogeneous learning, as exemplified by UniME, separates architectural choices for representation learning and segmentation, alleviating this trade-off while mitigating skip-connection shortcuts. Building on this framework, UniME-V2 relaxes Stage~1 modality masking and continues representation learning during fine-tuning via an auxiliary regularizer, narrowing the objective gap between stages.

\subsection{Multi-Stream Modeling}

One challenge in modeling multimodal brain MRI is to capture cross-modal complementarity while controlling computational cost. Representation-oriented methods typically stack modalities along the channel dimension and process them with a single encoder, leaving cross-modal interactions implicit~\citep{wang2021acn, azad2022smu, liu2023m3ae, zhu2026no}. By contrast, fusion-based methods mainly concatenate latent features from modality-specific encoders into a single token sequence to explicitly model cross-modal interactions~\citep{zhang2022mmformer, shi2023mftrans, zhang2025incomplete, pipoli2025fuse, zhang2025m}. However, the longer sequence increases computational cost, making it difficult to stack more layers for deeper cross-modal interaction.

Recent extensions to standard residual connections offer an appealing way to address this challenge~\citep{zhu2025hyper, xie2025mhc}. In particular, these methods maintain parallel feature streams, combine them as input to a shared layer, and distribute the output back to update the streams. For example, Hyper-Connections (HC) generalize a single residual stream into multiple interacting streams through learnable mappings~\citep{zhu2025hyper}. Subsequent variants constrain these mappings or introduce sparse stream updates to improve training stability and scalability~\citep{xie2025mhc, zhang2026xhc, yang2026mhc}. In multimodal MRI, we can assign each modality to a separate stream to explicitly model cross-modal complementarity at every layer without extending the attention token sequence, keeping computational cost under control.

\section{Methodology}

Two-stage heterogeneous learning provides an alternative approach to brain tumor segmentation with missing modalities. Our previous work introduced UniME as an implementation of this framework~\citep{song2026uni}. In this work, we further explore the potential of two-stage heterogeneous learning through a step-by-step redesign.
We first revisit UniME in Sec.~\ref{sec:unime}, then present the redesigned pretraining (Uni-Encoder-V2) and fine-tuning (UniME-V2) stages in Secs.~\ref{sec:uni-encoder-v2} and~\ref{sec:unime-v2}, respectively. Finally, Sec.~\ref{sec:scaling-unime-v2} introduces four model variants for different computational budgets.

\subsection{Revisiting UniME}\label{sec:unime}
Let $\mathbf{X}\in\mathbb{R}^{K\times D\times H\times W}$ be the multimodal input with $K$ modalities, and let $\mathcal{M}$ denote the modality set. We first pretrain a ViT-based Uni-Encoder through masked image modeling. We then load the pretrained weights into the Uni-Encoder and introduce $K$ modality-specific CNN encoders initialized from scratch for downstream segmentation.

\begin{figure*}[t]
    \centering
    \includegraphics[width=0.9\linewidth]{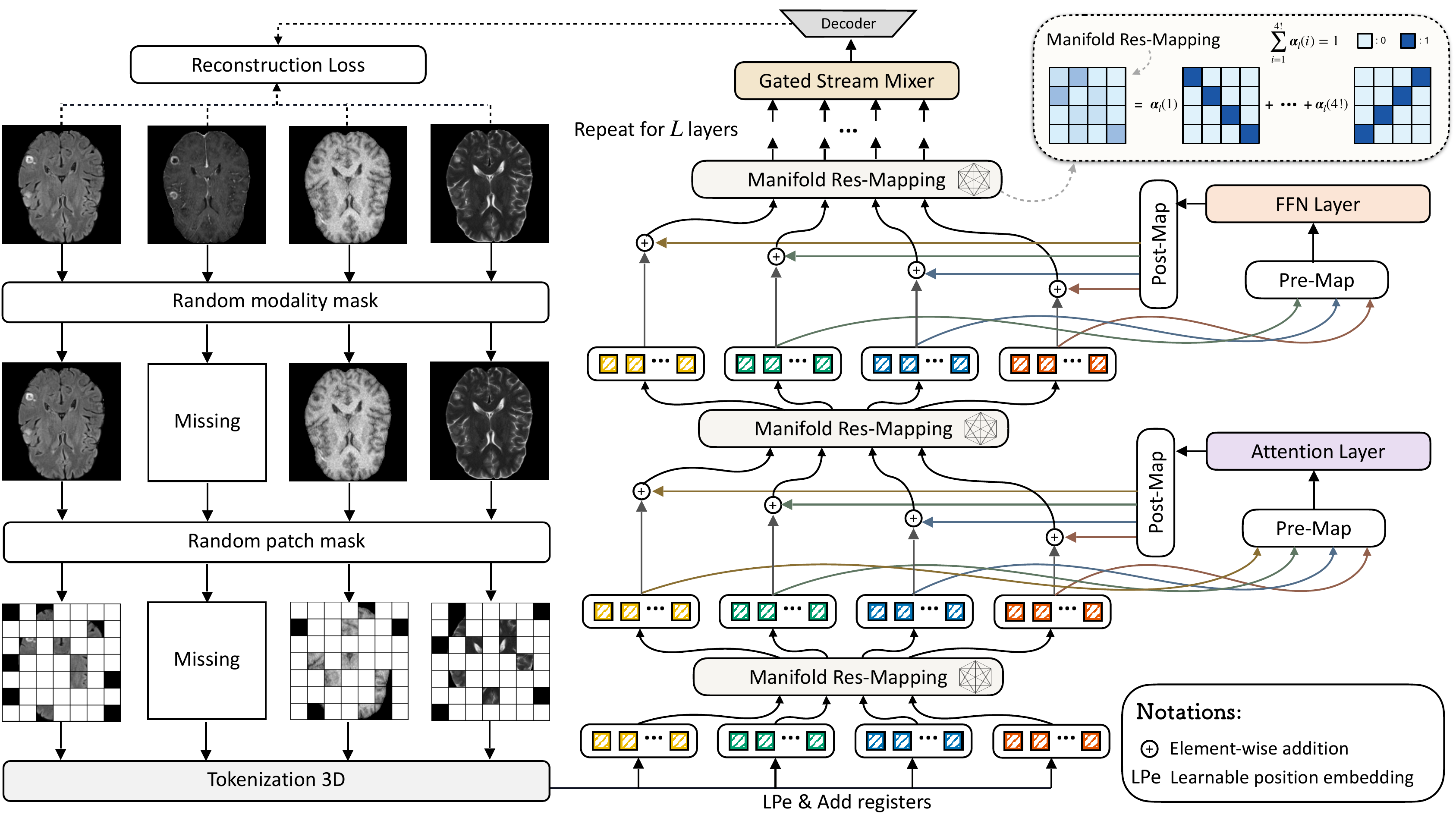}
    \caption{\textbf{Overview of Uni-Encoder-V2 and its pretraining.} Uni-Encoder-V2 uses a multi-stream Vision Transformer backbone to model cross-modal relationships through masked image modeling. Each modality is assigned to a separate stream, and the \textbf{G}ated \textbf{S}tream \textbf{M}ixer (\textbf{GSM}) combines these streams into a unified representation. A lightweight decoder reconstructs the multimodal input and is discarded after pretraining.}
    \label{fig:uni_encoder_pretraining}
\end{figure*}

\textbf{Stage 1: Uni-Encoder Pretraining.}~
During pretraining, UniME follows the masking strategy of M$^3$AE~\citep{liu2023m3ae}, which combines random modality masking with random patch masking. In particular, let $\mathbf{X}_{m,i}$ be the $i$-th patch of modality $m\in\mathcal{M}$, and let $\delta_m$ and $\eta_{m,i}$ denote the modality-level and patch-level binary mask indicators, respectively, with
\begin{equation}\label{eq:indicator}
    \delta_m    \sim \operatorname{Bernoulli}(1-p_m), \quad
    \eta_{m,i} \sim \operatorname{Bernoulli}(1-q_m),
\end{equation}
where $p_m$ and $q_m$ are the modality and patch masking probabilities. The masking strategy can be expressed as
\begin{equation}\label{eq:masking}
    \mathbf{X}_{m,i}
    \leftarrow \gamma_{m,i}\mathbf{X}_{m,i}
    +(1-\gamma_{m,i})\texttt{Mask}_{m,i},
\end{equation}
where $\gamma_{m,i}=\delta_m \cdot \eta_{m,i}$ is the joint masking indicator, and $\texttt{Mask}_{m,i}$ denotes the learnable mask template at that position. In UniME, we use a patch size of $8\times8\times8$ voxels, set $p_m=0.5$ and $q_m=0.75$, and ensure that at least one modality remains available after modality masking.
\begin{equation}\label{eq:mask_modalities}
    \sum_{m\in\mathcal{M}} (1 - \delta_m) \le K-1.
\end{equation}

The masked modalities are concatenated along the channel dimension to form the input to the Uni-Encoder. A tokenizer partitions the input into patches and projects them into the embedding space. We then add learnable positional embeddings $\mathbf{E}_{\mathrm{LPe}}$ to the token sequence $\mathbf{S}$ and append register tokens $\mathbf{E}_{\mathrm{Reg}}$ to mitigate attention sinks~\citep{darcet2024vision, fesser2026unifying}. The resulting token sequence is processed by a modernized ViT backbone. By default, UniME uses $L=16$ Transformer layers, an embedding dimension of $d_{\mathrm{embed}}=864$, $N_{\mathrm{reg}}=4$ register tokens, and $N_{\mathrm{head}}=12$ attention heads. Finally, a lightweight decoder reconstructs the original input from the Uni-Encoder features using the loss:
\begin{equation}\label{eq:uniencoder_recon_loss}
    \mathcal{L}_{\text{recon}} :=
    \| \mathbf{X}-\widehat{\mathbf{X}} \|_{2}^{2}
    +
    \gamma \| \texttt{Mask} \|_{2},
\end{equation}
where $\widehat{\mathbf{X}}$ denotes the reconstructed input, $\| \cdot \|_{2}$ denotes the $\ell_2$ norm, and $\gamma$ is a hyperparameter weighting the regularization term on the learnable mask template $\texttt{Mask}$.

\textbf{Stage 2: UniME Fine-tuning.}~
As illustrated in Fig.~\ref{fig:background}(d), UniME combines the pretrained Uni-Encoder with $K$ newly initialized modality-specific CNN encoders. Each CNN encoder consists of four residual stages, starting with a base channel dimension of $d_{\text{base}}$ and doubling the number of channels at each subsequent stage. Each stage contains three 3D convolutions with a kernel size of 3, each followed by instance normalization and GELU activation.

During fine-tuning, modality-specific CNN features at different scales complement the unified representation from the Uni-Encoder. We apply the same random modality mask to the Uni-Encoder input and CNN features. At the first three scales, the masked CNN features are concatenated along the channel dimension and fused by a module consisting of convolutional blocks followed by channel attention. Another such module maps the Uni-Encoder features to the decoder bottleneck. The U-Net-style main decoder has three upsampling stages and receives the fused features through skip connections. The deepest CNN features are excluded from the bottleneck because the Uni-Encoder already provides a suitable semantic representation. To stabilize gradient flow under random modality masking, a shared modality-specific decoder supervises each CNN encoder using features from all four scales.

Finally, the total fine-tuning loss is defined as follows:
\begin{equation}\label{eq:unime_loss}
    \mathcal{L}_{\mathrm{total}}
    = \mathcal{L}_{\mathrm{main}}
    + \mathcal{L}_{\mathrm{spec}}
    + \mathcal{L}_{\mathrm{deep}},
\end{equation}
where $\mathcal{L}_{\mathrm{main}}$ is the loss on the final prediction, $\mathcal{L}_{\mathrm{spec}}$ is the sum of the modality-specific supervision losses, and $\mathcal{L}_{\mathrm{deep}}$ is the deep supervision loss for the main decoder.
\subsection{Toward Uni-Encoder-V2}\label{sec:uni-encoder-v2}

\begin{figure*}[t]
    \centering
    \includegraphics[width=1.0\linewidth]{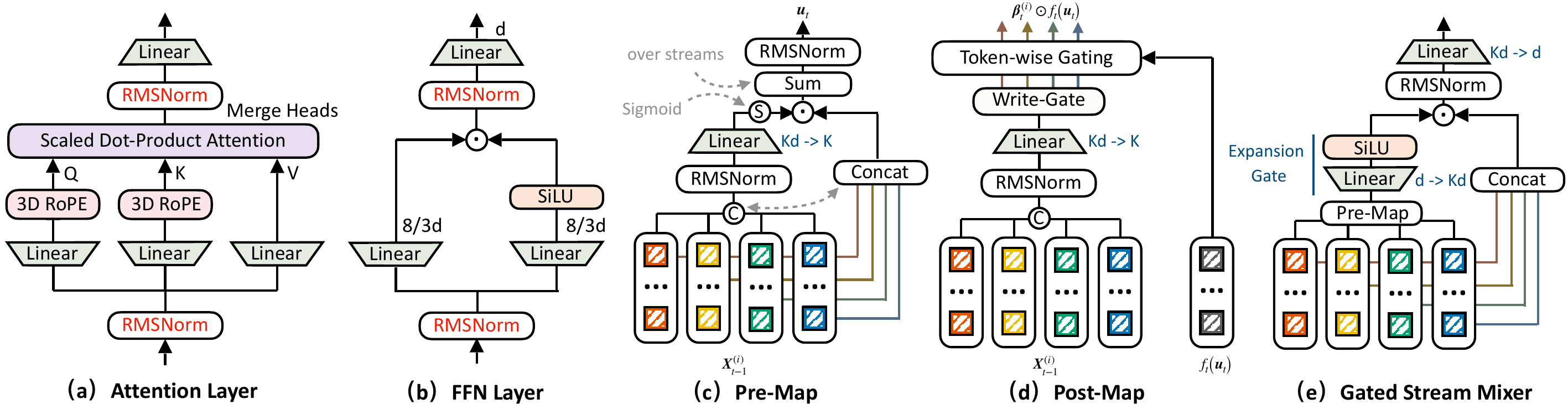}
    \caption{\textbf{Components of Uni-Encoder-V2.} \textbf{(a)} The attention layer encodes spatial relationships with 3D RoPE. \textbf{(b)} The FFN transforms token features with SwiGLU. \textbf{(c)} Pre-Map aggregates features from different streams as input to the shared layer. \textbf{(d)} Post-Map uses the layer output to update the original streams. \textbf{(e)} GSM aggregates the final stream features to produce the unified representation output by Uni-Encoder-V2.}
    \label{fig:trnasformer_components}
\end{figure*}

From the perspective of two-stage heterogeneous learning, Uni-Encoder pretraining should establish a strong unified representation, enabling the encoder to take a leading role from the start of fine-tuning so that task-specific pathways can complement rather than bypass it. To achieve this goal, we revisit the Uni-Encoder's architecture and pretraining, following the roadmap in Fig.~\ref{fig:roadmap}. This exploration leads to Uni-Encoder-V2 for Stage 1, as shown in Fig.~\ref{fig:uni_encoder_pretraining}.

\textbf{Revisiting the masking policy.}~
We begin with the masking strategy inherited from M$^3$AE~\citep{liu2023m3ae}. In addition to random modality and patch masking, it includes a learnable mask template originally optimized via model inversion to substitute for missing modalities. In our framework, however, pretraining focuses on strengthening the Uni-Encoder itself for this leading role rather than learning an input-level substitute; we therefore replace the template with zeros and remove its regularization term from Eq.~\ref{eq:uniencoder_recon_loss}.

We also reconsider the maximum number of modalities masked during pretraining. The original policy in Eq.~\ref{eq:mask_modalities} allows up to $K-1$ masked modalities to cover all nonempty modality combinations. However, because random patch masking is applied independently to each modality, diverse modality combinations already occur at each spatial location even without modality-level masking. Consequently, aggressive modality-level masking is unnecessary during pretraining; combined with patch masking, dropping too many full modalities leaves limited information and may make reconstruction more ambiguous. We therefore vary the maximum number of masked modalities, $M$, and require
\begin{equation}
    \sum_{m\in\mathcal{M}}(1-\delta_m)\le M,
\end{equation}
where $0 \leq M \leq K - 1$. This constraint applies only during pretraining; fine-tuning still covers all nonempty modality combinations. As shown in Fig.~\ref{fig:roadmap}, $M=1$ achieves the highest mean Dice similarity coefficient (DSC) of $72.6\%$ across the four directly predicted regions on BraTS-2025-GLI, suggesting that more aggressive modality masking does not necessarily benefit pretraining.

\textit{We will now use zero masking with $M=1$.}

\textbf{Improving parameter efficiency.}~
To leave more room for architectural exploration and subsequent model scaling, we start from a smaller Uni-Encoder with 12 Transformer layers, an embedding dimension of 512, and 8 attention heads. This reduces the number of parameters in UniME from 158.1M to 49.8M, but lowers the mean DSC from $72.6\%$ to $71.6\%$. This configuration also reduces the head dimension from 72 to 64 to make better use of optimized attention kernels~\citep{zhang2024sageattention2, zhang2026sageattention3}. However, standard 3D rotary position embedding (3D RoPE) divides each query and key vector equally among the three spatial axes and rotates components in pairs within each axis. This requires the head dimension to be divisible by 6. We thus relax this requirement by applying 3D RoPE to 60 of the 64 dimensions in each query and key vector, leaving the remaining 4 dimensions unrotated.

Following recent Transformer architectures~\citep{mehta2024openelm, qiu2026design}, we replace layer normalization~\citep{ba2016layer} with root mean square layer normalization (RMSNorm)~\citep{zhang2019root}, removing mean-centering. As shown in Fig.~\ref{fig:roadmap}, this simplification slightly improves the mean DSC from $71.6\%$ to $71.8\%$, suggesting that retaining the feature mean may preserve useful information for representation learning. The resulting attention and feed-forward network (FFN) layers of Uni-Encoder-V2 are shown in Fig.~\ref{fig:trnasformer_components}(a) and (b).

Next, we explore whether increasing the pretraining budget can help recover the performance lost when reducing the Uni-Encoder size. Since pretraining remains relatively inexpensive and extending it does not add inference cost, we increase the batch size from 4 to 8 and the number of iterations per epoch from 250 to 500 while keeping the number of epochs at 600. This improves the mean DSC from $71.8\%$ to $72.2\%$, achieving performance comparable to that of the original UniME, using 49.8M parameters.

\textit{We will now keep this smaller Uni-Encoder, RMSNorm, and the extended pretraining budget.}

\begin{figure*}[t]
    \centering
    \includegraphics[width=0.9\linewidth]{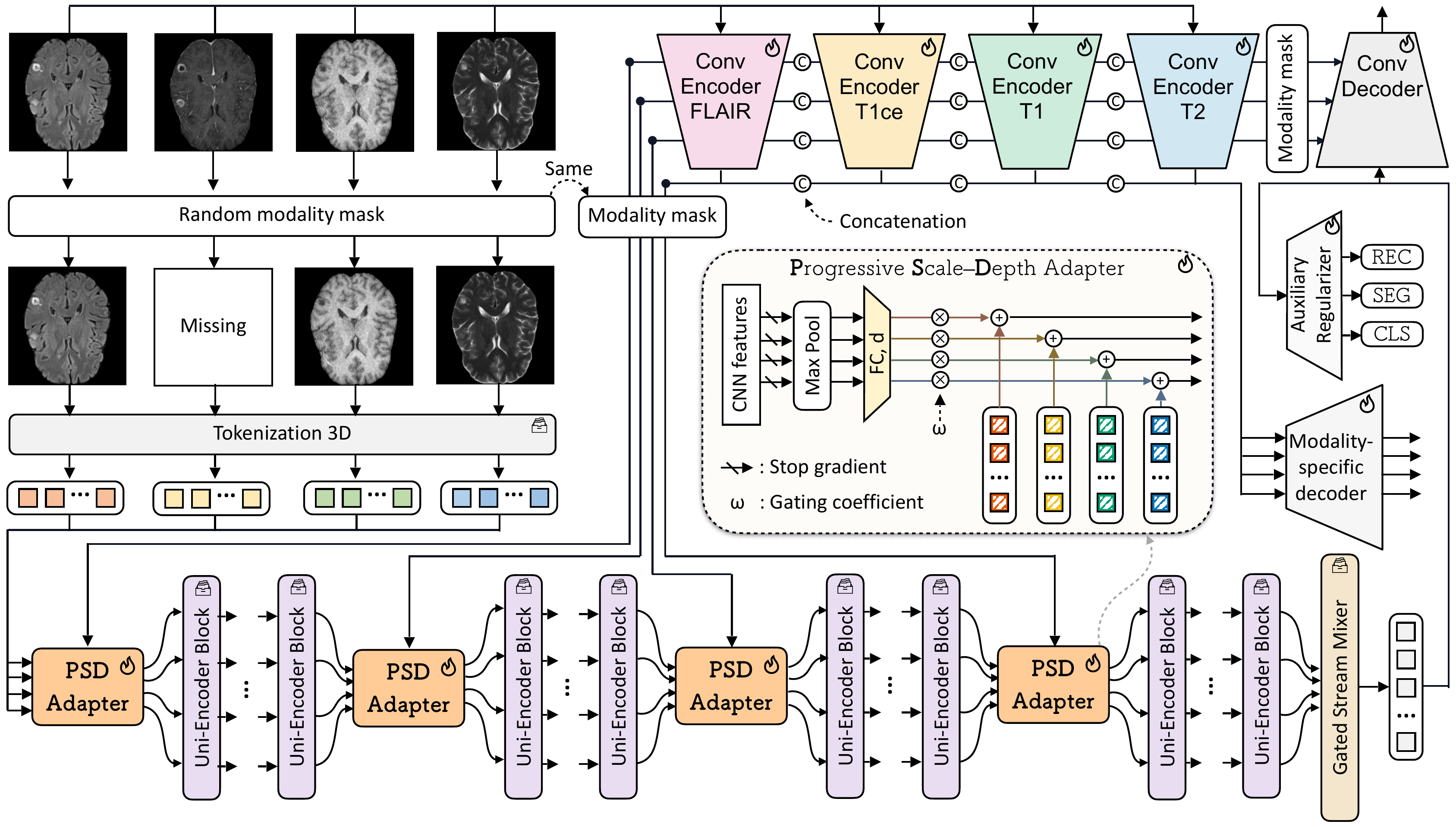}
    \caption{\textbf{Overview of UniME-V2 and its fine-tuning.} UniME-V2 extends the pretrained Uni-Encoder-V2 with modality-specific CNN encoders. The \textbf{P}rogressive \textbf{S}cale-\textbf{D}epth (\textbf{PSD}) adapters inject multi-scale CNN features into Uni-Encoder-V2 at different depths. An auxiliary regularizer adds missing-modality reconstruction, tumor-region presence prediction, and region segmentation to help reduce the objective gap between pretraining and fine-tuning. \raisebox{-0.18em}{\includegraphics[height=1em]{archive.pdf}} marks modules initialized from pretrained weights, whereas \raisebox{-0.18em}{\includegraphics[height=1em]{flame.pdf}} indicates modules trained from scratch.}
    \label{fig:unime_finetune}
\end{figure*}

\textbf{Introducing multi-stream modeling.}~
The original Uni-Encoder stacks modalities along the channel dimension and projects the result into a single token sequence. This keeps the sequence length independent of $K$ and controls attention cost, but modality interactions remain implicit, which may limit the encoder's ability to capture cross-modal complementarity. This limitation motivates us to rethink the Uni-Encoder architecture and explore how to model these interactions explicitly without substantially increasing computational cost.

Recent advances in multi-stream modeling offer a new perspective. Typically, these methods extend residual connections from a single stream to multiple streams. In particular, let $\boldsymbol{x}_{t-1}$ denote the input feature to the $t$-th block, where $t$ indexes network depth. The update of a standard residual block can be written as
\begin{equation}\label{eq:residual_update}
    \boldsymbol{x}_t
    = \boldsymbol{x}_{t-1}
    + f_t\!\left(\boldsymbol{x}_{t-1}\right),
\end{equation}
where $f_t$ denotes the transformation learned by the residual branch. To increase the capacity of the network, these methods expand the residual path from a single hidden stream $\boldsymbol{x}_{t-1}$ to $k$ parallel streams $\boldsymbol{X}_{t-1}$ and rewrite Eq.~\ref{eq:residual_update} as
\begin{equation}\label{eq:hc_update}
    \boldsymbol{X}_t
    =
    \boldsymbol{H}_t^{\mathrm{res}}\boldsymbol{X}_{t-1}
    +
    \boldsymbol{H}_t^{\mathrm{post}}
    f_t\!\left(
    \boldsymbol{H}_t^{\mathrm{pre}}\boldsymbol{X}_{t-1}
    \right),
\end{equation}
where $\boldsymbol{H}_t^{\mathrm{res}}\in\mathbb{R}^{k\times k}$, $\boldsymbol{H}_t^{\mathrm{pre}}\in\mathbb{R}^{1\times k}$, and $\boldsymbol{H}_t^{\mathrm{post}}\in\mathbb{R}^{k\times1}$ are learnable mappings for mixing, reading from, and writing to the $k$ parallel streams, respectively.

For multimodal MRI modeling, we set $k=K$ and use a shared tokenizer with a single 3D convolutional layer to map each modality to a token sequence that initializes a separate stream in $\boldsymbol{X}_{0}$. Each sublayer combines features from all streams, applies a shared transformation, and updates the streams with its output. Pre-Map computes a weighted sum using token-wise read gates, then applies RMSNorm:
\begin{equation}
    \boldsymbol{u}_{t}
    =
    \text{RMSNorm} \left( \sum_{i=1}^{K}
    \boldsymbol{\alpha}_{t}^{(i)}
    \odot
    \boldsymbol{X}_{t-1}^{(i)} \right),
    \label{eq:multi_stream_read}
\end{equation}
where $\boldsymbol{\alpha}_{t}$ denotes the token-wise read gates produced by a linear projection followed by a sigmoid function. Post-Map applies the write gates to the shared sublayer output to update each stream:
\begin{equation}
    \boldsymbol{X}_t^{(i)}
    =
    \left(
    \boldsymbol{H}_t^{\mathrm{res}}
    \boldsymbol{X}_{t-1}
    \right)^{(i)}
    +
    \boldsymbol{\beta}_t^{(i)}
    \odot
    f_t\left(\boldsymbol{u}_t\right),
    \label{eq:multi_stream_update}
\end{equation}
where $\boldsymbol{\beta}_{t}$ denotes the token-wise write gates produced by a separate linear projection followed by a sigmoid function scaled by 2. To aggregate the final streams into a unified representation, we introduce GSM. It uses gates generated from the Pre-Map output to reweight the concatenated stream features before applying RMSNorm and a linear projection. The Pre-Map, Post-Map, and GSM designs are illustrated in Fig.~\ref{fig:trnasformer_components}(c)--(e), respectively.

Multi-stream modeling explicitly captures cross-modal complementarity at an affordable computational cost, so the remaining question is to what extent features from different modalities should be mixed through the residual mapping $\boldsymbol{H}_t^{\mathrm{res}}$. We compare the standard HC mapping~\citep{zhu2025hyper} with two constrained variants. The manifold constraint restricts the mapping to a doubly stochastic matrix~\citep{xie2025mhc}:
\begin{equation}\label{eq}
    \boldsymbol{H}_t^{\mathrm{res}}\geq 0, \quad
    \boldsymbol{H}_t^{\mathrm{res}}\boldsymbol{1}_K=\boldsymbol{1}_K, \quad
    \left(\boldsymbol{H}_t^{\mathrm{res}}\right)^{\top}\boldsymbol{1}_K=\boldsymbol{1}_K,
\end{equation}
where $\boldsymbol{1}_K$ is the $K$-dimensional all-ones vector. The identity constraint fixes $\boldsymbol{H}_t^{\mathrm{res}}=\boldsymbol{I}_K$, leaving cross-modal interaction to the shared attention and FFN branches. As shown in Fig.~\ref{fig:roadmap}, all three variants improve the four-region mean DSC from $72.2\%$ to $72.5\%$, while the manifold constraint achieves the highest six-region mean DSC of $74.4\%$.

\textit{We will now adopt the manifold-constrained multi-stream design, completing our Stage 1 Uni-Encoder-V2 design.}
\subsection{Toward UniME-V2}\label{sec:unime-v2}
In Stage 2, we introduce CNN Multi-Encoders to complement the unified representation with modality-specific features. The remaining question is how to use both effectively for robust segmentation across modality combinations. Following the roadmap in Fig.~\ref{fig:roadmap}, we revisit UniME step by step, focusing on its limitations and underexplored aspects. Fig.~\ref{fig:unime_finetune} provides an overview of UniME-V2.

\textbf{Simplifying the CNN blocks.}~
We first simplify the CNN blocks to remove unnecessary computation. In particular, we replace the last $3\times3\times3$ convolution in each residual stage with a $1\times1\times1$ convolution. Between the GSM output and the decoder bottleneck, we also replace the two convolutional blocks followed by channel attention with a single $3\times3\times3$ convolutional block while keeping the multi-scale skip-fusion blocks unchanged. As shown in Fig.~\ref{fig:roadmap}, these simplifications have little effect on mean DSC.

\textit{From now on, we use the simplified CNN blocks.}

\textbf{Introducing PSD adapters.}~
We next explore whether modality-specific CNN features can improve unified representation learning. In UniME, because the Uni-Encoder merges all modalities into a single token sequence, CNN features enter only through decoder skip connections. By contrast, Uni-Encoder-V2 assigns each modality a separate stream, allowing local multi-scale features to complement the ViT's global context before decoding.

Thus, we introduce PSD adapters to incorporate CNN features into the corresponding modality streams in a fine-to-coarse order as ViT depth increases. As illustrated in Fig.~\ref{fig:unime_finetune}, each PSD adapter aligns the CNN features with the token-grid resolution and embedding dimension $d_{\text{embed}}$ of the corresponding stream. Specifically, let $\boldsymbol{f}_m$ be the CNN features of modality $m$, and $\boldsymbol{x}^{\left( m \right)}$ the spatial tokens of that stream. Each adapter updates the stream as
\begin{equation}\label{eq:psd_injection}
    \boldsymbol{x}^{\left( m \right)}
    \leftarrow \boldsymbol{x}^{\left( m \right)}
    + \omega \cdot \phi\left(
    \operatorname{sg}\left(\delta_{m} \cdot \boldsymbol{f}_m\right)
    \right),
\end{equation}
where $\phi$ denotes adaptive max pooling followed by a linear projection, and $\omega$ is a learnable scalar gate controlling the injection strength. To preserve the modality-specific role of the CNN Multi-Encoders, the stop-gradient operator $\operatorname{sg}$ blocks gradients from flowing back through the adapters.

Finally, we compare three placement strategies for the four PSD adapters under a fixed fine-to-coarse order. Early injection allows more ViT blocks to integrate CNN features, late injection introduces them after initial cross-modal modeling, and uniform injection spaces the adapters evenly across depth. As shown in Fig.~\ref{fig:roadmap}, early and late injection improve the mean DSC to $72.7\%$ and $72.8\%$, respectively, whereas uniform injection yields $72.4\%$.

\textit{We will now use PSD adapters with late injection.}

\textbf{Aligning the two-stage objectives.}~
As described in Sec.~\ref{sec:unime}, fine-tuning replaces the pretraining reconstruction loss in Eq.~\ref{eq:uniencoder_recon_loss} with the segmentation loss in Eq.~\ref{eq:unime_loss}. To retain the pretrained unified representation, UniME uses layer-wise learning rate decay (LLRD). However, its effectiveness depends partly on the choice of decay rate, and adjusting learning rates does not directly address the shift in the Uni-Encoder's training objective.

This motivates us to further explore how fine-tuning can adapt the Uni-Encoder-V2 to segmentation while maintaining its role in modeling global context and cross-modal complementarity. Building on this insight, we shift our focus from retaining the pretrained representation to continuing representation learning. As illustrated in Fig.~\ref{fig:unime_finetune}, we introduce an auxiliary regularizer that receives only the unified representation from Uni-Encoder-V2 and progressively add auxiliary objectives on this branch.

We begin with region-presence classification, which encourages Uni-Encoder-V2 to model global context and supports input-adaptive post-processing. Let $\mathcal{Y}$ be the set of foreground tumor classes and $y_c\in\{0,1\}$ indicate whether class $c$ is present. The classification head produces class activation maps from the auxiliary regularizer features and applies global average pooling followed by the sigmoid function to obtain presence probabilities $p_c$. We use the binary cross-entropy loss:
\begin{equation}\label{eq:presence_loss}
    \mathcal{L}_{\mathrm{cls}}
    =
    -\frac{1}{|\mathcal{Y}|}\sum_{c\in\mathcal{Y}}
    \left[y_c\log p_c+(1-y_c)\log(1-p_c)\right].
\end{equation}
Because a given region (e.g., enhancing tumor) may be absent, UniME suppresses false positives by removing predictions whose total volume is below a fixed threshold~\citep{song2026uni}. Gating segmentation outputs with predicted presence avoids dataset-specific threshold tuning to improve generalization. As shown in Fig.~\ref{fig:roadmap}, this supervision and gating improve the mean DSC from $72.8\%$ to $73.3\%$.

We next examine whether spatial and cross-modal constraints further strengthen the unified representation. We first add a segmentation head to the regularizer as a spatial segmentation constraint, improving the mean DSC from $73.3\%$ to $73.5\%$. We then add a missing-modality reconstruction head as a cross-modal representation constraint, further improving the mean DSC from $73.5\%$ to $73.7\%$, as shown in Fig.~\ref{fig:roadmap}. Combining these auxiliary objectives with Eq.~\ref{eq:unime_loss}, the total fine-tuning loss of UniME-V2 is defined as
\begin{equation}\label{eq:unime_v2_loss}
    \mathcal{L}_{\mathrm{total}}^{\mathrm{V2}}
    = \mathcal{L}_{\mathrm{total}} + \mathcal{L}_{\mathrm{reg}}
\end{equation}
where $\mathcal{L}_{\mathrm{reg}}$ is the loss from the auxiliary regularizer.

\textit{We adopt this auxiliary regularizer and its three objectives, completing the redesign from UniME to UniME-V2.}
\subsection{Scaling Up UniME-V2}\label{sec:scaling-unime-v2}

Building on the above redesign, we construct four UniME-V2 variants for different computational budgets: Small (\textbf{S}), Base (\textbf{B}), Medium (\textbf{M}), and Large (\textbf{L}). We vary Uni-Encoder-V2's embedding dimension $d_{\mathrm{embed}}$, depth $L$, and number of attention heads $N_{\mathrm{head}}$, along with the base channel dimension $d_{\mathrm{base}}$ shared by the Multi-Encoders and the main decoder. Specifically, since the S variant has only 8 layers, we adapt late injection by placing the four PSD adapters before blocks 2, 4, 6, and 8. Table~\ref{tab:scaling} summarizes the resulting configurations. As shown in Fig.~\ref{fig:roadmap}, scaling from S to B, M, and L improves the mean DSC from $73.0\%$ to $73.7\%$, $73.8\%$, and $74.1\%$, respectively. Notably, even the smallest variant achieves a higher mean DSC than the original UniME while reducing the parameter count from 158.1M to 24.3M.

\begin{table}[t]
    \caption{\textbf{Scaling configurations of UniME-V2.} Parameter counts are in millions (M) for a $96^3$ input. PSD Positions lists ViT block indices, and CNN features are injected immediately before these blocks.}
    \centering
    \vspace{-0.57em}
    \label{tab:scaling}
    \edef\scalingheaderoffset{\the\dimexpr
        (\arraystretch\baselineskip+\aboverulesep+\belowrulesep+\cmidrulewidth)/2\relax}
\begin{tabular}{@{}ccccccc@{}}
        \toprule
                   & \multicolumn{5}{c}{\textbf{Configuration}}                 &                                      \\
        \cmidrule(lr){2-6}
        \raisebox{\scalingheaderoffset}[0pt][0pt]{\textbf{Scale}}
                   & $d_{\mathrm{embed}}$
                   & $L$
                   & $N_{\mathrm{head}}$
                   & $d_{\mathrm{base}}$
                   & PSD Positions
                   & \raisebox{\scalingheaderoffset}[0pt][0pt]{\textbf{Params}}                                        \\
        \midrule
        \textbf{S} & 384                                                        & 8  & 6  & 16 & (2, 4, 6, 8)  & 24.3  \\
        \textbf{B} & 512                                                        & 12 & 8  & 16 & (5, 7, 9, 11) & 50.5  \\
        \textbf{M} & 640                                                        & 12 & 10 & 24 & (5, 7, 9, 11) & 82.6  \\
        \textbf{L} & 768                                                        & 12 & 12 & 32 & (5, 7, 9, 11) & 123.1 \\
        \bottomrule
    \end{tabular}
\end{table}

\begin{table*}[t]
    \caption{\textbf{Datasets and evaluation settings for brain tumor segmentation with missing modalities.}}
    \label{tab:datasets}
    \centering
    \begingroup
    \setlength{\tabcolsep}{4pt}
    \renewcommand{\arraystretch}{1.18}
    \resizebox{\textwidth}{!}{\begin{tabular}{@{}lllllll@{}}
            \specialrule{\heavyrulewidth}{\abovetopsep}{0pt}
            \noalign{{\color[HTML]{F5F5F5}\hrule height\belowrulesep}}
            \rowcolor[HTML]{F5F5F5}
            \multicolumn{1}{@{}>{\columncolor[HTML]{F5F5F5}[0pt][\tabcolsep]}l}{\textbf{Dataset}} & \textbf{Tumor Type} & \textbf{Clinical Setting}    & \textbf{Protocol}                  & \textbf{Volumes} & \textbf{Foreground Labels} & \multicolumn{1}{>{\columncolor[HTML]{F5F5F5}[\tabcolsep][0pt]}l@{}}{\textbf{Evaluation Regions}} \\
            \noalign{{\color[HTML]{F5F5F5}\hrule height\aboverulesep}}
            \specialrule{\lightrulewidth}{0pt}{\belowrulesep}
            \multicolumn{7}{@{}l}{\textcolor{black!50}{\textbf{\textit{Task 1: Adult Glioma Segmentation}}}}                                                                                                                                                                                                                                   \\
            \addlinespace[2pt]
            BraTS-2025-GLI                                                                        & Glioma              & Pre- and post-treatment      & Independent train/val/test (7/1/2) & 11,488           & NETC, SNFH, ET, RC         & WT, TC, ET, NETC, SNFH, RC                                                                       \\
            BraTS-2024-GLI                                                                        & Glioma              & Post-treatment               & Independent train/val/test (7/1/2) & 5,400            & NETC, SNFH, ET, RC         & WT, TC, ET, NETC, SNFH, RC                                                                       \\
\bottomrule
        \end{tabular}}
    \vspace{2pt}
    \parbox{\linewidth}{\scriptsize\raggedright
        \textit{Note.} \textsuperscript{\textdagger} indicates external validation evaluated directly with the BraTS-2024-GoAT-trained model without fine-tuning. Multi-tumor includes glioma, metastasis, and meningioma, stratified by tumor type. For UCSF-PDGM, we excluded potential overlaps with BraTS-2024-GoAT to avoid data leakage. Volume counts include the different MRI modalities of each labeled case separately.
    }
    \endgroup
\end{table*}
\section{Experiments}

\subsection{Datasets and Evaluation Settings}

Previous work has mainly focused on preoperative glioma segmentation with missing modalities~\citep{havaei2016hemis, ding2021rfnet, zhang2022mmformer,liu2023m3ae, shi2023mftrans, zhang2025incomplete, zhang2025m}. In this work, we extend our evaluation to adult glioma cohorts with preoperative scans, post-treatment scans, or both, and to different tumor types, geographic regions, and patient populations. We use data from seven public datasets: BraTS-2023-GLI~\citep{baid2024brain}, BraTS-2023-SSA~\citep{adewole2023brain}, UCSF-PDGM~\citep{calabrese2022ucsf}, BraTS-2024-GLI~\citep{de20242024}, BraTS-2024-GoAT~\citep{conte2024bratsgoat}, BraTS-2025-GLI~\citep{aboian2025miccai}, and BraTS-2025-MET~\citep{maleki2025analysis}. These datasets provide co-registered multimodal MRI scans and corresponding segmentation masks.

We organize these datasets into three tasks. In Task~1 and Task~2, we train and evaluate a separate model independently on each of the four datasets. In Task~3, we train one unified model and test it on three internal tumor types and two external datasets. Together, they form nine evaluation settings in total. Table~\ref{tab:datasets} summarizes the details of each dataset and protocol.

\textbf{Task 1: Adult glioma segmentation.} This task evaluates adult glioma segmentation across different treatment stages. We begin with BraTS-2025-GLI~\citep{aboian2025miccai}, which includes pre- and post-treatment scans. It provides four foreground labels: nonenhancing tumor core (NETC), surrounding nonenhancing FLAIR hyperintensity (SNFH), enhancing tumor (ET), and resection cavity (RC). We evaluate these four regions together with two composite regions: whole tumor (WT) and tumor core (TC). To assess performance on post-treatment and pre-treatment scans separately, we conduct experiments on BraTS-2024-GLI~\citep{de20242024} and BraTS-2023-GLI~\citep{baid2024brain}, respectively. BraTS-2024-GLI uses the same four foreground labels and six evaluation regions as BraTS-2025-GLI. In contrast, BraTS-2023-GLI provides annotations for necrotic tumor core (NCR), peritumoral edema (ED), and ET. We evaluate WT, TC, and ET, forming WT from all three foreground labels and TC from NCR and ET. We use each dataset's own split to train and evaluate a separate model.

\textbf{Task 2: Brain Metastasis Segmentation.}~ This task evaluates brain metastasis segmentation on BraTS-2025-MET~\citep{maleki2025analysis}, which includes pre- and post-treatment scans. It complements the glioma benchmarks by covering a different tumor type with typically smaller annotated tumor volumes. As in Task~1, we train a separate model on this dataset and evaluate WT, TC, ET, and RC.

\textbf{Task 3: Multi-tumor segmentation and external generalization.} This task evaluates whether a unified model can perform multi-tumor segmentation and generalize to external datasets. We train the model on BraTS-2024-GoAT~\citep{conte2024bratsgoat}, which includes glioma, brain metastasis, and meningioma cases. We stratify the split by tumor type and evaluate each type separately on the internal test set. We then use the trained model for zero-shot inference on  BraTS-2023-SSA~\citep{adewole2023brain} and UCSF-PDGM~\citep{calabrese2022ucsf}. Across all five settings, we evaluate WT, TC, and ET.

All evaluations cover the 15 nonempty combinations of the four MRI modalities, including the complete set. For the evaluation metrics, we use the DSC and intersection over union (\textbf{IoU}) to measure region overlap, and the 95th-percentile Hausdorff distance (\textbf{HD95}) to assess boundary accuracy. DSC and IoU are reported as percentages, whereas HD95 is computed using physical voxel spacing and reported in millimeters. Further details about data preprocessing are provided in the supplementary material.

\subsection{Implementation Details}

UniME-V2 is implemented in PyTorch 2.13.0 and trained on an NVIDIA RTX 6000 Blackwell GPU. Both stages use random $96 \times 96 \times 96$-voxel crops, with additional random rotations, flips, and intensity adjustments during fine-tuning. Each stage runs for 600 epochs. Pretraining uses a batch size of 8 and 500 iterations per epoch. Fine-tuning uses a batch size of 4 and 250 iterations per epoch. Both stages use AdamW with weight decay $10^{-4}$ and gradient norm clipping at 1.0. Learning rates warm up linearly from $10^{-5}$ to $5 \times 10^{-4}$ for pretraining and $3 \times 10^{-4}$ for fine-tuning over the first 5\% of updates, followed by cosine decay to $10^{-6}$. We train with automatic mixed precision (AMP) and enable PyTorch’s native scaled dot-product attention (SDPA). Moreover, we optimize inference through computational graph simplification, kernel fusion, and model compilation.

\begingroup
\newlength{\UMGResultWidth}
\definecolor{UMGbest}{RGB}{189,224,200}
\definecolor{UMGsecond}{RGB}{226,235,184}
\definecolor{UMGthird}{RGB}{254,247,194}
\providecommand{\UMGfirst}[1]{\cellcolor{UMGbest}\textbf{#1}}
\providecommand{\UMGsecond}[1]{\cellcolor{UMGsecond}#1}
\providecommand{\UMGthird}[1]{\cellcolor{UMGthird}#1}
\providecommand{\UMGfilled}{\ensuremath{\bullet}}
\providecommand{\UMGopen}{\ensuremath{\circ}}
\DeclareRobustCommand{\UMGswatch}[1]{\textcolor{#1}{\rule{1.1ex}{1.1ex}}}
\makeatletter
\newcommand{\UMGspan}[2]{\smash{\raisebox{\dimexpr0pt-(\ht\@arstrutbox+\dp\@arstrutbox)*\numexpr#1-1\relax/2\relax}{#2}}}
\makeatother
\begin{table*}[p]
    \caption{\textbf{Performance comparison (DSC /\%) on BraTS-2025-GLI}}
    \label{tab:brats2025-gli-dsc}
    \vspace{-10pt}
    \centering
    \begingroup
    \fontsize{7.0}{7.1}\selectfont
    \setlength{\tabcolsep}{1.6pt}
    \renewcommand{\arraystretch}{0.98}
    \setlength{\aboverulesep}{0.6pt}\setlength{\belowrulesep}{0.6pt}
    \setlength{\UMGResultWidth}{\dimexpr(\textwidth-24pt-63pt-36\tabcolsep-3\arrayrulewidth)/16\relax}
\begin{tabular}{>{\centering\arraybackslash}m{24pt}|>{\centering\arraybackslash}m{63pt}|*{15}{>{\centering\arraybackslash}m{\UMGResultWidth}}|>{\centering\arraybackslash}m{\UMGResultWidth}}
        \toprule
        \UMGspan{4}{\textbf{Region}} & FLAIR                   & \UMGopen          & \UMGopen          & \UMGopen          & \UMGfilled        & \UMGopen          & \UMGopen          & \UMGfilled        & \UMGopen          & \UMGfilled        & \UMGfilled        & \UMGfilled        & \UMGfilled        & \UMGfilled        & \UMGopen          & \UMGfilled        & \UMGspan{4}{\textbf{Avg.}} \\
                                     & T1                      & \UMGopen          & \UMGopen          & \UMGfilled        & \UMGopen          & \UMGopen          & \UMGfilled        & \UMGfilled        & \UMGfilled        & \UMGopen          & \UMGopen          & \UMGfilled        & \UMGfilled        & \UMGopen          & \UMGfilled        & \UMGfilled        &                            \\
                                     & T1ce                    & \UMGopen          & \UMGfilled        & \UMGopen          & \UMGopen          & \UMGfilled        & \UMGfilled        & \UMGopen          & \UMGopen          & \UMGopen          & \UMGfilled        & \UMGfilled        & \UMGopen          & \UMGfilled        & \UMGfilled        & \UMGfilled        &                            \\
                                     & T2                      & \UMGfilled        & \UMGopen          & \UMGopen          & \UMGopen          & \UMGfilled        & \UMGopen          & \UMGopen          & \UMGfilled        & \UMGfilled        & \UMGopen          & \UMGopen          & \UMGfilled        & \UMGfilled        & \UMGfilled        & \UMGfilled        &                            \\
\bottomrule
    \end{tabular}
    \endgroup
    \par\vspace{2pt}
    \parbox{\linewidth}{\scriptsize\raggedright
        \textit{Note.} Available and missing modalities are denoted by \UMGfilled{} and \UMGopen{}, respectively. \UMGswatch{UMGbest}, \UMGswatch{UMGsecond}, and \UMGswatch{UMGthird} indicate the first-, second-, and third-best results, respectively. Avg. denotes the mean DSC across all 15 modality combinations.
    }
\end{table*}
\endgroup

\begingroup
\definecolor{UMJBest}{RGB}{189,224,200}
\definecolor{UMJSecond}{RGB}{226,235,184}
\definecolor{UMJThird}{RGB}{254,247,194}
\newcommand{\UMJfirst}[1]{\cellcolor{UMJBest}\textbf{#1}}
\newcommand{\UMJsecond}[1]{\cellcolor{UMJSecond}#1}
\newcommand{\UMJthird}[1]{\cellcolor{UMJThird}#1}
\newcommand{\UMJswatch}[1]{\textcolor{#1}{\rule{1.1ex}{1.1ex}}}
\newlength{\UMJResultWidth}
\makeatletter
\newcommand{\UMJspan}[1]{\smash{\raisebox{\dimexpr0pt-(\ht\@arstrutbox+\dp\@arstrutbox)/2-2pt\relax}{#1}}}
\makeatother
\begin{table*}[t]
    \caption{\textbf{Performance comparison (DSC /\%) across the BraTS datasets}}
    \label{tab:brats-multi-dataset}
    \vspace{-5pt}
    \centering
    \begingroup
    \fontsize{8}{9.3}\selectfont
    \renewcommand{\arraystretch}{1.04}
    \setlength{\tabcolsep}{1.6pt}
    \setlength{\aboverulesep}{1pt}\setlength{\belowrulesep}{1pt}
    \setlength{\UMJResultWidth}{\dimexpr(\textwidth-78pt-34\tabcolsep-3\arrayrulewidth)/16\relax}

\begin{tabular}{>{\centering\arraybackslash}m{78pt}|*{4}{>{\centering\arraybackslash}m{\UMJResultWidth}}|*{7}{>{\centering\arraybackslash}m{\UMJResultWidth}}|*{5}{>{\centering\arraybackslash}m{\UMJResultWidth}}}
        \toprule[1pt]
        \UMJspan{\textbf{Method}} & \multicolumn{4}{c|}{\textbf{BraTS-2023-GLI}} & \multicolumn{7}{c|}{\textbf{BraTS-2024-GLI}} & \multicolumn{5}{c}{\textbf{BraTS-2025-MET}}                                                                                                                                                                                                                                                                     \\
        \cmidrule(lr){2-5}\cmidrule(lr){6-12}\cmidrule(lr){13-17}
                                  & \textbf{WT}                                  & \textbf{TC}                                  & \textbf{ET}                                 & \textbf{Avg.}     & \textbf{WT}       & \textbf{TC}       & \textbf{ET}       & \textbf{RC}       & \textbf{NETC}     & \textbf{SNFH}     & \textbf{Avg.}     & \textbf{WT}       & \textbf{TC}       & \textbf{ET}       & \textbf{RC}       & \textbf{Avg.}     \\
        \midrule
        RFNet                     & 87.60                                        & 79.20                                        & 65.65                                       & 77.48             & 80.22             & 46.14             & 45.88             & 60.28             & 60.40             & 77.68             & 61.77             & 56.41             & 47.80             & 43.50             & 58.72             & 51.61             \\
\end{tabular}
    \endgroup
    \par\vspace{2pt}
    \parbox{\linewidth}{\scriptsize\raggedright\textit{Note.} \UMJswatch{UMJBest}, \UMJswatch{UMJSecond}, and \UMJswatch{UMJThird} indicate the first-, second-, and third-best results, respectively. Scores are averaged over all modality combinations. Avg. is the mean across regions.}
\end{table*}
\endgroup

\begingroup
\definecolor{UMOBest}{RGB}{189,224,200}
\definecolor{UMOSecond}{RGB}{226,235,184}
\definecolor{UMOThird}{RGB}{254,247,194}
\newcommand{\UMOfirst}[1]{\cellcolor{UMOBest}\textbf{#1}}
\newcommand{\UMOsecond}[1]{\cellcolor{UMOSecond}#1}
\newcommand{\UMOthird}[1]{\cellcolor{UMOThird}#1}
\newcommand{\UMOswatch}[1]{\textcolor{#1}{\rule{1.1ex}{1.1ex}}}
\newlength{\UMOResultWidth}
\makeatletter
\newcommand{\UMOspan}[1]{\smash{\raisebox{\dimexpr0pt-(\ht\@arstrutbox+\dp\@arstrutbox)/2-2pt\relax}{#1}}}
\makeatother
\begin{table*}[t]
    \caption{\textbf{Performance comparison (DSC /\%) for multi-tumor segmentation and external generalization}}
    \label{tab:goat-generalization}
    \vspace{-5pt}
    \centering
    \begingroup
    \fontsize{8}{9.3}\selectfont
    \renewcommand{\arraystretch}{1.04}
    \setlength{\tabcolsep}{1.6pt}
    \setlength{\aboverulesep}{1pt}\setlength{\belowrulesep}{1pt}
    \setlength{\UMOResultWidth}{\dimexpr(\textwidth-78pt-34\tabcolsep-6\arrayrulewidth)/16\relax}

\begin{tabular}{>{\centering\arraybackslash}m{78pt}|*{3}{>{\centering\arraybackslash}m{\UMOResultWidth}}|*{3}{>{\centering\arraybackslash}m{\UMOResultWidth}}|*{3}{>{\centering\arraybackslash}m{\UMOResultWidth}}|*{3}{>{\centering\arraybackslash}m{\UMOResultWidth}}|*{3}{>{\centering\arraybackslash}m{\UMOResultWidth}}|>{\centering\arraybackslash}m{\UMOResultWidth}}
        \toprule[1pt]
        \UMOspan{\textbf{Method}} & \multicolumn{3}{c|}{\textbf{GLI}} & \multicolumn{3}{c|}{\textbf{MEN}} & \multicolumn{3}{c|}{\textbf{MET}} & \multicolumn{3}{c|}{\textbf{SSA}} & \multicolumn{3}{c|}{\textbf{UCSF}} & \UMOspan{\textbf{Avg.}}                                                                                                                                                                                                         \\
        \cmidrule(lr){2-4}\cmidrule(lr){5-7}\cmidrule(lr){8-10}\cmidrule(lr){11-13}\cmidrule(lr){14-16}
                                  & \textbf{WT}                       & \textbf{TC}                       & \textbf{ET}                       & \textbf{WT}                       & \textbf{TC}                        & \textbf{ET}             & \textbf{WT}       & \textbf{TC}       & \textbf{ET}       & \textbf{WT}       & \textbf{TC}       & \textbf{ET}       & \textbf{WT}       & \textbf{TC}       & \textbf{ET}       &                   \\
        \midrule
        RFNet                     & 88.42                             & 82.39                             & 72.18                             & 45.83                             & 42.94                              & 41.38                   & 53.59             & 48.85             & 44.27             & 85.54             & 71.37             & 63.53             & 87.18             & 53.89             & 51.75             & 62.21             \\
\end{tabular}
    \endgroup
    \par\vspace{2pt}
    \parbox{\linewidth}{\scriptsize\raggedright\textit{Note.}  \UMOswatch{UMOBest}, \UMOswatch{UMOSecond}, and \UMOswatch{UMOThird} indicate the first-, second-, and third-best results, respectively. Scores are averaged over all modality combinations.}
\end{table*}
\endgroup

\subsection{Comparisons With State-of-the-Art Methods}

We compare UniME-V2 with 11 state-of-the-art methods under different missing-modality settings, including RFNet\citep{ding2021rfnet}, mmFormer\citep{zhang2022mmformer}, M$^{3}$AE\citep{liu2023m3ae}, M$^{2}$FTrans\citep{shi2023mftrans}, LS3M\citep{zhang2025incomplete}, IM-Fuse\citep{pipoli2025fuse}, M$^{2}$SegMamba\citep{zhang2025m}, ReMiX-Seg\citep{nghiem2026remix}, MoCaf-Mamba\citep{zhou2026mocaf}, SIUM\citep{baek2026set}, and UniME\citep{song2026uni}. For a fair comparison, all methods are trained using their recommended hyperparameters on the same dataset splits.

\begin{figure*}[!t]
    \centering
    \begin{minipage}[t]{0.48\textwidth}
        \vspace{0pt}
\centering
\includegraphics[width=\linewidth]{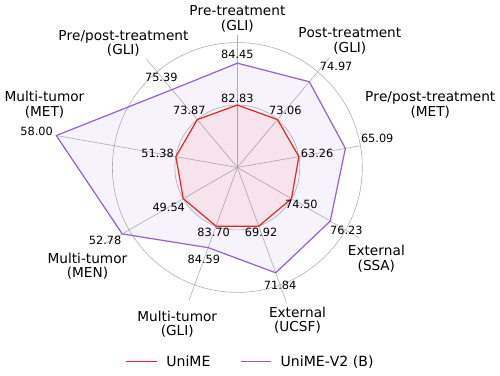}
\caption{\textbf{Mean DSC (\%) of UniME and UniME-V2 (B).} The nine axes correspond to the evaluation settings, with labels reporting the mean DSC across all modality combinations. UniME is anchored at a shared inner radius on each axis, and outward extent reflects the absolute DSC improvement of UniME-V2 (B).}
\label{fig:unime-v2-radar}
    \end{minipage}\hfill
    \begin{minipage}[t]{0.48\textwidth}
        \vspace{0pt}
\centering
\includegraphics[width=\linewidth]{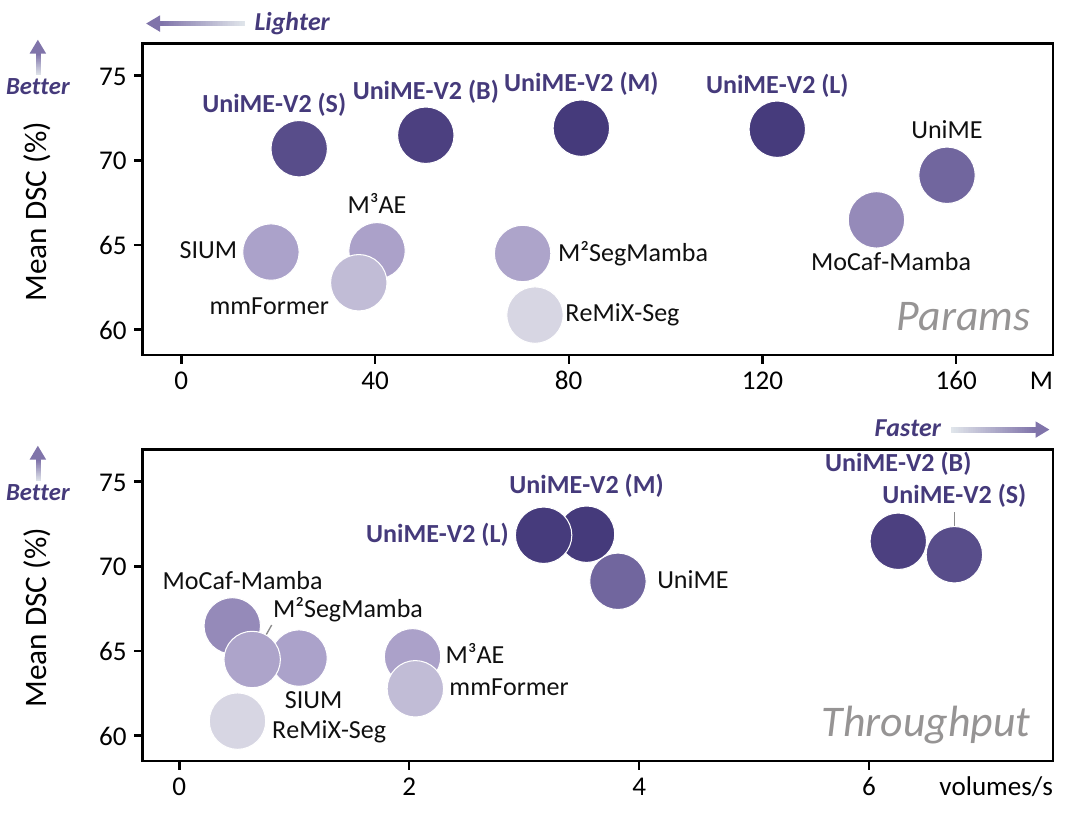}
\caption{\textbf{Segmentation accuracy and model efficiency.} We compare the four UniME-V2 variants and competing methods by plotting mean DSC (\%) against parameter count in millions (top) and throughput in volumes per second (bottom). Each score is averaged over the nine evaluation settings.}
\label{fig:unime-v2-efficiency}
    \end{minipage}
\end{figure*}

Table~\ref{tab:brats2025-gli-dsc} details all 15 modality combinations on BraTS-2025-GLI; Table~\ref{tab:brats-multi-dataset} summarizes average DSC on BraTS-2023-GLI, BraTS-2024-GLI, and BraTS-2025-MET; and Table~\ref{tab:goat-generalization} covers multi-tumor segmentation and zero-shot external generalization. Fig.~\ref{fig:unime-v2-radar} compares the mean DSC of UniME and UniME-V2 (B) across all evaluation settings, while Fig.~\ref{fig:unime-v2-efficiency} illustrates segmentation accuracy and model efficiency.

\begin{figure*}[t]
    \centering
    \includegraphics[width=\textwidth]{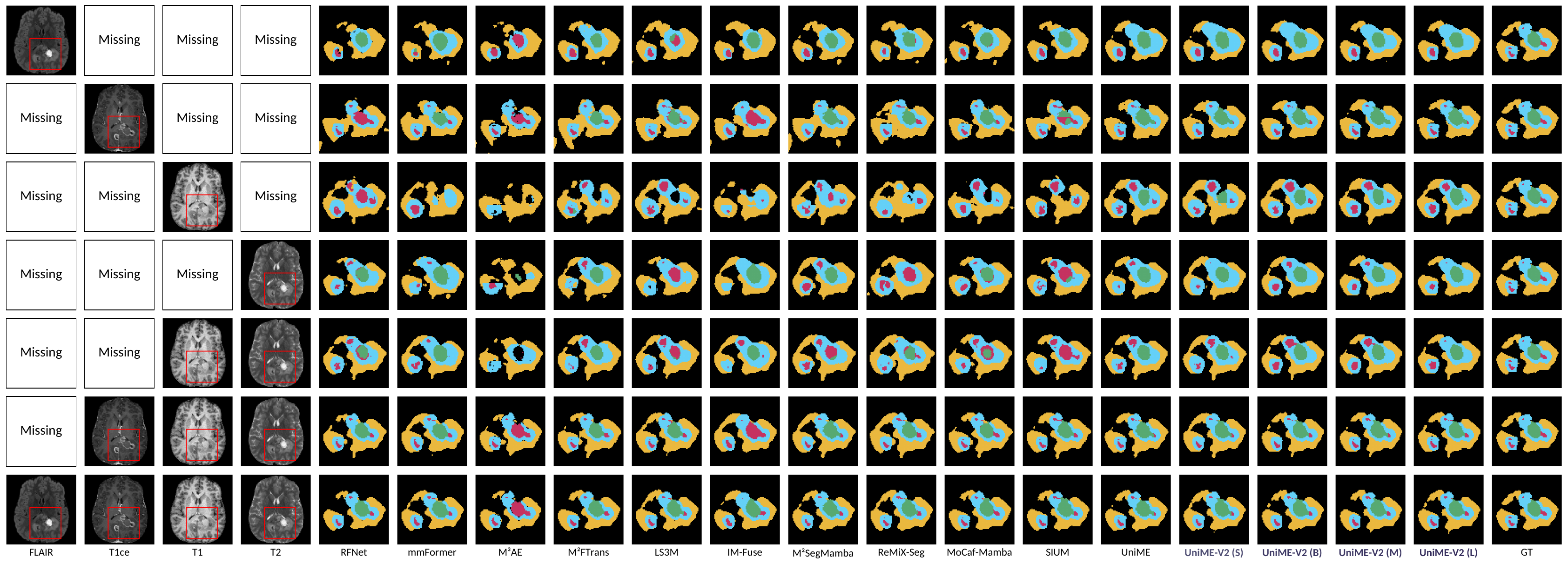}
    \caption{\textbf{Qualitative glioma segmentation under different MRI modality combinations.} \legendsquare{colorNCRNET}, \legendsquare{colorET}, \legendsquare{colorEdema}, and \legendsquare{colorRC} indicate the NETC, ET, SNFH, and RC regions, respectively. ``Missing'' denotes unavailable modalities. Each row shows the same slice with a different set of available inputs. Red boxes mark the region enlarged in the segmentation masks. The rightmost column shows the ground truth (GT).}
    \label{fig:segmentation-gli}
\end{figure*}
\begin{figure*}[t]
    \centering
    \includegraphics[width=\textwidth]{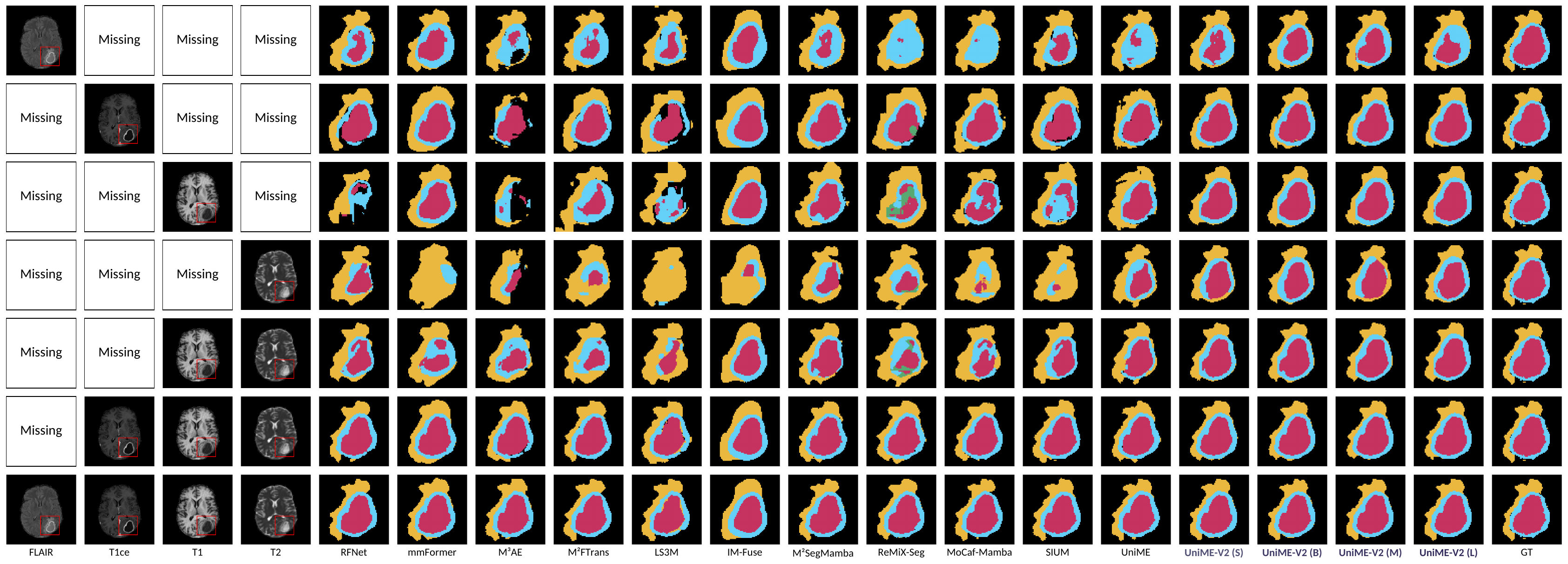}
    \caption{\textbf{Qualitative brain metastasis segmentation under different MRI modality combinations.} \legendsquare{colorNCRNET}, \legendsquare{colorET}, \legendsquare{colorEdema}, and \legendsquare{colorRC} indicate the NETC, ET, SNFH, and RC regions, respectively. ``Missing'' denotes unavailable modalities. Each row shows the same slice with a different set of available inputs. Red boxes mark the region enlarged in the segmentation masks. The rightmost column shows the ground truth (GT).}
    \label{fig:segmentation-met}
\end{figure*}

As shown in Table~\ref{tab:brats2025-gli-dsc}, Table~\ref{tab:brats-multi-dataset} and Table~\ref{tab:goat-generalization}, UniME-V2 achieves competitive segmentation performance across different tumor types and evaluation settings, particularly under incomplete modality combinations. In addition, UniME-V2 improves RC segmentation on BraTS-2025-GLI and BraTS-2025-MET, which mix pre-treatment and post-treatment scans. Since RC is a post-treatment region, it is absent in pre-treatment scans and thus not present in every case. This gain suggests that our input-adaptive presence gating helps suppress false positives.

As shown in Fig.~\ref{fig:unime-v2-radar} and Fig.~\ref{fig:unime-v2-efficiency}, UniME-V2 outperforms the compared baselines across all four sizes with comparable or fewer parameters. With our inference optimizations, even UniME-V2 (L) maintains competitive throughput compared with other methods. Overall, through our redesign, UniME-V2 delivers consistent improvements and achieves a better balance between accuracy and efficiency. Additional results are provided in the supplementary material.

Fig.~\ref{fig:segmentation-gli} and Fig.~\ref{fig:segmentation-met} show qualitative predictions for a glioma and a brain metastasis across seven modality combinations. As indicated by the red boxes, the metastasis covers a smaller region than the glioma. Across both cases, UniME-V2 yields more accurate segmentation results, particularly when fewer modalities are available.

\FloatBarrier

\renewcommand{\dbltopfraction}{0.92}
\renewcommand{\textfraction}{0.05}
\setlength{\dbltextfloatsep}{1.55\baselineskip plus 0.8\baselineskip minus 0.4\baselineskip}
\makeatletter
\setlength{\@dblfptop}{0pt}
\setlength{\@dblfpsep}{10pt}
\setlength{\@dblfpbot}{0pt plus 1fil}
\makeatother

\subsection{Ablation Studies}

Our preliminary version UniME~\citep{song2026uni} has provided ablation studies on hyperparameters, including the patch masking ratio, number of register tokens, patch size, and crop size. UniME-V2 retains these configurations. Here, we delve deeper into the mechanism behind two-stage heterogeneous learning and examine how this design affects representation learning. In addition, we provide a more detailed analysis of our step-by-step redesign from UniME to UniME-V2. Ablations are conducted on BraTS-2025-GLI using UniME-V2 (B) under the same training settings.

\begin{figure*}[!t]
    \centering
    \includegraphics[width=1.0\textwidth]{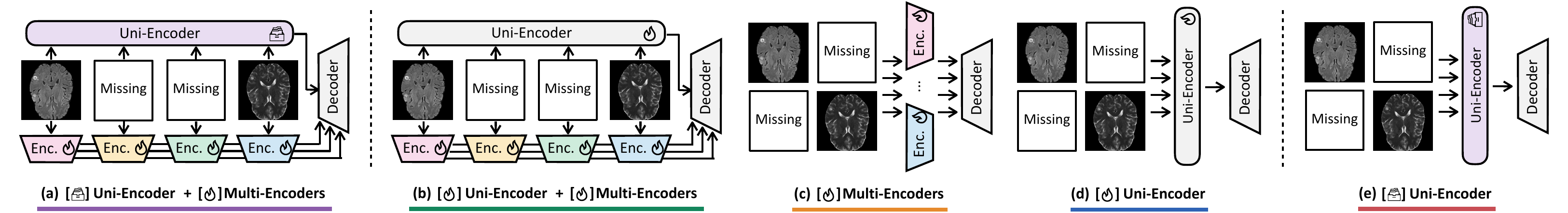}
    \caption{\textbf{Ablation variants for two-stage heterogeneous learning.} Underline colors correspond to the variant markers in Table~\ref{tab:ablation-encoder-architecture}. \raisebox{-0.18em}{\includegraphics[height=1em]{archive.pdf}} marks modules initialized from pretrained weights, whereas \raisebox{-0.18em}{\includegraphics[height=1em]{flame.pdf}} indicates modules trained from scratch.}
    \label{fig:ablation-architectures}
\end{figure*}

\begin{table*}[t]
    \caption{\textbf{Ablation on the two-stage heterogeneous learning framework.}}
    \label{tab:ablation-encoder-architecture}
    \centering
    \begingroup
    \definecolor{archA}{RGB}{140,92,170}
    \definecolor{archB}{RGB}{20,134,92}
    \definecolor{archC}{RGB}{230,138,45}
    \definecolor{archD}{RGB}{47,99,181}
    \definecolor{archE}{RGB}{200,78,85}
    \definecolor{archReference}{HTML}{ECE9F5}
    \definecolor{archEncoders}{RGB}{224,241,230}
    \definecolor{archTransfer}{RGB}{237,225,233}
    \definecolor{archGain}{RGB}{0,137,72}
    \definecolor{archLoss}{RGB}{220,49,71}
    \newcommand{\archSwatch}[1]{\begingroup
        \setlength{\fboxsep}{0pt}\setlength{\fboxrule}{.5pt}\raisebox{.05ex}{\fcolorbox{black}{#1}{\rule{0pt}{1.15ex}\rule{1.15ex}{0pt}}}\endgroup}
    \newcommand{\archIcon}[1]{\raisebox{-.14em}{\includegraphics[height=1em]{#1.pdf}}}
    \newcommand{\archVariant}[4][]{\archSwatch{#2}\hspace{.22em}\makebox[1.30em][l]{{#1(#3)}}\makebox[1.48em][l]{{#1w/}}\makebox[1.12em][c]{\archIcon{#4}}}
    \newcommand{\archOn}{\ensuremath{\bullet}}
    \newcommand{\archOff}{\ensuremath{\circ}}
    \newcommand{\archDelta}[2]{\,\textcolor{#1}{\fontsize{6.8}{7}\selectfont\ensuremath{#2}}}
    \newcommand{\archUp}[1]{\archDelta{archGain}{+#1}}
    \newcommand{\archDown}[1]{\archDelta{archLoss}{-#1}}
    \newcommand{\archGroupRule}{\specialrule{\lightrulewidth}{1.5pt}{1.5pt}}
    \newcommand{\archPair}[1]{\cellcolor{archEncoders}#1}
    \setlength{\tabcolsep}{3pt}
    \setlength{\aboverulesep}{0pt}\setlength{\belowrulesep}{0pt}
    \renewcommand{\arraystretch}{1.20}
    \fontsize{8.3}{10}\selectfont
    \resizebox{\textwidth}{!}{
\begin{tabular}{c|*{3}{>{\centering\arraybackslash}m{8.75em}}|*{6}{c}|cc}
            \toprule[1pt]
                                                       & \multicolumn{3}{c|}{\textbf{Components}}
                                                       & \multicolumn{6}{c|}{\textbf{Average Region DSC (\%)}}
                                                       & \multicolumn{2}{c}{\textbf{Overall Mean}}                                                                                                                                                                                                            \\
            \cmidrule(lr){2-4}\cmidrule(lr){5-10}\cmidrule(lr){11-12}
            \smash{\raisebox{.75ex}{\textbf{Variant}}}
                                                       & \mbox{\textbf{Uni-Encoder}}                                    & \mbox{\textbf{Multi-Encoders}}
                                                       & \archIcon{flame}\,\ensuremath{\rightarrow}\,\archIcon{archive}
                                                       & \textbf{WT}                                                    & \textbf{TC}                    & \textbf{ET}
                                                       & \textbf{RC}                                                    & \textbf{NETC}                  & \textbf{SNFH}                   & \textbf{Predicted}   & \textbf{Evaluation}                                                                       \\
            \archGroupRule
            \rowcolor{archReference}
            \archVariant[\bfseries]{archA}{a}{archive} & \archOn                                                        & \archOn                        & \archOn
                                                       & \textbf{86.58}                                                 & \textbf{71.00}                 & \textbf{66.83}                  & \textbf{79.88}       & \textbf{67.79}       & \textbf{80.25}       & \textbf{73.69}       & \textbf{75.39}       \\
\end{tabular}}
    \par\vspace{2pt}
    \parbox{\linewidth}{\scriptsize\raggedright
        \textit{Note.} UniME-V2 (B) is highlighted with a {\setlength{\fboxsep}{1.2pt}\colorbox{archReference}{\textbf{purple}}} background. \textcolor{archLoss}{Red} annotations denote decreases in percentage points relative to UniME-V2 (B). w/\,\archIcon{archive} and w/\,\archIcon{flame} denote variants with and without the pretrained Uni-Encoder-V2, respectively, corresponding to the \archIcon{flame}\,\ensuremath{\rightarrow}\,\archIcon{archive} column. Region scores are averaged over all modality combinations; Predicted averages ET, RC, NETC, and SNFH, whereas Evaluation averages all six regions.}
    \endgroup
\end{table*}

\begin{figure*}[!t]
    \centering
    \includegraphics[width=1.0\textwidth]{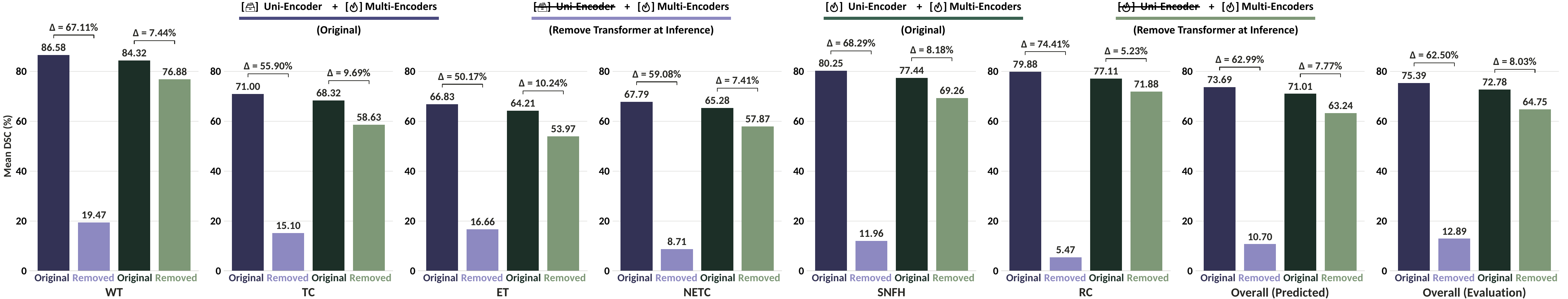}
    \caption{\textbf{Effect of replacing Uni-Encoder-V2 Transformer blocks with identity mappings at inference.} Colored strips match variants (a) and (b) in Fig.~\ref{fig:ablation-architectures}, with lighter shades indicating Transformer removal. $\Delta$ denotes the absolute drop in DSC in percentage points.}
    \label{fig:transformer-identity}
\end{figure*}

\begin{figure*}[t]
    \centering
    \includegraphics[width=\textwidth]{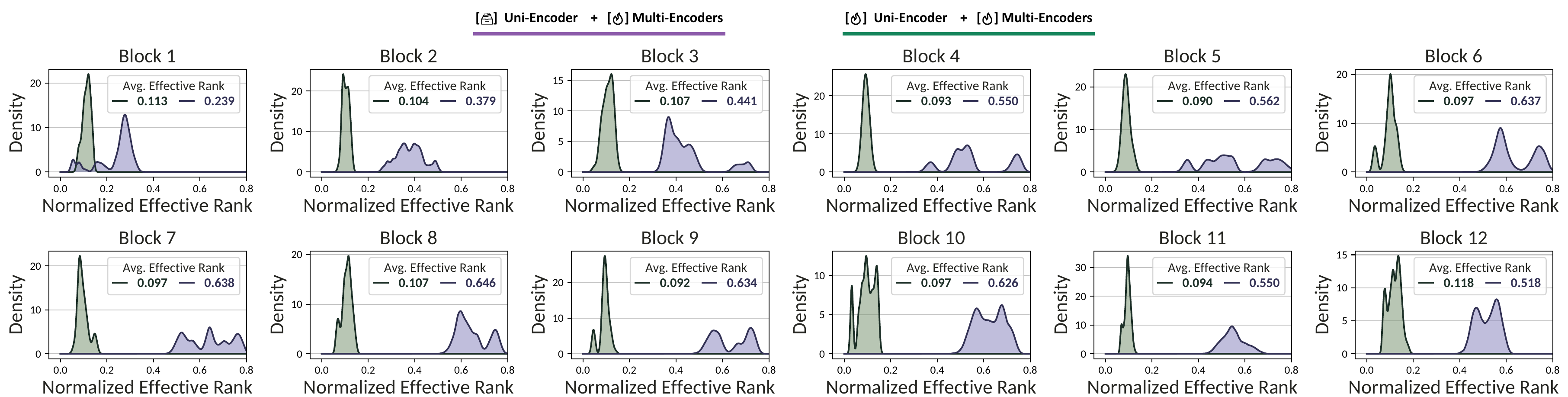}
    \caption{\textbf{Normalized effective rank distributions across the 12 Uni-Encoder-V2 Transformer blocks.} Colored strips and density curves match variants (a) and (b) in Fig.~\ref{fig:ablation-architectures}. A rightward shift indicates a higher effective rank, reflecting more diverse representations.}
    \label{fig:uniencoder-block-rank}
\end{figure*}

\setlength{\parskip}{0pt}
\textbf{Effectiveness of two-stage heterogeneous learning.} Two-stage heterogeneous learning separates representation learning from task-specific modeling in both architectural design and training stages. To evaluate this framework, we construct five ablation variants based on UniME-V2 (B). Fig.~\ref{fig:ablation-architectures} illustrates these variants and Table~\ref{tab:ablation-encoder-architecture} reports their results. Combining the Uni-Encoder and Multi-Encoders from scratch in (b) outperforms either branch alone, yet still trails the pretrained Uni-Encoder alone.
With the same architecture, variant (a) scores 2.61 percentage points higher than (b) in mean DSC across the six regions. Moreover, compared with (e), adding Multi-Encoders in (a) mainly improves finer subregions, indicating that the Multi-Encoders provide fine-grained refinement.

\textbf{Mechanism of two-stage heterogeneous learning.}~
We now investigate the mechanism behind two-stage heterogeneous learning by examining our shortcut hypothesis and how pretraining shapes representation evolution.\par
\setlength{\parskip}{0ex plus 0.2ex minus 0.1ex}

\begin{figure*}[t]
    \centering
    \includegraphics[width=1.0\textwidth]{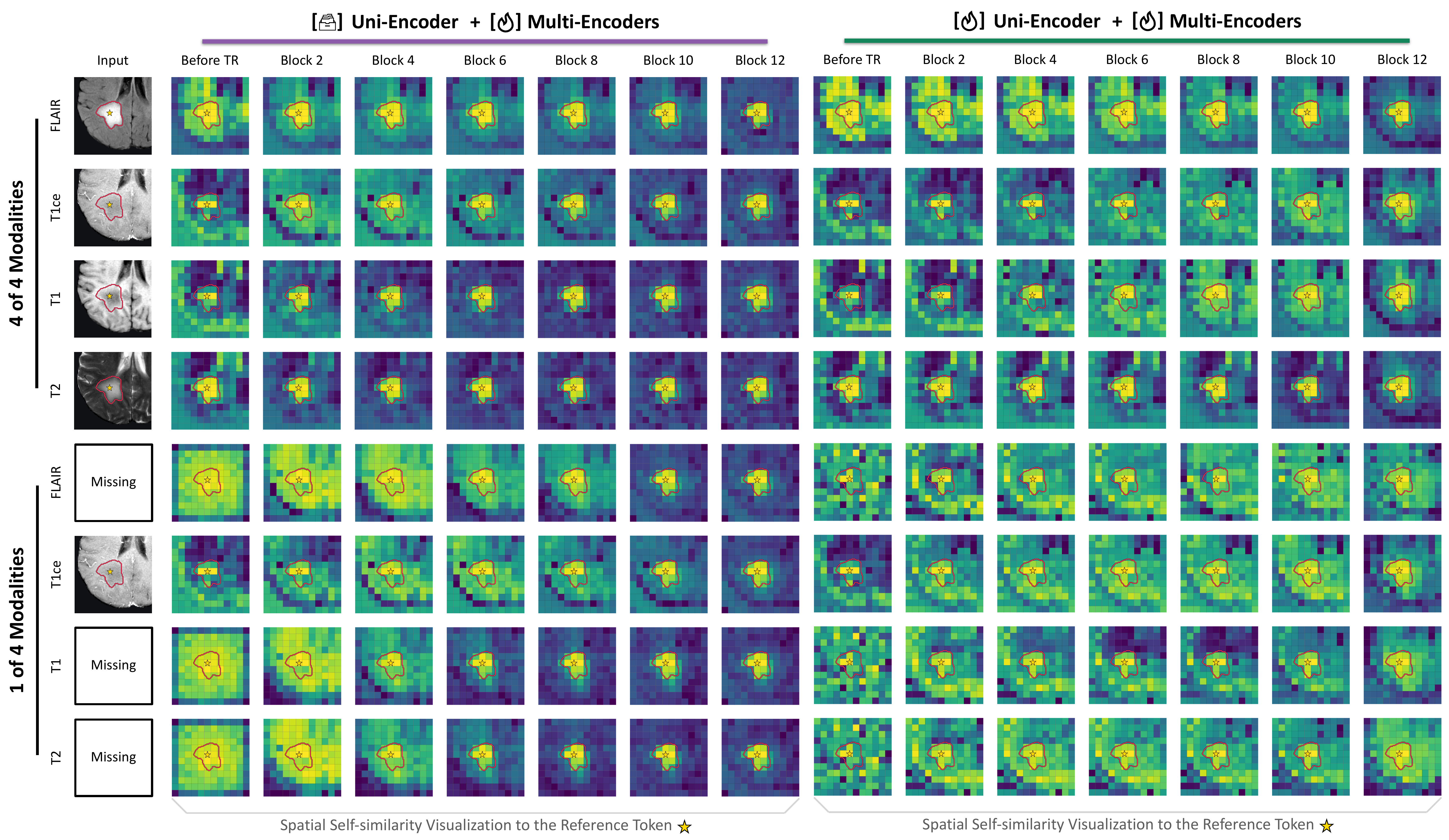}
    \caption{\textbf{Spatial cosine similarity across Uni-Encoder-V2 Transformer blocks.} Colored strips match variants (a) and (b) in Fig.~\ref{fig:ablation-architectures}. Rows correspond to the four modality streams under complete (top) and incomplete (bottom) inputs, where ``Missing'' denotes unavailable modalities. Brighter colors indicate higher similarity to the reference token~\raisebox{-0.14em}{\includegraphics[height=1em]{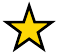}}, and red contours outline the tumor region.}
    \label{fig:two-stage-hetero-cosine}
\end{figure*}
\begin{figure*}[t]
    \centering
    \includegraphics[width=\textwidth]{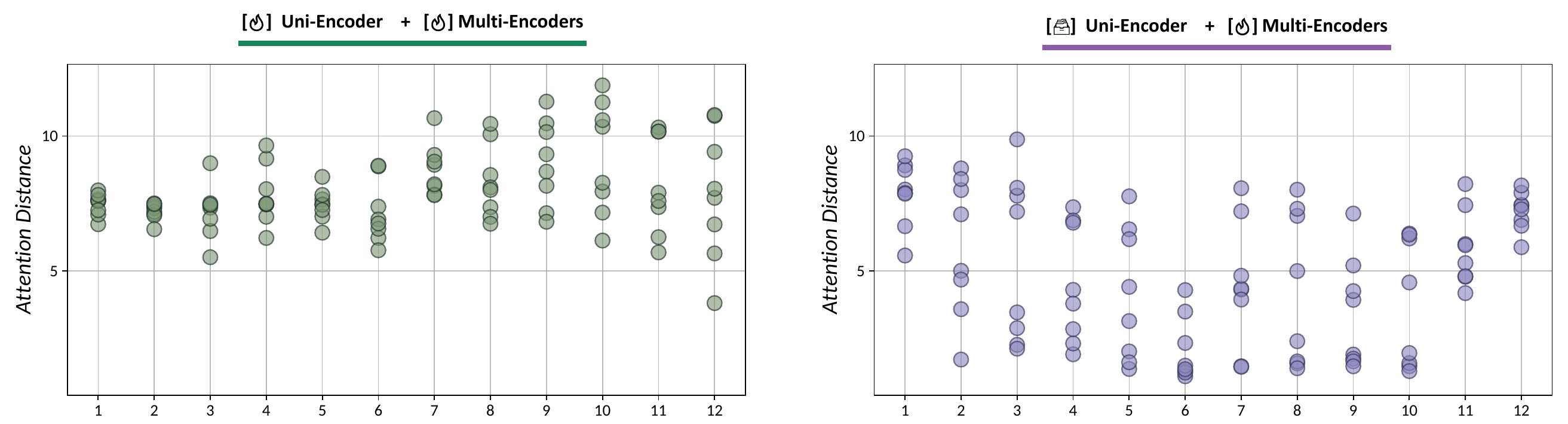}
    \caption{\textbf{Attention distance across Uni-Encoder-V2 Transformer blocks.} Colored strips match variants (a) and (b) in Fig.~\ref{fig:ablation-architectures}. The horizontal axis indexes the 12 Transformer blocks, and each point represents one attention head, showing its average attention distance in 3D patch units. Lower values indicate more localized attention, whereas higher values reflect broader global interactions.}
    \label{fig:attention-distance}
\end{figure*}

\renewcommand{\dbltopfraction}{0.8}
\renewcommand{\textfraction}{0.1}
\setlength{\dbltextfloatsep}{1.55\baselineskip plus 0.2\baselineskip minus 0.4\baselineskip}

In Sec.~\ref{sec:introduction}, we proposed the shortcut hypothesis: when trained from scratch, the Multi-Encoders and their skip connections create a shortcut that reduces reliance on Uni-Encoder-V2, whereas two-stage heterogeneous learning mitigates it by establishing Uni-Encoder-V2 in a leading role. To test this on variants (a) and (b), which share the same architecture and differ only in Stage~1 pretraining, we replace the Transformer blocks of Uni-Encoder-V2 with identity mappings at inference. In Fig.~\ref{fig:transformer-identity}, mean DSC drops by 62.50 percentage points for (a) and 8.03 percentage points for (b), with a larger drop for (a) across all six regions. This contrast shows that Uni-Encoder-V2 plays very different roles in the two variants, supporting our hypothesis.

We next examine how two-stage heterogeneous learning reshapes representation evolution. Fig.~\ref{fig:uniencoder-block-rank} evaluates representational diversity through the normalized effective rank distributions for attention values ($V$) across Transformer blocks~\citep{roy2007effective, garrido2023rankme, tang2025hi}. Fig.~\ref{fig:two-stage-hetero-cosine} illustrates how spatial cosine similarity evolves across depth in each modality stream under complete and incomplete modality combinations. Fig.~\ref{fig:attention-distance} presents a head-wise attention distance analysis across all blocks, quantifying how far each token attends in the spatial domain~\citep{dosovitskiy2020image, raghu2021vision, xie2023revealing}.

In terms of effective rank (Fig.~\ref{fig:uniencoder-block-rank}), variant (a) shows a clear rightward shift and spans a broader range than variant (b), indicating richer and more diverse representations.

\begin{table*}[t]
    \caption{\textbf{Detailed results along the design roadmap from UniME to UniME-V2.}}
    \label{tab:design-roadmap-ablation}
    \centering
    \begingroup
    \definecolor{roadStageOne}{RGB}{244,222,219}
    \definecolor{roadStageTwo}{RGB}{255,252,229}
    \definecolor{roadAlignment}{RGB}{255,242,230}
    \definecolor{roadBaseline}{HTML}{F5F5F5}
    \definecolor{roadScaleS}{HTML}{F7F6FA}
    \definecolor{roadScaleB}{HTML}{ECE9F5}
    \definecolor{roadScaleM}{HTML}{E1DDED}
    \definecolor{roadScaleL}{HTML}{D7D1E8}
    \newcommand{\roadStar}{\raisebox{-.09ex}{\includegraphics[height=1.30ex]{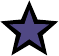}}}
    \definecolor{roadGain}{RGB}{0,137,72}
    \definecolor{roadLoss}{RGB}{220,49,71}
    \newcommand{\roadOn}{\ensuremath{\bullet}}
    \newcommand{\roadOff}{\ensuremath{\circ}}
    \newcommand{\roadDelta}[2]{\,\textcolor{#1}{\fontsize{6.8}{7}\selectfont\ensuremath{#2}}}
    \newcommand{\roadUp}[1]{\roadDelta{roadGain}{+#1}}
    \newcommand{\roadDown}[1]{\roadDelta{roadLoss}{-#1}}
    \newcommand{\roadRule}{\specialrule{\lightrulewidth}{1.5pt}{1.5pt}}
    \setlength{\aboverulesep}{0pt}\setlength{\belowrulesep}{0pt}
    \setlength{\tabcolsep}{2.8pt}
    \fontsize{8.3}{10}\selectfont
    \renewcommand{\arraystretch}{1.20}
    \resizebox{\textwidth}{!}{
\begin{tabular}{*{4}{>{\centering\arraybackslash}m{5.15em}}|c|*{6}{c}|cc}
            \toprule[1pt]
            \multicolumn{4}{c|}{\textbf{Components}}              &
            \multirow{2}{*}{\textbf{Roadmap}}                     &
            \multicolumn{6}{c|}{\textbf{Average Region DSC (\%)}} &
            \multicolumn{2}{c}{\textbf{Overall Mean}}                                                                                                                                                                                                                                                                                                                                                                                                                               \\
            \cmidrule(lr){1-4}\cmidrule(lr){6-11}\cmidrule(lr){12-13}\addlinespace[1.3pt]
            \textbf{Stage 1}                                      & \textbf{Stage 2}                & \textbf{Alignment}               & \textbf{Scale}                &
                                                                  &
            \textbf{WT}                                           & \textbf{TC}                     & \textbf{ET}                      & \textbf{RC}                   & \textbf{NETC}                                              & \textbf{SNFH}               &
            \textbf{Predicted}                                    & \textbf{Evaluation}                                                                                                                                                                                                                                                                                                                                                                                             \\
\end{tabular}}
    \par\vspace{2pt}
    \parbox{\linewidth}{\scriptsize\raggedright
        \textit{Note.} UniME is marked with a {\setlength{\fboxsep}{1.2pt}\colorbox{roadBaseline}{\textbf{gray}}} background, and the four UniME-V2 variants are shaded in {\setlength{\fboxsep}{1.2pt}\colorbox{roadScaleB}{\textbf{purple}}}. \textcolor{roadGain}{Green} and \textcolor{roadLoss}{red} annotations denote increases and decreases, respectively, in percentage points relative to UniME. \roadStar{} indicates the selected configurations along the roadmap (Fig.~\ref{fig:roadmap}). Region scores are averaged over all modality combinations. Predicted averages ET, RC, NETC, and SNFH, whereas Evaluation averages all six regions.}
    \endgroup
\end{table*}
\begin{figure*}[t]
    \centering
    \includegraphics[width=\textwidth]{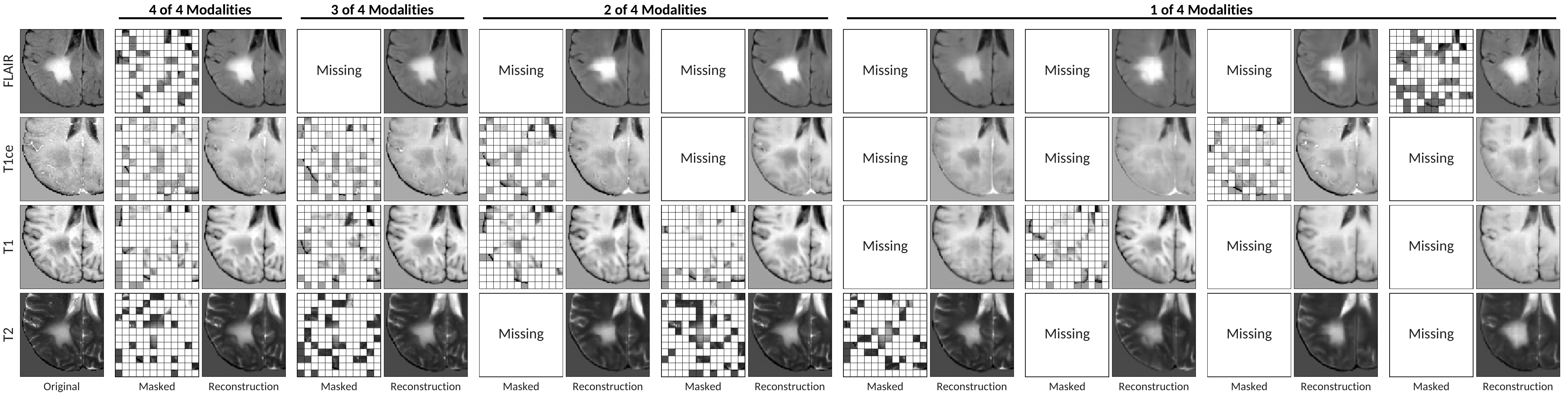}
    \caption{\textbf{Stage~1 MRI reconstruction with Uni-Encoder-V2.} The leftmost column shows the original FLAIR, T1ce, T1, and T2 slices. Each subsequent pair shows the masked input and its reconstruction for a different MRI modality combination. ``Missing'' denotes unavailable modalities, and patches are masked independently in each available modality.}
    \label{fig:reconstruction-results}
\end{figure*}

A complementary pattern appears in Fig.~\ref{fig:two-stage-hetero-cosine}: under both complete and incomplete inputs, variant (a) forms more organized representations, whereas similarity in variant (b) remains diffuse and noisy. Interestingly, when only T1ce is available, representation evolution in variant (a) is not dominated by the T1ce stream alone. Instead, after the first few blocks, even the missing streams converge toward their complete-modality patterns, whereas variant (b) shows no such convergence. This memory-like behavior suggests that Uni-Encoder-V2 effectively models cross-modal complementarity under two-stage heterogeneous learning.

In Fig.~\ref{fig:attention-distance}, variant (a) shows a locality inductive bias consistent with prior work~\citep{xie2023revealing,tang2025hi}, but crucially, it also maintains broader head diversity than variant (b). Specifically, across early and intermediate blocks, heads in variant (a) span both local and global ranges, whereas those in variant (b) remain clustered at large distances.

\textbf{Analysis of the step-by-step redesign.}~
Table~\ref{tab:design-roadmap-ablation} complements Fig.~\ref{fig:roadmap} with detailed results along the design roadmap from UniME to UniME-V2. Across these steps, the Stage~1 and Stage~2 redesigns already outperform UniME with fewer parameters. Notably, two-stage objective alignment yields the largest improvement, highlighting the importance of continuing representation learning during fine-tuning. UniME-V2 (S) gains 0.90\% over UniME in mean DSC, and UniME-V2 (L) scores highest in all six regions.

As discussed in Sec.~\ref{sec:uni-encoder-v2}, Uni-Encoder-V2 limits Stage~1 modality masking to $M=1$ since independent patch masking already creates diverse local modality combinations. Fig.~\ref{fig:reconstruction-results} shows that the pretrained Uni-Encoder-V2 can still reconstruct all four modalities even when two or three are entirely missing. This suggests that it generalizes to modality combinations unseen at the volume level during pretraining, further supporting our choice of $M=1$.

\makeatletter
\setlength{\@dblfptop}{0pt plus 1fil}
\setlength{\@dblfpsep}{0.75\baselineskip plus 2fil}
\setlength{\@dblfpbot}{0pt plus 1fil}
\makeatother

\section{Conclusion}
\label{sec:conclusion}

In this paper, we dive into the mechanism behind two-stage heterogeneous learning and introduce the UniME-V2 family for incomplete modality learning. Despite the empirical success of UniME, there remains limited understanding of how it works.
To this end, we propose and empirically examine a shortcut hypothesis, revealing the central role of unified representation learning. This understanding paves the way for further unlocking the potential of this framework. Building on this insight, we redesign UniME step by step and scale UniME-V2 to four sizes, achieving strong performance with a favorable accuracy-complexity trade-off.

Moreover, we expand the evaluation to pre-treatment, post-treatment, and mixed clinical settings across multiple tumor types. We further assess unified multi-tumor segmentation and zero-shot external generalization. To our knowledge, many of these settings are examined for the first time in this field. We believe that UniME-V2 offers a strong foundation for future work and will encourage broader exploration of two-stage heterogeneous learning across incomplete multimodal tasks.

\section*{Acknowledgments}
This work was supported in part by the National Natural Science Foundation of China under Grants 62372269, 12426310, and 12371492; in part by the National Key Research and Development Program of China under Grant 2021YFA1000202; and in part by the Shandong Province Natural Science Foundation under Grants ZR2025MS70.

\IEEEtriggeratref{69}

\clearpage
\makeatletter
\let\@combinedblfloats\suppCombinedFloats
\twocolumn[{
      \pdfbookmark[0]{Supplementary Material}{supplementary-material}
      \begin{center}
        {\sffamily\fontsize{18}{22}\selectfont \@title\par}
        \vspace{4pt}
        {\sffamily\fontsize{13}{16}\selectfont Supplementary Material\par}
        \vspace{5pt}
        \IEEEcompsocdiamondline
      \end{center}
    }]
\makeatother
\raggedbottom
\markboth{}{}
\pagestyle{headings}
\thispagestyle{headings}

\setcounter{section}{0}
\setcounter{subsection}{0}
\renewcommand{\thesection}{S\arabic{section}}
\renewcommand{\thesubsection}{S\arabic{section}.\arabic{subsection}}
\renewcommand{\theHsection}{S\arabic{section}}
\renewcommand{\theHsubsection}{S\arabic{section}.\arabic{subsection}}

\definecolor{fullBest}{RGB}{189,224,200}
\definecolor{fullSecond}{RGB}{226,235,184}
\definecolor{fullThird}{RGB}{254,247,194}
\newcommand{\fullFirst}[1]{\cellcolor{fullBest}\textbf{#1}}
\newcommand{\fullSecond}[1]{\cellcolor{fullSecond}#1}
\newcommand{\fullThird}[1]{\cellcolor{fullThird}#1}
\newcommand{\fullFilled}{\ensuremath{\bullet}}
\newcommand{\fullOpen}{\ensuremath{\circ}}
\newcommand{\fullSwatch}[1]{\textcolor{#1}{\rule{1.1ex}{1.1ex}}}
\makeatletter
\newcommand{\fullSpan}[2]{\smash{\raisebox{\dimexpr0pt-(\ht\@arstrutbox+\dp\@arstrutbox)*\numexpr#1-1\relax/2\relax}{#2}}}
\makeatother

\definecolor{SummaryBestColor}{RGB}{189,224,200}
\definecolor{SummarySecondColor}{RGB}{226,235,184}
\definecolor{SummaryThirdColor}{RGB}{254,247,194}
\newcommand{\SummaryFirst}[1]{\cellcolor{SummaryBestColor}\textbf{#1}}
\newcommand{\SummarySecond}[1]{\cellcolor{SummarySecondColor}#1}
\newcommand{\SummaryThird}[1]{\cellcolor{SummaryThirdColor}#1}
\newcommand{\SummarySwatch}[1]{\textcolor{#1}{\rule{1.1ex}{1.1ex}}}
\makeatletter
\newcommand{\SummarySpan}[1]{\smash{\raisebox{\dimexpr0pt-(\ht\@arstrutbox+\dp\@arstrutbox)/2-2pt\relax}{#1}}}
\makeatother

\makeatletter
\newcommand{\suppTableCaptionType}{\def\@captype{table}}
\makeatother

\newsavebox{\suppTableBox}
\newcommand{\suppTablePage}[2]{%
  \begin{table*}[!p]
    #1%
    \sbox{\suppTableBox}{\begin{minipage}{\textwidth}%
        #2%
      \end{minipage}}%
    \centering
    \ifdim\dimexpr\ht\suppTableBox+\dp\suppTableBox\relax>\textheight
      \resizebox*{!}{\dimexpr\textheight-1pt\relax}{\usebox{\suppTableBox}}%
    \else
      \usebox{\suppTableBox}%
    \fi
  \end{table*}%
}

This supplementary material details datasets, preprocessing, inference settings, and evaluation metrics, and reports statistical analysis and extended quantitative results across all modality combinations.

\section{Datasets and Preprocessing}
\label{sec:supp-datasets}

In the following, we supplement Table~\ref{tab:datasets} with the preprocessing pipeline, data splits, and dataset-specific handling across all seven brain MRI datasets. Table~\ref{tab:supp-datasets-preprocessing} summarizes these configurations side by side.

All seven datasets already provide four co-registered MRI sequences, which we reorient to canonical RAS and stack as FLAIR, T1ce, T1, and T2. For each scan, we define the brain support as the union of nonzero voxels across channels. We apply per-channel z-score normalization within this support and preserve exact zeros outside. Each volume is then cropped to the bounding box of its raw nonzero support. Because several competing methods use a $128\times 128\times 128$ crop size, we symmetrically zero-pad any spatial axis shorter than 128 voxels to 128. All compared methods share these preprocessed volumes and dataset splits. UniME-V2 uses $96\times 96\times 96$ crops, whereas each competing method retains its original crop-size setting.

All datasets follow the splits or zero-shot test settings in Table~\ref{tab:supp-datasets-preprocessing}. Except for BraTS-2025-MET, they retain their original 1-mm isotropic spacing without resampling. In addition, we provide further details on the preprocessing and data splits for the following datasets.

\textbf{BraTS-2025-GLI~\citep{aboian2025miccai}:} This dataset contains 2,872 publicly available labeled scans from 1,830 patients. Because it includes both pre- and post-treatment scans and some patients appear in both stages, we perform patient-level splitting to ensure a fair evaluation. Specifically, patients are stratified by treatment status: pre-treatment only, post-treatment only, or both. All scans from the same patient or an identified duplicate-input group remain in the same split at an approximate 7:1:2 ratio. This partition yields 2,014 training, 280 validation, and 578 test scans (247 pre-treatment and 331 post-treatment) from 1,286, 178, and 366 patients, respectively.

\textbf{BraTS-2025-MET~\citep{maleki2025analysis}:} Unlike the other BraTS datasets, this dataset does not have uniform $(1.00, 1.00, 1.00)$~mm voxel spacing across scans. Moreover, its original scans vary in spatial dimensions, requiring standardized resampling. Because brain metastases are typically small, we adopt the automatic planning strategy of nnU-Net~\citep{isensee2021nnu} to determine the target spacing. Specifically, we resample all volumes to $(0.86, 0.90, 1.00)$~mm using linear interpolation for images and nearest-neighbor interpolation for labels.

From the 1,296 publicly labeled scans, we exclude two cases containing undefined label values and divide the remaining 1,294 scans (809 patients) at a 7:1:2 ratio with patient-level and duplicate-input grouping. This partition yields 906 training, 129 validation, and 259 test scans from 575, 79, and 155 patients, respectively.

\textbf{BraTS-2024-GoAT~\citep{conte2024bratsgoat}:} This dataset contains 1,351 publicly labeled scans that are heavily imbalanced across tumor types, comprising 1,251 gliomas (GLI), 50 meningiomas (MEN), and 50 brain metastases (MET). To preserve this distribution across partitions, we stratify the 7:1:2 split by tumor type, yielding 946 training, 135 validation, and 270 internal test scans. This test set consists of 250 GLI, 10 MEN, and 10 MET scans. MEN and MET each have only 50 labeled scans in total, leaving limited tumor-specific data for training. To some extent, separate evaluation on these two subsets also reflects how well each method performs in small-sample settings.

\textbf{UCSF-PDGM~\citep{calabrese2022ucsf}:} This dataset contains 501 publicly labeled scans from 495 patients and serves as a zero-shot test set for models trained on BraTS-2024-GoAT. Because subsequent BraTS releases incorporated part of UCSF-PDGM, we use official TCIA metadata to identify potential overlaps and avoid data leakage. Accordingly, we exclude 298 scans present in BraTS-2024-GoAT together with 4 follow-up scans from the same patients, retaining 199 scans for testing. Although this filtering cannot guarantee fully disjoint source institutions from BraTS, evaluating on an independently curated dataset still provides a useful assessment of external generalization.

\begin{table*}[t]
    \centering
    \caption{\textbf{Preprocessing settings and data splits across the seven brain MRI datasets.}}
    \label{tab:supp-datasets-preprocessing}
    \begingroup
    \fontsize{8}{10}\selectfont
    \setlength{\tabcolsep}{3pt}
    \setlength{\aboverulesep}{0pt}
    \setlength{\belowrulesep}{0pt}
    \renewcommand{\arraystretch}{1.30}
    \resizebox{\textwidth}{!}{
\begin{tabular}{@{}l|ccc|ccc|rrr@{}}
            \specialrule{1pt}{0pt}{2pt}
            \rowcolor[HTML]{F5F5F5}
            \multicolumn{1}{@{}l|}{}                                   &
            \multicolumn{3}{c|}{\textbf{Dataset Configuration}}        &
            \multicolumn{3}{c|}{\textbf{Preprocessing Setting}}        &
            \multicolumn{3}{c@{}}{\textbf{Split (Scans)}}                                                                                                                                                                        \\
            \cmidrule(lr){2-4}\cmidrule(lr){5-7}\cmidrule(lr){8-10}
            \rowcolor[HTML]{F5F5F5}
            \multicolumn{1}{@{}l|}{\multirow{-2}{*}{\textbf{Dataset}}} &
            \textbf{Clinical Setting}                                  &
            \textbf{Foreground Labels}                                 &
            \textbf{Evaluation Regions}                                &
            \textbf{Spacing (mm)}                                      &
            \textbf{Resampling}                                        &
            \textbf{Normalization}                                     &
            \textbf{Train}                                             &
            \textbf{Val}                                               &
            \textbf{Test}                                                                                                                                                                                                        \\
            \specialrule{\lightrulewidth}{2pt}{0pt}
            \textbf{BraTS-2025-GLI}                                    & Pre- \& post-treatment & NETC, SNFH, ET, RC & WT, TC, ET, NETC, SNFH, RC & (1.00, 1.00, 1.00) & None           & z-score (instance) & 2,014 & 280 & 578 \\
\end{tabular}}
    \par\vspace{2pt}
    \parbox{\linewidth}{\scriptsize\raggedright
        \textit{Note.} \textsuperscript{\textdagger} indicates external validation datasets evaluated directly with the BraTS-2024-GoAT-trained model without fine-tuning. Split counts denote publicly available labeled scans (four co-registered MRI modalities per scan), and voxel spacing follows the physical XYZ order.
    }
    \endgroup
\end{table*}\space

\section{Inference Details}
\label{sec:supp-inference}

At inference, we apply overlapping 3D sliding windows. For each model, we set the window size to its training crop size and use a stride of half that size along each axis, yielding 50\% overlap. Per-window logits are passed through softmax and accumulated as spatial probability maps. In overlapping regions, probabilities are averaged across windows, and the final voxel label is obtained via argmax. Although several competing methods originally resize the entire 3D volume to their input size for training and inference, resizing alters physical voxel spacing and introduces interpolation artifacts. To remain consistent with the preprocessing protocol in Sec.~\ref{sec:supp-datasets}, we train all compared methods with random cropping and evaluate them using the same 50\%-overlap sliding-window procedure.

To suppress false positives in the enhancing tumor (ET) region, some previous methods apply a fixed post-processing rule~\citep{ding2021rfnet, zhang2022mmformer, shi2023mftrans, zhang2025m, song2026uni}: if the predicted ET region contains fewer than 500 voxels, it is set to zero. However, this 500-voxel threshold was empirically tuned for preoperative glioma benchmarks. In contrast, our evaluation spans post-treatment scans and multiple tumor types, including brain metastases where true enhancing lesions can be much smaller. Accordingly, we omit the 500-voxel threshold and evaluate all competing methods directly on their raw segmentation outputs.
\section{Evaluation Metrics}
\label{sec:supp-metrics}

In this section, we detail the evaluation metrics and their definitions. For each foreground evaluation region in Table~\ref{tab:supp-datasets-preprocessing}, let $\boldsymbol{P}$ and $\boldsymbol{G}$ denote the predicted and reference voxel sets, respectively.

\textbf{Overlap metrics.}~
We measure region overlap using DSC and IoU:
\begin{equation}
    \mathrm{DSC} = \frac{2|\boldsymbol{P}\cap\boldsymbol{G}|}{|\boldsymbol{P}|+|\boldsymbol{G}|}, \quad
    \mathrm{IoU} = \frac{|\boldsymbol{P}\cap\boldsymbol{G}|}{|\boldsymbol{P}\cup\boldsymbol{G}|},
\end{equation}
where $|\cdot|$ denotes the number of voxels. Both metrics are reported as percentages.

\textbf{Boundary metric.}~
We use HD95 to evaluate boundary accuracy in millimeters. For overlapping nonempty masks, let $\partial\boldsymbol{P}$ and $\partial\boldsymbol{G}$ denote the sampled surfaces in physical coordinates. The nearest-surface distance from a point $p\in\partial\boldsymbol{P}$ to $\partial\boldsymbol{G}$ is
\begin{equation}
    d(p,\partial\boldsymbol{G}) = \min_{g\in\partial\boldsymbol{G}}\|p-g\|_2.
\end{equation}
The directed 95th-percentile Hausdorff distance from $\boldsymbol{P}$ to $\boldsymbol{G}$ is
\begin{equation}
    h_{95}(\boldsymbol{P},\boldsymbol{G}) = Q_{95}\{d(p,\partial\boldsymbol{G}) : p\in\partial\boldsymbol{P}\},
\end{equation}
where $Q_{95}$ denotes the area-weighted 95th percentile: the smallest distance at which cumulative surface area reaches 95\%. The directed distance $h_{95}(\boldsymbol{G},\boldsymbol{P})$ is defined analogously. Finally, the symmetric HD95 is the maximum of the two directed distances:
\begin{equation}
    \mathrm{HD95} = \max\{h_{95}(\boldsymbol{P},\boldsymbol{G}),\, h_{95}(\boldsymbol{G},\boldsymbol{P})\}.
\end{equation}

Since regions such as ET and RC are not present in every scan, empty masks require explicit scoring rules~\citep{reinke2024understanding, maier2024metrics}. For DSC and IoU, we assign $100\%$ when both masks are empty and $0\%$ when only one is empty. For HD95, which is undefined when either mask is empty, we adapt the spatial-diagonal penalty from BraTS-PEDs~\citep{kazerooni2024brats} to the physical extent of each preprocessed volume. Let $\boldsymbol{n}_i$ and $\boldsymbol{s}_i$ denote the voxel dimensions and spacing in millimeters of scan $i$. Its physical diagonal is
\begin{equation}
    D_i = \|\boldsymbol{n}_i \odot \boldsymbol{s}_i\|_2,
\end{equation}
where $\odot$ denotes element-wise multiplication. We set $\mathrm{HD95} = 0$~mm when both masks are empty, and $\mathrm{HD95} = D_i$ when only one is empty or two nonempty masks have zero overlap. This rule prevents a non-overlapping prediction from scoring better than an empty mask. The same $D_i$ applies to all compared methods on scan $i$.
\section{Statistical Analysis}
\label{sec:supp-statistics}

We conduct two-sided paired Wilcoxon signed-rank tests to evaluate whether the performance improvements of UniME-V2 are statistically significant. For each method and test scan, we average DSC, IoU, or HD95 equally across the 15 nonempty modality combinations and evaluated regions to obtain one value per scan. Table~\ref{tab:supp-wilcoxon-dsc}, Table~\ref{tab:supp-wilcoxon-iou}, and Table~\ref{tab:supp-wilcoxon-hd95} report the resulting $p$-values comparing each UniME-V2 variant against each competing method. Across all five settings and three metrics, UniME-V2 (B), (M), and (L) achieve statistically significant improvements over every competing method ($p < 0.05$). UniME-V2 (S) similarly outperforms competing methods in nearly all comparisons, with only four non-significant cases against UniME on IoU and HD95.

\begin{table*}[!p]
    \centering
\begingroup
\definecolor{pStrong}{HTML}{2E8B57}
\definecolor{pModerate}{HTML}{8A9A32}
\definecolor{pNonsignificant}{HTML}{D95360}
\caption{\textbf{Statistical significance analysis (DSC) across five evaluation settings.}}
\label{tab:supp-wilcoxon-dsc}
\setlength{\tabcolsep}{1.5pt}
\renewcommand{\arraystretch}{1.25}
\setlength{\aboverulesep}{0pt}
\setlength{\belowrulesep}{0pt}
\fontsize{7.5}{9.2}\selectfont
\resizebox{\textwidth}{!}{
\begin{tabular}{l|cccc|cccc|cccc|cccc|cccc}
        \toprule[1pt]
        \multirow{2}{*}{\textbf{Method}}             &
        \multicolumn{4}{c|}{\textbf{BraTS-2025-GLI}} &
        \multicolumn{4}{c|}{\textbf{BraTS-2024-GLI}} &
        \multicolumn{4}{c|}{\textbf{BraTS-2023-GLI}} &
        \multicolumn{4}{c|}{\textbf{BraTS-2025-MET}} &
        \multicolumn{4}{c}{\textbf{Multi-tumor \& Ext.}}                                                                                                                                                                                                                                                                                                                                                                                                                                                                                                                                                                                                                                                                                                                                                                                                                                                                                                                                                                                                                                                                                                                                                                 \\
\end{tabular}}
\par\vspace{2pt}
\parbox{\linewidth}{\scriptsize\raggedright
    \textit{Note.} Two-sided paired Wilcoxon signed-rank $p$-values comparing UniME-V2 (\textbf{S}, \textbf{B}, \textbf{M}, \textbf{L}) against each competing method. \textbf{Multi-tumor \& Ext.} pools all test scans from the multi-tumor and external generalization setting. \textcolor{pStrong}{Green}: $p<0.001$; \textcolor{pModerate}{olive}: $0.001\leq p<0.05$; \textcolor{pNonsignificant}{red}: $p\geq 0.05$.
}
\endgroup\space
    \par\vspace{16pt}
\begingroup
\definecolor{pStrong}{HTML}{2E8B57}
\definecolor{pModerate}{HTML}{8A9A32}
\definecolor{pNonsignificant}{HTML}{D95360}
\caption{\textbf{Statistical significance analysis (IoU) across five evaluation settings.}}
\label{tab:supp-wilcoxon-iou}
\setlength{\tabcolsep}{1.5pt}
\renewcommand{\arraystretch}{1.25}
\setlength{\aboverulesep}{0pt}
\setlength{\belowrulesep}{0pt}
\fontsize{7.5}{9.2}\selectfont
\resizebox{\textwidth}{!}{
\begin{tabular}{l|cccc|cccc|cccc|cccc|cccc}
        \toprule[1pt]
        \multirow{2}{*}{\textbf{Method}}             &
        \multicolumn{4}{c|}{\textbf{BraTS-2025-GLI}} &
        \multicolumn{4}{c|}{\textbf{BraTS-2024-GLI}} &
        \multicolumn{4}{c|}{\textbf{BraTS-2023-GLI}} &
        \multicolumn{4}{c|}{\textbf{BraTS-2025-MET}} &
        \multicolumn{4}{c}{\textbf{Multi-tumor \& Ext.}}                                                                                                                                                                                                                                                                                                                                                                                                                                                                                                                                                                                                                                                                                                                                                                                                                                                                                                                                                                                                                                                                                                                                                                       \\
\end{tabular}}
\par\vspace{2pt}
\parbox{\linewidth}{\scriptsize\raggedright
    \textit{Note.} Two-sided paired Wilcoxon signed-rank $p$-values comparing UniME-V2 (\textbf{S}, \textbf{B}, \textbf{M}, \textbf{L}) against each competing method. \textbf{Multi-tumor \& Ext.} pools all test scans from the multi-tumor and external generalization setting. \textcolor{pStrong}{Green}: $p<0.001$; \textcolor{pModerate}{olive}: $0.001\leq p<0.05$; \textcolor{pNonsignificant}{red}: $p\geq 0.05$.
}
\endgroup\space
    \par\vspace{16pt}
\begingroup
\definecolor{pStrong}{HTML}{2E8B57}
\definecolor{pModerate}{HTML}{8A9A32}
\definecolor{pNonsignificant}{HTML}{D95360}
\caption{\textbf{Statistical significance analysis (HD95) across five evaluation settings.}}
\label{tab:supp-wilcoxon-hd95}
\setlength{\tabcolsep}{1.5pt}
\renewcommand{\arraystretch}{1.25}
\setlength{\aboverulesep}{0pt}
\setlength{\belowrulesep}{0pt}
\fontsize{7.5}{9.2}\selectfont
\resizebox{\textwidth}{!}{
\begin{tabular}{l|cccc|cccc|cccc|cccc|cccc}
        \toprule[1pt]
        \multirow{2}{*}{\textbf{Method}}             &
        \multicolumn{4}{c|}{\textbf{BraTS-2025-GLI}} &
        \multicolumn{4}{c|}{\textbf{BraTS-2024-GLI}} &
        \multicolumn{4}{c|}{\textbf{BraTS-2023-GLI}} &
        \multicolumn{4}{c|}{\textbf{BraTS-2025-MET}} &
        \multicolumn{4}{c}{\textbf{Multi-tumor \& Ext.}}                                                                                                                                                                                                                                                                                                                                                                                                                                                                                                                                                                                                                                                                                                                                                                                                                                                                                                                                                                                                                                                                                                                                                                                                                       \\
\end{tabular}}
\par\vspace{2pt}
\parbox{\linewidth}{\scriptsize\raggedright
    \textit{Note.} Two-sided paired Wilcoxon signed-rank $p$-values comparing UniME-V2 (\textbf{S}, \textbf{B}, \textbf{M}, \textbf{L}) against each competing method. \textbf{Multi-tumor \& Ext.} pools all test scans from the multi-tumor and external generalization setting. \textcolor{pStrong}{Green}: $p<0.001$; \textcolor{pModerate}{olive}: $0.001\leq p<0.05$; \textcolor{pNonsignificant}{red}: $p\geq 0.05$.
}
\endgroup\space
\end{table*}
\section{Additional Results}
\label{sec:supp-additional-results}

In this section, we detail the complete comparative results across all evaluation settings and all 15 nonempty modality combinations. These results supplement the DSC comparisons in the main manuscript (Tables~\ref{tab:brats2025-gli-dsc}--\ref{tab:goat-generalization}) and provide both summary and per-combination results for IoU and HD95. Across these complementary metrics, UniME-V2 maintains consistent improvements in both region overlap and boundary accuracy under complete and incomplete modality inputs.

We organize the following tables by evaluation metric: DSC, IoU, and HD95. First, since per-combination DSC results on BraTS-2025-GLI are reported in Table~\ref{tab:brats2025-gli-dsc}, Tables~\ref{tab:supp-full-dsc-brats-2023-gli-all}--\ref{tab:supp-full-dsc-brats-2024-goat-macro} provide the corresponding per-combination DSC results for BraTS-2023-GLI, BraTS-2024-GLI, BraTS-2025-MET, and the pooled multi-tumor and external generalization scans. Next, Tables~\ref{tab:supp-summary-iou-datasets}--\ref{tab:supp-full-iou-brats-2024-goat-macro} present the IoU results, starting with the cross-dataset summary (Table~\ref{tab:supp-summary-iou-datasets}) and per-combination tables for BraTS-2023-GLI, BraTS-2024-GLI, BraTS-2025-GLI, and BraTS-2025-MET (Tables~\ref{tab:supp-full-iou-brats-2023-gli-all}--\ref{tab:supp-full-iou-brats-2025-met-all}). Table~\ref{tab:supp-summary-iou-goat} and Table~\ref{tab:supp-full-iou-brats-2024-goat-macro} then report the subset summary and pooled per-combination IoU for multi-tumor segmentation and external generalization. Finally, Tables~\ref{tab:supp-summary-hd95-datasets}--\ref{tab:supp-full-hd95-brats-2024-goat-macro} follow the same order for HD95.

\suppTablePage{\pdfbookmark[2]{DSC: BraTS-2023-GLI}{supp-dsc-brats-2023-gli}}{%
\begingroup
\noindent\begin{minipage}{\linewidth}
\suppTableCaptionType
\caption{\textbf{Performance comparison (DSC /\%) on BraTS-2023-GLI}}
\label{tab:supp-full-dsc-brats-2023-gli-all}\label{tab:supp-brats2023-gli-dsc}
\vspace{-10pt}
\centering
\begingroup
\fontsize{7.5}{8.1}\selectfont
\setlength{\tabcolsep}{1.6pt}
\renewcommand{\arraystretch}{1.04}
\setlength{\aboverulesep}{0.6pt}\setlength{\belowrulesep}{0.6pt}
\newcommand{\fullResultWidth}{\dimexpr(\linewidth-26pt-63pt-36\tabcolsep-3\arrayrulewidth)/16\relax}
\begin{tabular}{>{\centering\arraybackslash}m{26pt}|>{\centering\arraybackslash}m{63pt}|*{15}{>{\centering\arraybackslash}m{\fullResultWidth}}|>{\centering\arraybackslash}m{\fullResultWidth}}
\toprule
\fullSpan{4}{\textbf{Region}} & FLAIR & \fullOpen & \fullOpen & \fullOpen & \fullFilled & \fullOpen & \fullOpen & \fullFilled & \fullOpen & \fullFilled & \fullFilled & \fullFilled & \fullFilled & \fullFilled & \fullOpen & \fullFilled & \fullSpan{4}{\textbf{Avg.}} \\
 & T1 & \fullOpen & \fullOpen & \fullFilled & \fullOpen & \fullOpen & \fullFilled & \fullFilled & \fullFilled & \fullOpen & \fullOpen & \fullFilled & \fullFilled & \fullOpen & \fullFilled & \fullFilled &  \\
 & T1ce & \fullOpen & \fullFilled & \fullOpen & \fullOpen & \fullFilled & \fullFilled & \fullOpen & \fullOpen & \fullOpen & \fullFilled & \fullFilled & \fullOpen & \fullFilled & \fullFilled & \fullFilled &  \\
 & T2 & \fullFilled & \fullOpen & \fullOpen & \fullOpen & \fullFilled & \fullOpen & \fullOpen & \fullFilled & \fullFilled & \fullOpen & \fullOpen & \fullFilled & \fullFilled & \fullFilled & \fullFilled &  \\
\midrule
\fullSpan{15}{\textbf{WT}} & \smash{RFNet} & 85.61 & 77.98 & 76.41 & 89.07 & 88.08 & 80.87 & 90.92 & 87.41 & 90.81 & 91.42 & 91.79 & 91.37 & 91.82 & 88.50 & 91.98 & 87.60 \\
 & \smash{mmFormer} & 85.89 & 77.07 & 77.07 & 89.31 & 88.03 & 80.32 & 90.64 & 87.46 & 90.78 & 91.27 & 91.51 & 91.18 & 91.65 & 88.37 & 91.72 & 87.48 \\
 & \smash{M$^{3}$AE} & 87.60 & 80.83 & 80.25 & 91.03 & 88.99 & 82.15 & 91.73 & 88.96 & 91.84 & 92.02 & 92.20 & 92.16 & 92.54 & 89.46 & 92.69 & 88.96 \\
 & \smash{M$^{2}$FTrans} & 86.96 & 79.58 & 78.28 & 89.72 & 88.87 & 82.10 & 90.97 & 88.35 & 91.22 & 91.52 & 91.69 & 91.53 & 92.05 & 89.12 & 92.10 & 88.27 \\
\bottomrule
\end{tabular}
\endgroup
\par\vspace{2pt}
\parbox{\linewidth}{\scriptsize\raggedright \textit{Note.} Available and missing modalities are denoted by \fullFilled{} and \fullOpen{}, respectively. \fullSwatch{fullBest}, \fullSwatch{fullSecond}, and \fullSwatch{fullThird} indicate the first-, second-, and third-best results, respectively. Avg. denotes the mean DSC across all 15 modality combinations.}
\end{minipage}\par
\endgroup
}
\suppTablePage{\pdfbookmark[2]{DSC: BraTS-2024-GLI}{supp-dsc-brats-2024-gli}}{%
\begingroup
\noindent\begin{minipage}{\linewidth}
\suppTableCaptionType
\caption{\textbf{Performance comparison (DSC /\%) on BraTS-2024-GLI}}
\label{tab:supp-full-dsc-brats-2024-gli-all}\label{tab:supp-brats2024-gli-dsc}
\vspace{-10pt}
\centering
\begingroup
\fontsize{7.0}{7.1}\selectfont
\setlength{\tabcolsep}{1.6pt}
\renewcommand{\arraystretch}{0.98}
\setlength{\aboverulesep}{0.6pt}\setlength{\belowrulesep}{0.6pt}
\newcommand{\fullResultWidth}{\dimexpr(\linewidth-24pt-63pt-36\tabcolsep-3\arrayrulewidth)/16\relax}
\begin{tabular}{>{\centering\arraybackslash}m{24pt}|>{\centering\arraybackslash}m{63pt}|*{15}{>{\centering\arraybackslash}m{\fullResultWidth}}|>{\centering\arraybackslash}m{\fullResultWidth}}
\toprule
\fullSpan{4}{\textbf{Region}} & FLAIR & \fullOpen & \fullOpen & \fullOpen & \fullFilled & \fullOpen & \fullOpen & \fullFilled & \fullOpen & \fullFilled & \fullFilled & \fullFilled & \fullFilled & \fullFilled & \fullOpen & \fullFilled & \fullSpan{4}{\textbf{Avg.}} \\
 & T1 & \fullOpen & \fullOpen & \fullFilled & \fullOpen & \fullOpen & \fullFilled & \fullFilled & \fullFilled & \fullOpen & \fullOpen & \fullFilled & \fullFilled & \fullOpen & \fullFilled & \fullFilled &  \\
 & T1ce & \fullOpen & \fullFilled & \fullOpen & \fullOpen & \fullFilled & \fullFilled & \fullOpen & \fullOpen & \fullOpen & \fullFilled & \fullFilled & \fullOpen & \fullFilled & \fullFilled & \fullFilled &  \\
 & T2 & \fullFilled & \fullOpen & \fullOpen & \fullOpen & \fullFilled & \fullOpen & \fullOpen & \fullFilled & \fullFilled & \fullOpen & \fullOpen & \fullFilled & \fullFilled & \fullFilled & \fullFilled &  \\
\midrule
\fullSpan{15}{\textbf{WT}} & \smash{RFNet} & 74.63 & 69.63 & 70.44 & 82.65 & 78.54 & 73.22 & 84.43 & 77.55 & 84.69 & 85.36 & 85.76 & 85.18 & 86.01 & 79.20 & 86.08 & 80.22 \\
 & \smash{mmFormer} & 76.10 & 72.35 & 72.20 & 84.43 & 79.34 & 75.45 & 85.51 & 78.68 & 85.70 & 86.43 & 86.38 & 86.01 & 86.89 & 80.16 & 86.79 & 81.49 \\
 & \smash{M$^{3}$AE} & 73.42 & 68.50 & 69.68 & 82.97 & 76.71 & 71.11 & 83.65 & 76.34 & 84.19 & 84.73 & 85.09 & 84.54 & 85.05 & 77.40 & 85.60 & 79.27 \\
 & \smash{M$^{2}$FTrans} & 75.62 & 70.78 & 71.93 & 84.12 & 78.65 & 74.13 & 85.29 & 78.15 & 85.24 & 85.65 & 85.91 & 85.60 & 86.24 & 79.17 & 86.23 & 80.85 \\
\bottomrule
\end{tabular}
\endgroup
\par\vspace{2pt}
\parbox{\linewidth}{\scriptsize\raggedright \textit{Note.} Available and missing modalities are denoted by \fullFilled{} and \fullOpen{}, respectively. \fullSwatch{fullBest}, \fullSwatch{fullSecond}, and \fullSwatch{fullThird} indicate the first-, second-, and third-best results, respectively. Avg. denotes the mean DSC across all 15 modality combinations.}
\end{minipage}\par
\endgroup
}
\suppTablePage{\pdfbookmark[2]{DSC: BraTS-2025-MET}{supp-dsc-brats-2025-met}}{%
\begingroup
\noindent\begin{minipage}{\linewidth}
\suppTableCaptionType
\caption{\textbf{Performance comparison (DSC /\%) on BraTS-2025-MET}}
\label{tab:supp-full-dsc-brats-2025-met-all}
\vspace{-10pt}
\centering
\begingroup
\fontsize{7.5}{8.1}\selectfont
\setlength{\tabcolsep}{1.6pt}
\renewcommand{\arraystretch}{1.04}
\setlength{\aboverulesep}{0.6pt}\setlength{\belowrulesep}{0.6pt}
\newcommand{\fullResultWidth}{\dimexpr(\linewidth-26pt-63pt-36\tabcolsep-3\arrayrulewidth)/16\relax}
\begin{tabular}{>{\centering\arraybackslash}m{26pt}|>{\centering\arraybackslash}m{63pt}|*{15}{>{\centering\arraybackslash}m{\fullResultWidth}}|>{\centering\arraybackslash}m{\fullResultWidth}}
\toprule
\fullSpan{4}{\textbf{Region}} & FLAIR & \fullOpen & \fullOpen & \fullOpen & \fullFilled & \fullOpen & \fullOpen & \fullFilled & \fullOpen & \fullFilled & \fullFilled & \fullFilled & \fullFilled & \fullFilled & \fullOpen & \fullFilled & \fullSpan{4}{\textbf{Avg.}} \\
 & T1 & \fullOpen & \fullOpen & \fullFilled & \fullOpen & \fullOpen & \fullFilled & \fullFilled & \fullFilled & \fullOpen & \fullOpen & \fullFilled & \fullFilled & \fullOpen & \fullFilled & \fullFilled &  \\
 & T1ce & \fullOpen & \fullFilled & \fullOpen & \fullOpen & \fullFilled & \fullFilled & \fullOpen & \fullOpen & \fullOpen & \fullFilled & \fullFilled & \fullOpen & \fullFilled & \fullFilled & \fullFilled &  \\
 & T2 & \fullFilled & \fullOpen & \fullOpen & \fullOpen & \fullFilled & \fullOpen & \fullOpen & \fullFilled & \fullFilled & \fullOpen & \fullOpen & \fullFilled & \fullFilled & \fullFilled & \fullFilled &  \\
\midrule
\fullSpan{15}{\textbf{WT}} & \smash{RFNet} & 41.42 & 54.76 & 33.87 & 53.76 & 59.29 & 58.71 & 55.01 & 45.27 & 55.16 & 68.22 & 68.36 & 56.58 & 67.35 & 61.00 & 67.37 & 56.41 \\
 & \smash{mmFormer} & 41.38 & 54.39 & 33.27 & 54.95 & 59.27 & 57.20 & 55.12 & 44.66 & 56.12 & 67.48 & 67.89 & 56.31 & 67.95 & 61.56 & 68.05 & 56.37 \\
 & \smash{M$^{3}$AE} & 36.48 & 53.62 & 29.26 & 52.07 & 58.75 & 55.90 & 53.90 & 42.89 & 53.72 & 66.22 & 66.67 & 54.79 & 66.46 & 60.76 & 67.07 & 54.57 \\
 & \smash{M$^{2}$FTrans} & 43.22 & 55.53 & 34.25 & 53.79 & 61.91 & 57.93 & 54.51 & 46.33 & 55.21 & 68.69 & 68.74 & 55.70 & 69.30 & 62.33 & 68.92 & 57.09 \\
\bottomrule
\end{tabular}
\endgroup
\par\vspace{2pt}
\parbox{\linewidth}{\scriptsize\raggedright \textit{Note.} Available and missing modalities are denoted by \fullFilled{} and \fullOpen{}, respectively. \fullSwatch{fullBest}, \fullSwatch{fullSecond}, and \fullSwatch{fullThird} indicate the first-, second-, and third-best results, respectively. Avg. denotes the mean DSC across all 15 modality combinations.}
\end{minipage}\par
\endgroup
}
\suppTablePage{\pdfbookmark[2]{DSC: Multi-tumor and external generalization}{supp-dsc-goat-pooled}}{%
\begingroup
\noindent\begin{minipage}{\linewidth}
\suppTableCaptionType
\caption{\textbf{Performance comparison (DSC /\%) on pooled multi-tumor and external generalization scans}}
\label{tab:supp-full-dsc-brats-2024-goat-macro}
\vspace{-10pt}
\centering
\begingroup
\fontsize{7.5}{8.1}\selectfont
\setlength{\tabcolsep}{1.6pt}
\renewcommand{\arraystretch}{1.04}
\setlength{\aboverulesep}{0.6pt}\setlength{\belowrulesep}{0.6pt}
\newcommand{\fullResultWidth}{\dimexpr(\linewidth-26pt-63pt-36\tabcolsep-3\arrayrulewidth)/16\relax}
\begin{tabular}{>{\centering\arraybackslash}m{26pt}|>{\centering\arraybackslash}m{63pt}|*{15}{>{\centering\arraybackslash}m{\fullResultWidth}}|>{\centering\arraybackslash}m{\fullResultWidth}}
\toprule
\fullSpan{4}{\textbf{Region}} & FLAIR & \fullOpen & \fullOpen & \fullOpen & \fullFilled & \fullOpen & \fullOpen & \fullFilled & \fullOpen & \fullFilled & \fullFilled & \fullFilled & \fullFilled & \fullFilled & \fullOpen & \fullFilled & \fullSpan{4}{\textbf{Avg.}} \\
 & T1 & \fullOpen & \fullOpen & \fullFilled & \fullOpen & \fullOpen & \fullFilled & \fullFilled & \fullFilled & \fullOpen & \fullOpen & \fullFilled & \fullFilled & \fullOpen & \fullFilled & \fullFilled &  \\
 & T1ce & \fullOpen & \fullFilled & \fullOpen & \fullOpen & \fullFilled & \fullFilled & \fullOpen & \fullOpen & \fullOpen & \fullFilled & \fullFilled & \fullOpen & \fullFilled & \fullFilled & \fullFilled &  \\
 & T2 & \fullFilled & \fullOpen & \fullOpen & \fullOpen & \fullFilled & \fullOpen & \fullOpen & \fullFilled & \fullFilled & \fullOpen & \fullOpen & \fullFilled & \fullFilled & \fullFilled & \fullFilled &  \\
\midrule
\fullSpan{15}{\textbf{WT}} & \smash{RFNet} & 84.73 & 75.82 & 76.29 & 86.93 & 87.10 & 80.29 & 88.80 & 86.24 & 88.97 & 89.35 & 90.03 & 89.51 & 90.31 & 87.53 & 90.55 & 86.16 \\
 & \smash{mmFormer} & 84.61 & 77.04 & 77.98 & 87.68 & 86.27 & 81.15 & 88.83 & 85.84 & 89.23 & 89.36 & 89.59 & 89.47 & 90.12 & 86.75 & 90.14 & 86.27 \\
 & \smash{M$^{3}$AE} & 84.32 & 73.32 & 76.27 & 87.88 & 85.90 & 76.52 & 88.84 & 85.87 & 89.30 & 89.29 & 89.84 & 89.52 & 90.37 & 86.65 & 90.60 & 85.63 \\
 & \smash{M$^{2}$FTrans} & 84.70 & 77.05 & 77.98 & 87.85 & 86.77 & 81.10 & 89.06 & 85.99 & 89.16 & 89.29 & 89.76 & 89.57 & 90.03 & 87.09 & 90.14 & 86.37 \\
\bottomrule
\end{tabular}
\endgroup
\par\vspace{2pt}
\parbox{\linewidth}{\scriptsize\raggedright \textit{Note.} For each region and modality combination, scores are averaged equally across all 529 pooled scans from GLI, MEN, MET, SSA, and UCSF. Available and missing modalities are denoted by \fullFilled{} and \fullOpen{}, respectively. \fullSwatch{fullBest}, \fullSwatch{fullSecond}, and \fullSwatch{fullThird} indicate the first-, second-, and third-best results, respectively. Avg. denotes the mean DSC across all 15 modality combinations.}
\end{minipage}\par
\endgroup
}

\suppTablePage{\pdfbookmark[2]{IoU: BraTS summary and BraTS-2023-GLI}{supp-iou-datasets-2023}}{%
\par\noindent\begin{minipage}{\linewidth}
\suppTableCaptionType
\caption{\textbf{Performance comparison (IoU /\%) across the BraTS datasets}}
\label{tab:supp-summary-iou-datasets}
\vspace{-5pt}
\centering
\begingroup
\fontsize{8}{9.3}\selectfont
\renewcommand{\arraystretch}{1.04}
\setlength{\tabcolsep}{1.6pt}
\setlength{\aboverulesep}{1pt}\setlength{\belowrulesep}{1pt}
\newcommand{\SummaryWidth}{\dimexpr(\linewidth-78pt-34\tabcolsep-3\arrayrulewidth)/16\relax}
\begin{tabular}{>{\centering\arraybackslash}m{78pt}|*{4}{>{\centering\arraybackslash}m{\SummaryWidth}}|*{7}{>{\centering\arraybackslash}m{\SummaryWidth}}|*{5}{>{\centering\arraybackslash}m{\SummaryWidth}}}
\toprule[1pt]
\SummarySpan{\textbf{Method}} & \multicolumn{4}{c|}{\textbf{BraTS-2023-GLI}} & \multicolumn{7}{c|}{\textbf{BraTS-2024-GLI}} & \multicolumn{5}{c}{\textbf{BraTS-2025-MET}} \\
\cmidrule(lr){2-5}\cmidrule(lr){6-12}\cmidrule(lr){13-17}
 & \textbf{WT} & \textbf{TC} & \textbf{ET} & \textbf{Avg.} & \textbf{WT} & \textbf{TC} & \textbf{ET} & \textbf{RC} & \textbf{NETC} & \textbf{SNFH} & \textbf{Avg.} & \textbf{WT} & \textbf{TC} & \textbf{ET} & \textbf{RC} & \textbf{Avg.} \\
\midrule
RFNet & 79.57 & 70.08 & 54.67 & 68.11 & 69.52 & 38.28 & 38.14 & 51.86 & 56.45 & 66.25 & 53.42 & 46.52 & 39.02 & 34.37 & 57.45 & 44.34 \\
mmFormer & 79.32 & 69.45 & 54.11 & 67.62 & 71.03 & 49.45 & 48.67 & 59.33 & 63.77 & 67.22 & 59.91 & 46.69 & 37.40 & 32.90 & 75.36 & 48.09 \\
M$^{3}$AE & 81.61 & 75.09 & 62.38 & 73.02 & 68.23 & 46.32 & 46.36 & 55.14 & 58.64 & 63.98 & 56.45 & 44.87 & 38.77 & 34.05 & 44.56 & 40.56 \\
M$^{2}$FTrans & 80.40 & 73.13 & 58.66 & 70.73 & 70.31 & 44.49 & 44.18 & 56.22 & 60.21 & 66.57 & 57.00 & 47.22 & 39.85 & 35.15 & 70.78 & 48.25 \\
LS3M & 80.48 & 73.03 & 58.83 & 70.78 & 70.46 & 44.02 & 43.67 & 55.56 & 60.28 & 66.84 & 56.81 & 42.12 & 32.10 & 28.76 & 61.60 & 41.15 \\
IM-Fuse & 81.11 & 72.08 & 58.14 & 70.44 & 68.66 & 47.74 & 46.28 & 57.76 & 61.90 & 64.85 & 57.86 & 41.78 & 33.41 & 27.71 & 81.86 & 46.19 \\
\end{tabular}
\par\vspace{2pt}
\parbox{\linewidth}{\scriptsize\raggedright\textit{Note.} \SummarySwatch{SummaryBestColor}, \SummarySwatch{SummarySecondColor}, and \SummarySwatch{SummaryThirdColor} indicate the first-, second-, and third-best results, respectively. Scores are averaged over all modality combinations. Avg. is the mean across regions.}
\endgroup
\end{minipage}\par
  \par\vspace{12pt}%
\begingroup
\noindent\begin{minipage}{\linewidth}
\suppTableCaptionType
\caption{\textbf{Performance comparison (IoU /\%) on BraTS-2023-GLI}}
\label{tab:supp-full-iou-brats-2023-gli-all}
\vspace{-10pt}
\centering
\begingroup
\fontsize{7.5}{8.1}\selectfont
\setlength{\tabcolsep}{1.6pt}
\renewcommand{\arraystretch}{1.04}
\setlength{\aboverulesep}{0.6pt}\setlength{\belowrulesep}{0.6pt}
\newcommand{\fullResultWidth}{\dimexpr(\linewidth-26pt-63pt-36\tabcolsep-3\arrayrulewidth)/16\relax}
\begin{tabular}{>{\centering\arraybackslash}m{26pt}|>{\centering\arraybackslash}m{63pt}|*{15}{>{\centering\arraybackslash}m{\fullResultWidth}}|>{\centering\arraybackslash}m{\fullResultWidth}}
\toprule
\fullSpan{4}{\textbf{Region}} & FLAIR & \fullOpen & \fullOpen & \fullOpen & \fullFilled & \fullOpen & \fullOpen & \fullFilled & \fullOpen & \fullFilled & \fullFilled & \fullFilled & \fullFilled & \fullFilled & \fullOpen & \fullFilled & \fullSpan{4}{\textbf{Avg.}} \\
 & T1 & \fullOpen & \fullOpen & \fullFilled & \fullOpen & \fullOpen & \fullFilled & \fullFilled & \fullFilled & \fullOpen & \fullOpen & \fullFilled & \fullFilled & \fullOpen & \fullFilled & \fullFilled &  \\
 & T1ce & \fullOpen & \fullFilled & \fullOpen & \fullOpen & \fullFilled & \fullFilled & \fullOpen & \fullOpen & \fullOpen & \fullFilled & \fullFilled & \fullOpen & \fullFilled & \fullFilled & \fullFilled &  \\
 & T2 & \fullFilled & \fullOpen & \fullOpen & \fullOpen & \fullFilled & \fullOpen & \fullOpen & \fullFilled & \fullFilled & \fullOpen & \fullOpen & \fullFilled & \fullFilled & \fullFilled & \fullFilled &  \\
\midrule
\fullSpan{15}{\textbf{WT}} & \smash{RFNet} & 76.34 & 66.39 & 64.77 & 81.53 & 79.99 & 70.01 & 84.09 & 79.02 & 84.02 & 84.95 & 85.49 & 84.89 & 85.61 & 80.61 & 85.86 & 79.57 \\
 & \smash{mmFormer} & 76.70 & 65.29 & 65.32 & 81.85 & 79.64 & 69.37 & 83.72 & 78.90 & 83.92 & 84.68 & 85.06 & 84.52 & 85.26 & 80.12 & 85.38 & 79.32 \\
 & \smash{M$^{3}$AE} & 79.12 & 70.09 & 69.08 & 84.41 & 81.40 & 72.58 & 85.47 & 81.14 & 85.73 & 86.18 & 86.38 & 86.21 & 87.02 & 82.06 & 87.23 & 81.61 \\
 & \smash{M$^{2}$FTrans} & 78.13 & 68.22 & 66.60 & 82.45 & 80.95 & 71.36 & 84.24 & 80.14 & 84.70 & 85.16 & 85.41 & 85.21 & 86.02 & 81.30 & 86.10 & 80.40 \\
\bottomrule
\end{tabular}
\endgroup
\par\vspace{2pt}
\parbox{\linewidth}{\scriptsize\raggedright \textit{Note.} Available and missing modalities are denoted by \fullFilled{} and \fullOpen{}, respectively. \fullSwatch{fullBest}, \fullSwatch{fullSecond}, and \fullSwatch{fullThird} indicate the first-, second-, and third-best results, respectively. Avg. denotes the mean IoU across all 15 modality combinations.}
\end{minipage}\par
\endgroup
}
\suppTablePage{\pdfbookmark[2]{IoU: BraTS-2024-GLI}{supp-iou-brats-2024-gli}}{%
\begingroup
\noindent\begin{minipage}{\linewidth}
\suppTableCaptionType
\caption{\textbf{Performance comparison (IoU /\%) on BraTS-2024-GLI}}
\label{tab:supp-full-iou-brats-2024-gli-all}
\vspace{-10pt}
\centering
\begingroup
\fontsize{7.0}{7.1}\selectfont
\setlength{\tabcolsep}{1.6pt}
\renewcommand{\arraystretch}{0.98}
\setlength{\aboverulesep}{0.6pt}\setlength{\belowrulesep}{0.6pt}
\newcommand{\fullResultWidth}{\dimexpr(\linewidth-24pt-63pt-36\tabcolsep-3\arrayrulewidth)/16\relax}
\begin{tabular}{>{\centering\arraybackslash}m{24pt}|>{\centering\arraybackslash}m{63pt}|*{15}{>{\centering\arraybackslash}m{\fullResultWidth}}|>{\centering\arraybackslash}m{\fullResultWidth}}
\toprule
\fullSpan{4}{\textbf{Region}} & FLAIR & \fullOpen & \fullOpen & \fullOpen & \fullFilled & \fullOpen & \fullOpen & \fullFilled & \fullOpen & \fullFilled & \fullFilled & \fullFilled & \fullFilled & \fullFilled & \fullOpen & \fullFilled & \fullSpan{4}{\textbf{Avg.}} \\
 & T1 & \fullOpen & \fullOpen & \fullFilled & \fullOpen & \fullOpen & \fullFilled & \fullFilled & \fullFilled & \fullOpen & \fullOpen & \fullFilled & \fullFilled & \fullOpen & \fullFilled & \fullFilled &  \\
 & T1ce & \fullOpen & \fullFilled & \fullOpen & \fullOpen & \fullFilled & \fullFilled & \fullOpen & \fullOpen & \fullOpen & \fullFilled & \fullFilled & \fullOpen & \fullFilled & \fullFilled & \fullFilled &  \\
 & T2 & \fullFilled & \fullOpen & \fullOpen & \fullOpen & \fullFilled & \fullOpen & \fullOpen & \fullFilled & \fullFilled & \fullOpen & \fullOpen & \fullFilled & \fullFilled & \fullFilled & \fullFilled &  \\
\midrule
\fullSpan{15}{\textbf{WT}} & \smash{RFNet} & 61.75 & 55.71 & 56.92 & 72.88 & 66.56 & 60.07 & 75.29 & 65.39 & 75.53 & 76.74 & 77.24 & 76.19 & 77.49 & 67.49 & 77.54 & 69.52 \\
 & \smash{mmFormer} & 63.65 & 58.76 & 58.87 & 75.09 & 67.70 & 62.65 & 76.67 & 66.87 & 76.79 & 77.83 & 77.81 & 77.25 & 78.44 & 68.75 & 78.34 & 71.03 \\
 & \smash{M$^{3}$AE} & 60.33 & 54.33 & 56.02 & 73.17 & 64.27 & 57.44 & 74.01 & 63.86 & 74.91 & 75.67 & 76.05 & 75.36 & 76.12 & 65.10 & 76.82 & 68.23 \\
 & \smash{M$^{2}$FTrans} & 63.02 & 57.07 & 58.67 & 74.80 & 66.87 & 61.13 & 76.38 & 66.18 & 76.23 & 77.14 & 77.36 & 76.75 & 77.78 & 67.58 & 77.73 & 70.31 \\
\bottomrule
\end{tabular}
\endgroup
\par\vspace{2pt}
\parbox{\linewidth}{\scriptsize\raggedright \textit{Note.} Available and missing modalities are denoted by \fullFilled{} and \fullOpen{}, respectively. \fullSwatch{fullBest}, \fullSwatch{fullSecond}, and \fullSwatch{fullThird} indicate the first-, second-, and third-best results, respectively. Avg. denotes the mean IoU across all 15 modality combinations.}
\end{minipage}\par
\endgroup
}
\suppTablePage{\pdfbookmark[2]{IoU: BraTS-2025-GLI}{supp-iou-brats-2025-gli}}{%
\begingroup
\noindent\begin{minipage}{\linewidth}
\suppTableCaptionType
\caption{\textbf{Performance comparison (IoU /\%) on BraTS-2025-GLI}}
\label{tab:supp-full-iou-brats-2025-gli-all}
\vspace{-10pt}
\centering
\begingroup
\fontsize{7.0}{7.1}\selectfont
\setlength{\tabcolsep}{1.6pt}
\renewcommand{\arraystretch}{0.98}
\setlength{\aboverulesep}{0.6pt}\setlength{\belowrulesep}{0.6pt}
\newcommand{\fullResultWidth}{\dimexpr(\linewidth-24pt-63pt-36\tabcolsep-3\arrayrulewidth)/16\relax}
\begin{tabular}{>{\centering\arraybackslash}m{24pt}|>{\centering\arraybackslash}m{63pt}|*{15}{>{\centering\arraybackslash}m{\fullResultWidth}}|>{\centering\arraybackslash}m{\fullResultWidth}}
\toprule
\fullSpan{4}{\textbf{Region}} & FLAIR & \fullOpen & \fullOpen & \fullOpen & \fullFilled & \fullOpen & \fullOpen & \fullFilled & \fullOpen & \fullFilled & \fullFilled & \fullFilled & \fullFilled & \fullFilled & \fullOpen & \fullFilled & \fullSpan{4}{\textbf{Avg.}} \\
 & T1 & \fullOpen & \fullOpen & \fullFilled & \fullOpen & \fullOpen & \fullFilled & \fullFilled & \fullFilled & \fullOpen & \fullOpen & \fullFilled & \fullFilled & \fullOpen & \fullFilled & \fullFilled &  \\
 & T1ce & \fullOpen & \fullFilled & \fullOpen & \fullOpen & \fullFilled & \fullFilled & \fullOpen & \fullOpen & \fullOpen & \fullFilled & \fullFilled & \fullOpen & \fullFilled & \fullFilled & \fullFilled &  \\
 & T2 & \fullFilled & \fullOpen & \fullOpen & \fullOpen & \fullFilled & \fullOpen & \fullOpen & \fullFilled & \fullFilled & \fullOpen & \fullOpen & \fullFilled & \fullFilled & \fullFilled & \fullFilled &  \\
\midrule
\fullSpan{15}{\textbf{WT}} & \smash{RFNet} & 68.26 & 59.03 & 60.43 & 77.20 & 72.66 & 64.21 & 79.34 & 72.33 & 79.41 & 79.83 & 80.55 & 80.36 & 81.12 & 73.78 & 81.49 & 74.00 \\
 & \smash{mmFormer} & 68.78 & 61.54 & 61.81 & 78.39 & 72.15 & 65.46 & 79.35 & 71.70 & 80.01 & 80.41 & 80.59 & 80.18 & 81.28 & 72.83 & 81.21 & 74.38 \\
 & \smash{M$^{3}$AE} & 65.15 & 57.55 & 58.48 & 76.52 & 69.02 & 60.92 & 78.07 & 68.77 & 78.08 & 79.06 & 79.23 & 78.75 & 79.74 & 70.06 & 80.00 & 71.96 \\
 & \smash{M$^{2}$FTrans} & 69.33 & 60.88 & 61.97 & 78.29 & 72.30 & 65.24 & 79.45 & 71.89 & 79.84 & 80.11 & 80.55 & 80.06 & 81.01 & 73.06 & 81.09 & 74.34 \\
\bottomrule
\end{tabular}
\endgroup
\par\vspace{2pt}
\parbox{\linewidth}{\scriptsize\raggedright \textit{Note.} Available and missing modalities are denoted by \fullFilled{} and \fullOpen{}, respectively. \fullSwatch{fullBest}, \fullSwatch{fullSecond}, and \fullSwatch{fullThird} indicate the first-, second-, and third-best results, respectively. Avg. denotes the mean IoU across all 15 modality combinations.}
\end{minipage}\par
\endgroup
}
\suppTablePage{\pdfbookmark[2]{IoU: BraTS-2025-MET}{supp-iou-brats-2025-met}}{%
\begingroup
\noindent\begin{minipage}{\linewidth}
\suppTableCaptionType
\caption{\textbf{Performance comparison (IoU /\%) on BraTS-2025-MET}}
\label{tab:supp-full-iou-brats-2025-met-all}
\vspace{-10pt}
\centering
\begingroup
\fontsize{7.5}{8.1}\selectfont
\setlength{\tabcolsep}{1.6pt}
\renewcommand{\arraystretch}{1.04}
\setlength{\aboverulesep}{0.6pt}\setlength{\belowrulesep}{0.6pt}
\newcommand{\fullResultWidth}{\dimexpr(\linewidth-26pt-63pt-36\tabcolsep-3\arrayrulewidth)/16\relax}
\begin{tabular}{>{\centering\arraybackslash}m{26pt}|>{\centering\arraybackslash}m{63pt}|*{15}{>{\centering\arraybackslash}m{\fullResultWidth}}|>{\centering\arraybackslash}m{\fullResultWidth}}
\toprule
\fullSpan{4}{\textbf{Region}} & FLAIR & \fullOpen & \fullOpen & \fullOpen & \fullFilled & \fullOpen & \fullOpen & \fullFilled & \fullOpen & \fullFilled & \fullFilled & \fullFilled & \fullFilled & \fullFilled & \fullOpen & \fullFilled & \fullSpan{4}{\textbf{Avg.}} \\
 & T1 & \fullOpen & \fullOpen & \fullFilled & \fullOpen & \fullOpen & \fullFilled & \fullFilled & \fullFilled & \fullOpen & \fullOpen & \fullFilled & \fullFilled & \fullOpen & \fullFilled & \fullFilled &  \\
 & T1ce & \fullOpen & \fullFilled & \fullOpen & \fullOpen & \fullFilled & \fullFilled & \fullOpen & \fullOpen & \fullOpen & \fullFilled & \fullFilled & \fullOpen & \fullFilled & \fullFilled & \fullFilled &  \\
 & T2 & \fullFilled & \fullOpen & \fullOpen & \fullOpen & \fullFilled & \fullOpen & \fullOpen & \fullFilled & \fullFilled & \fullOpen & \fullOpen & \fullFilled & \fullFilled & \fullFilled & \fullFilled &  \\
\midrule
\fullSpan{15}{\textbf{WT}} & \smash{RFNet} & 32.94 & 42.21 & 26.59 & 45.01 & 47.70 & 46.11 & 46.36 & 36.50 & 46.80 & 57.88 & 57.87 & 48.16 & 57.19 & 49.32 & 57.08 & 46.52 \\
 & \smash{mmFormer} & 33.52 & 41.93 & 26.31 & 46.64 & 47.39 & 44.77 & 46.93 & 36.56 & 47.93 & 57.27 & 57.63 & 48.02 & 57.77 & 49.75 & 57.91 & 46.69 \\
 & \smash{M$^{3}$AE} & 29.22 & 40.87 & 22.62 & 43.81 & 46.93 & 43.17 & 45.52 & 34.62 & 45.36 & 56.05 & 56.34 & 46.41 & 56.32 & 49.00 & 56.89 & 44.87 \\
 & \smash{M$^{2}$FTrans} & 35.19 & 42.84 & 26.83 & 45.56 & 49.87 & 45.28 & 46.28 & 37.91 & 46.94 & 58.29 & 58.31 & 47.32 & 58.91 & 50.34 & 58.45 & 47.22 \\
\bottomrule
\end{tabular}
\endgroup
\par\vspace{2pt}
\parbox{\linewidth}{\scriptsize\raggedright \textit{Note.} Available and missing modalities are denoted by \fullFilled{} and \fullOpen{}, respectively. \fullSwatch{fullBest}, \fullSwatch{fullSecond}, and \fullSwatch{fullThird} indicate the first-, second-, and third-best results, respectively. Avg. denotes the mean IoU across all 15 modality combinations.}
\end{minipage}\par
\endgroup
}
\suppTablePage{\pdfbookmark[2]{IoU: Multi-tumor summary and pooled combinations}{supp-iou-goat-pooled}}{%
\par\noindent\begin{minipage}{\linewidth}
\suppTableCaptionType
\caption{\textbf{Performance comparison (IoU /\%) for multi-tumor segmentation and external generalization}}
\label{tab:supp-summary-iou-goat}
\vspace{-5pt}
\centering
\begingroup
\fontsize{8}{9.3}\selectfont
\renewcommand{\arraystretch}{1.04}
\setlength{\tabcolsep}{1.6pt}
\setlength{\aboverulesep}{1pt}\setlength{\belowrulesep}{1pt}
\newcommand{\SummaryWidth}{\dimexpr(\linewidth-78pt-34\tabcolsep-6\arrayrulewidth)/16\relax}
\begin{tabular}{>{\centering\arraybackslash}m{78pt}|*{3}{>{\centering\arraybackslash}m{\SummaryWidth}}|*{3}{>{\centering\arraybackslash}m{\SummaryWidth}}|*{3}{>{\centering\arraybackslash}m{\SummaryWidth}}|*{3}{>{\centering\arraybackslash}m{\SummaryWidth}}|*{3}{>{\centering\arraybackslash}m{\SummaryWidth}}|>{\centering\arraybackslash}m{\SummaryWidth}}
\toprule[1pt]
\SummarySpan{\textbf{Method}} & \multicolumn{3}{c|}{\textbf{GLI}} & \multicolumn{3}{c|}{\textbf{MEN}} & \multicolumn{3}{c|}{\textbf{MET}} & \multicolumn{3}{c|}{\textbf{SSA}} & \multicolumn{3}{c|}{\textbf{UCSF}} & \SummarySpan{\textbf{Avg.}} \\
\cmidrule(lr){2-4}\cmidrule(lr){5-7}\cmidrule(lr){8-10}\cmidrule(lr){11-13}\cmidrule(lr){14-16}
 & \textbf{WT} & \textbf{TC} & \textbf{ET} & \textbf{WT} & \textbf{TC} & \textbf{ET} & \textbf{WT} & \textbf{TC} & \textbf{ET} & \textbf{WT} & \textbf{TC} & \textbf{ET} & \textbf{WT} & \textbf{TC} & \textbf{ET} &  \\
\midrule
RFNet & 80.73 & 74.17 & 61.64 & 40.66 & 39.37 & 37.26 & 44.88 & 40.24 & 34.56 & 77.15 & 61.51 & 51.61 & 79.75 & 48.98 & 45.15 & 54.51 \\
mmFormer & 80.96 & 73.35 & 60.36 & 41.82 & 37.57 & 35.27 & 40.34 & 30.11 & 25.49 & 76.34 & 56.77 & 45.37 & 80.26 & 45.89 & 41.55 & 51.43 \\
M$^{3}$AE & 79.90 & 74.56 & 61.80 & 44.70 & 44.07 & 42.93 & 46.49 & 43.28 & 37.84 & 77.78 & 62.37 & 51.69 & 78.28 & 45.62 & 51.99 & 56.22 \\
M$^{2}$FTrans & 81.07 & 74.17 & 61.54 & 41.98 & 37.41 & 35.64 & 43.19 & 37.18 & 31.63 & 76.50 & 60.18 & 48.67 & 80.11 & 49.46 & 49.19 & 53.86 \\
LS3M & 81.95 & 76.13 & 63.32 & 42.86 & 40.59 & 39.25 & 44.68 & 38.49 & 33.27 & 78.60 & 63.24 & 51.10 & 80.80 & 53.82 & 50.45 & 55.90 \\
IM-Fuse & 79.87 & 72.96 & 57.08 & 40.23 & 37.93 & 34.66 & 40.44 & 29.57 & 24.61 & 74.18 & 54.62 & 42.57 & 78.72 & 49.20 & 46.65 & 50.89 \\
\end{tabular}
\par\vspace{2pt}
\parbox{\linewidth}{\scriptsize\raggedright\textit{Note.} \SummarySwatch{SummaryBestColor}, \SummarySwatch{SummarySecondColor}, and \SummarySwatch{SummaryThirdColor} indicate the first-, second-, and third-best results, respectively. Scores are averaged over all modality combinations.}
\endgroup
\end{minipage}\par
  \par\vspace{12pt}%
\begingroup
\noindent\begin{minipage}{\linewidth}
\suppTableCaptionType
\caption{\textbf{Performance comparison (IoU /\%) on pooled multi-tumor and external generalization scans}}
\label{tab:supp-full-iou-brats-2024-goat-macro}
\vspace{-10pt}
\centering
\begingroup
\fontsize{7.5}{8.1}\selectfont
\setlength{\tabcolsep}{1.6pt}
\renewcommand{\arraystretch}{1.04}
\setlength{\aboverulesep}{0.6pt}\setlength{\belowrulesep}{0.6pt}
\newcommand{\fullResultWidth}{\dimexpr(\linewidth-26pt-63pt-36\tabcolsep-3\arrayrulewidth)/16\relax}
\begin{tabular}{>{\centering\arraybackslash}m{26pt}|>{\centering\arraybackslash}m{63pt}|*{15}{>{\centering\arraybackslash}m{\fullResultWidth}}|>{\centering\arraybackslash}m{\fullResultWidth}}
\toprule
\fullSpan{4}{\textbf{Region}} & FLAIR & \fullOpen & \fullOpen & \fullOpen & \fullFilled & \fullOpen & \fullOpen & \fullFilled & \fullOpen & \fullFilled & \fullFilled & \fullFilled & \fullFilled & \fullFilled & \fullOpen & \fullFilled & \fullSpan{4}{\textbf{Avg.}} \\
 & T1 & \fullOpen & \fullOpen & \fullFilled & \fullOpen & \fullOpen & \fullFilled & \fullFilled & \fullFilled & \fullOpen & \fullOpen & \fullFilled & \fullFilled & \fullOpen & \fullFilled & \fullFilled &  \\
 & T1ce & \fullOpen & \fullFilled & \fullOpen & \fullOpen & \fullFilled & \fullFilled & \fullOpen & \fullOpen & \fullOpen & \fullFilled & \fullFilled & \fullOpen & \fullFilled & \fullFilled & \fullFilled &  \\
 & T2 & \fullFilled & \fullOpen & \fullOpen & \fullOpen & \fullFilled & \fullOpen & \fullOpen & \fullFilled & \fullFilled & \fullOpen & \fullOpen & \fullFilled & \fullFilled & \fullFilled & \fullFilled &  \\
\midrule
\fullSpan{15}{\textbf{WT}} & \smash{RFNet} & 76.42 & 64.09 & 64.84 & 80.13 & 79.33 & 69.70 & 82.43 & 78.46 & 82.87 & 83.07 & 83.85 & 83.56 & 84.38 & 80.02 & 84.70 & 78.52 \\
 & \smash{mmFormer} & 76.10 & 65.86 & 67.07 & 80.87 & 78.26 & 70.94 & 82.61 & 77.90 & 83.08 & 82.95 & 83.41 & 83.50 & 84.16 & 78.98 & 84.28 & 78.67 \\
 & \smash{M$^{3}$AE} & 75.54 & 61.57 & 65.34 & 81.26 & 77.27 & 65.29 & 82.45 & 77.64 & 83.24 & 82.78 & 83.38 & 83.37 & 84.36 & 78.24 & 84.58 & 77.75 \\
 & \smash{M$^{2}$FTrans} & 76.14 & 65.92 & 67.01 & 80.94 & 78.90 & 70.88 & 82.63 & 78.04 & 82.83 & 83.02 & 83.61 & 83.45 & 84.07 & 79.38 & 84.21 & 78.73 \\
\bottomrule
\end{tabular}
\endgroup
\par\vspace{2pt}
\parbox{\linewidth}{\scriptsize\raggedright \textit{Note.} For each region and modality combination, scores are averaged equally across all 529 pooled scans from GLI, MEN, MET, SSA, and UCSF. Available and missing modalities are denoted by \fullFilled{} and \fullOpen{}, respectively. \fullSwatch{fullBest}, \fullSwatch{fullSecond}, and \fullSwatch{fullThird} indicate the first-, second-, and third-best results, respectively. Avg. denotes the mean IoU across all 15 modality combinations.}
\end{minipage}\par
\endgroup
}

\suppTablePage{\pdfbookmark[2]{HD95: BraTS summary and BraTS-2023-GLI}{supp-hd95-datasets-2023}}{%
\par\noindent\begin{minipage}{\linewidth}
\suppTableCaptionType
\caption{\textbf{Performance comparison (HD95 /mm) across the BraTS datasets}}
\label{tab:supp-summary-hd95-datasets}
\vspace{-5pt}
\centering
\begingroup
\fontsize{8}{9.3}\selectfont
\renewcommand{\arraystretch}{1.04}
\setlength{\tabcolsep}{1.6pt}
\setlength{\aboverulesep}{1pt}\setlength{\belowrulesep}{1pt}
\newcommand{\SummaryWidth}{\dimexpr(\linewidth-78pt-34\tabcolsep-3\arrayrulewidth)/16\relax}
\begin{tabular}{>{\centering\arraybackslash}m{78pt}|*{4}{>{\centering\arraybackslash}m{\SummaryWidth}}|*{7}{>{\centering\arraybackslash}m{\SummaryWidth}}|*{5}{>{\centering\arraybackslash}m{\SummaryWidth}}}
\toprule[1pt]
\SummarySpan{\textbf{Method}} & \multicolumn{4}{c|}{\textbf{BraTS-2023-GLI}} & \multicolumn{7}{c|}{\textbf{BraTS-2024-GLI}} & \multicolumn{5}{c}{\textbf{BraTS-2025-MET}} \\
\cmidrule(lr){2-5}\cmidrule(lr){6-12}\cmidrule(lr){13-17}
 & \textbf{WT} & \textbf{TC} & \textbf{ET} & \textbf{Avg.} & \textbf{WT} & \textbf{TC} & \textbf{ET} & \textbf{RC} & \textbf{NETC} & \textbf{SNFH} & \textbf{Avg.} & \textbf{WT} & \textbf{TC} & \textbf{ET} & \textbf{RC} & \textbf{Avg.} \\
\midrule
RFNet & 21.52 & 43.23 & 42.70 & 35.82 & 14.80 & 75.39 & 73.85 & 53.04 & 57.01 & 14.81 & 48.15 & 72.44 & 91.09 & 91.21 & 100.77 & 88.88 \\
mmFormer & 17.60 & 38.19 & 39.00 & 31.59 & 10.52 & 51.59 & 50.04 & 43.22 & 44.04 & 10.73 & 35.03 & 77.36 & 93.61 & 93.94 & 49.92 & 78.70 \\
M$^{3}$AE & 8.41 & 13.01 & 18.34 & 13.26 & 14.44 & 84.53 & 83.49 & 52.26 & 76.76 & 14.33 & 54.30 & 75.74 & 94.78 & 95.35 & 134.43 & 100.08 \\
M$^{2}$FTrans & 10.97 & 26.75 & 31.59 & 23.10 & 12.46 & 60.46 & 58.14 & 45.63 & 50.91 & 12.70 & 40.05 & 73.67 & 83.22 & 82.79 & 61.24 & 75.23 \\
LS3M & 10.54 & 21.64 & 26.26 & 19.48 & 13.38 & 68.85 & 66.79 & 47.82 & 51.04 & 13.51 & 43.57 & 80.90 & 103.35 & 103.06 & 93.89 & 95.30 \\
IM-Fuse & 11.61 & 27.42 & 31.27 & 23.43 & 11.67 & 52.24 & 50.63 & 46.23 & 43.95 & 11.89 & 36.10 & 82.86 & 96.43 & 96.01 & 35.14 & 77.61 \\
\end{tabular}
\par\vspace{2pt}
\parbox{\linewidth}{\scriptsize\raggedright\textit{Note.} \SummarySwatch{SummaryBestColor}, \SummarySwatch{SummarySecondColor}, and \SummarySwatch{SummaryThirdColor} indicate the first-, second-, and third-best results, respectively. Scores are averaged over all modality combinations. Avg. is the mean across regions. Lower values are better.}
\endgroup
\end{minipage}\par
  \par\vspace{12pt}%
\begingroup
\noindent\begin{minipage}{\linewidth}
\suppTableCaptionType
\caption{\textbf{Performance comparison (HD95 /mm) on BraTS-2023-GLI}}
\label{tab:supp-full-hd95-brats-2023-gli-all}
\vspace{-10pt}
\centering
\begingroup
\fontsize{7.5}{8.1}\selectfont
\setlength{\tabcolsep}{1.6pt}
\renewcommand{\arraystretch}{1.04}
\setlength{\aboverulesep}{0.6pt}\setlength{\belowrulesep}{0.6pt}
\newcommand{\fullResultWidth}{\dimexpr(\linewidth-26pt-63pt-36\tabcolsep-3\arrayrulewidth)/16\relax}
\begin{tabular}{>{\centering\arraybackslash}m{26pt}|>{\centering\arraybackslash}m{63pt}|*{15}{>{\centering\arraybackslash}m{\fullResultWidth}}|>{\centering\arraybackslash}m{\fullResultWidth}}
\toprule
\fullSpan{4}{\textbf{Region}} & FLAIR & \fullOpen & \fullOpen & \fullOpen & \fullFilled & \fullOpen & \fullOpen & \fullFilled & \fullOpen & \fullFilled & \fullFilled & \fullFilled & \fullFilled & \fullFilled & \fullOpen & \fullFilled & \fullSpan{4}{\textbf{Avg.}} \\
 & T1 & \fullOpen & \fullOpen & \fullFilled & \fullOpen & \fullOpen & \fullFilled & \fullFilled & \fullFilled & \fullOpen & \fullOpen & \fullFilled & \fullFilled & \fullOpen & \fullFilled & \fullFilled &  \\
 & T1ce & \fullOpen & \fullFilled & \fullOpen & \fullOpen & \fullFilled & \fullFilled & \fullOpen & \fullOpen & \fullOpen & \fullFilled & \fullFilled & \fullOpen & \fullFilled & \fullFilled & \fullFilled &  \\
 & T2 & \fullFilled & \fullOpen & \fullOpen & \fullOpen & \fullFilled & \fullOpen & \fullOpen & \fullFilled & \fullFilled & \fullOpen & \fullOpen & \fullFilled & \fullFilled & \fullFilled & \fullFilled &  \\
\midrule
\fullSpan{15}{\textbf{WT}} & \smash{RFNet} & 31.56 & 28.14 & 26.56 & 22.29 & 24.25 & 24.18 & 14.15 & 22.43 & 20.55 & 17.93 & 14.97 & 16.41 & 18.33 & 23.99 & 17.07 & 21.52 \\
 & \smash{mmFormer} & 19.73 & 31.79 & 22.37 & 22.04 & 18.54 & 21.52 & 12.85 & 16.93 & 12.53 & 10.96 & 12.88 & 11.37 & 13.64 & 20.13 & 16.65 & 17.60 \\
 & \smash{M$^{3}$AE} & 8.58 & 14.69 & 14.69 & 8.58 & 8.37 & 11.99 & 6.37 & 8.78 & 6.22 & \fullThird{5.59} & 5.80 & 6.49 & 5.71 & 8.21 & 6.15 & 8.41 \\
 & \smash{M$^{2}$FTrans} & 13.69 & 16.53 & 19.30 & 11.59 & 9.60 & 14.28 & 7.99 & 9.48 & 8.57 & 8.89 & 9.12 & 7.84 & 9.29 & 9.58 & 8.86 & 10.97 \\
\bottomrule
\end{tabular}
\endgroup
\par\vspace{2pt}
\parbox{\linewidth}{\scriptsize\raggedright \textit{Note.} Available and missing modalities are denoted by \fullFilled{} and \fullOpen{}, respectively. \fullSwatch{fullBest}, \fullSwatch{fullSecond}, and \fullSwatch{fullThird} indicate the first-, second-, and third-best results, respectively. Avg. denotes the mean HD95 across all 15 modality combinations. Lower values are better.}
\end{minipage}\par
\endgroup
}
\suppTablePage{\pdfbookmark[2]{HD95: BraTS-2024-GLI}{supp-hd95-brats-2024-gli}}{%
\begingroup
\noindent\begin{minipage}{\linewidth}
\suppTableCaptionType
\caption{\textbf{Performance comparison (HD95 /mm) on BraTS-2024-GLI}}
\label{tab:supp-full-hd95-brats-2024-gli-all}
\vspace{-10pt}
\centering
\begingroup
\fontsize{7.0}{7.1}\selectfont
\setlength{\tabcolsep}{1.6pt}
\renewcommand{\arraystretch}{0.98}
\setlength{\aboverulesep}{0.6pt}\setlength{\belowrulesep}{0.6pt}
\newcommand{\fullResultWidth}{\dimexpr(\linewidth-24pt-63pt-36\tabcolsep-3\arrayrulewidth)/16\relax}
\begin{tabular}{>{\centering\arraybackslash}m{24pt}|>{\centering\arraybackslash}m{63pt}|*{15}{>{\centering\arraybackslash}m{\fullResultWidth}}|>{\centering\arraybackslash}m{\fullResultWidth}}
\toprule
\fullSpan{4}{\textbf{Region}} & FLAIR & \fullOpen & \fullOpen & \fullOpen & \fullFilled & \fullOpen & \fullOpen & \fullFilled & \fullOpen & \fullFilled & \fullFilled & \fullFilled & \fullFilled & \fullFilled & \fullOpen & \fullFilled & \fullSpan{4}{\textbf{Avg.}} \\
 & T1 & \fullOpen & \fullOpen & \fullFilled & \fullOpen & \fullOpen & \fullFilled & \fullFilled & \fullFilled & \fullOpen & \fullOpen & \fullFilled & \fullFilled & \fullOpen & \fullFilled & \fullFilled &  \\
 & T1ce & \fullOpen & \fullFilled & \fullOpen & \fullOpen & \fullFilled & \fullFilled & \fullOpen & \fullOpen & \fullOpen & \fullFilled & \fullFilled & \fullOpen & \fullFilled & \fullFilled & \fullFilled &  \\
 & T2 & \fullFilled & \fullOpen & \fullOpen & \fullOpen & \fullFilled & \fullOpen & \fullOpen & \fullFilled & \fullFilled & \fullOpen & \fullOpen & \fullFilled & \fullFilled & \fullFilled & \fullFilled &  \\
\midrule
\fullSpan{15}{\textbf{WT}} & \smash{RFNet} & 15.92 & 19.51 & 21.96 & 17.90 & 13.74 & 15.91 & 13.00 & 13.97 & 13.42 & 13.28 & 12.11 & 12.80 & 12.39 & 13.75 & 12.38 & 14.80 \\
 & \smash{mmFormer} & 13.68 & 14.45 & 14.87 & 9.06 & 11.56 & 13.72 & 9.06 & 12.13 & \fullFirst{7.62} & 8.65 & 8.49 & 8.59 & \fullFirst{7.59} & 10.14 & \fullSecond{8.14} & 10.52 \\
 & \smash{M$^{3}$AE} & 14.45 & 20.22 & 19.06 & 12.53 & 14.01 & 18.80 & 14.09 & 14.79 & 13.11 & 11.24 & 12.52 & 13.20 & 11.75 & 14.31 & 12.54 & 14.44 \\
 & \smash{M$^{2}$FTrans} & 13.33 & 15.69 & 18.29 & 13.13 & 11.78 & 14.75 & 11.48 & 13.11 & 11.48 & 9.89 & 10.02 & 11.33 & 9.64 & 12.59 & 10.48 & 12.46 \\
\bottomrule
\end{tabular}
\endgroup
\par\vspace{2pt}
\parbox{\linewidth}{\scriptsize\raggedright \textit{Note.} Available and missing modalities are denoted by \fullFilled{} and \fullOpen{}, respectively. \fullSwatch{fullBest}, \fullSwatch{fullSecond}, and \fullSwatch{fullThird} indicate the first-, second-, and third-best results, respectively. Avg. denotes the mean HD95 across all 15 modality combinations. Lower values are better.}
\end{minipage}\par
\endgroup
}
\suppTablePage{\pdfbookmark[2]{HD95: BraTS-2025-GLI}{supp-hd95-brats-2025-gli}}{%
\begingroup
\noindent\begin{minipage}{\linewidth}
\suppTableCaptionType
\caption{\textbf{Performance comparison (HD95 /mm) on BraTS-2025-GLI}}
\label{tab:supp-full-hd95-brats-2025-gli-all}
\vspace{-10pt}
\centering
\begingroup
\fontsize{7.0}{7.1}\selectfont
\setlength{\tabcolsep}{1.6pt}
\renewcommand{\arraystretch}{0.98}
\setlength{\aboverulesep}{0.6pt}\setlength{\belowrulesep}{0.6pt}
\newcommand{\fullResultWidth}{\dimexpr(\linewidth-24pt-63pt-36\tabcolsep-3\arrayrulewidth)/16\relax}
\begin{tabular}{>{\centering\arraybackslash}m{24pt}|>{\centering\arraybackslash}m{63pt}|*{15}{>{\centering\arraybackslash}m{\fullResultWidth}}|>{\centering\arraybackslash}m{\fullResultWidth}}
\toprule
\fullSpan{4}{\textbf{Region}} & FLAIR & \fullOpen & \fullOpen & \fullOpen & \fullFilled & \fullOpen & \fullOpen & \fullFilled & \fullOpen & \fullFilled & \fullFilled & \fullFilled & \fullFilled & \fullFilled & \fullOpen & \fullFilled & \fullSpan{4}{\textbf{Avg.}} \\
 & T1 & \fullOpen & \fullOpen & \fullFilled & \fullOpen & \fullOpen & \fullFilled & \fullFilled & \fullFilled & \fullOpen & \fullOpen & \fullFilled & \fullFilled & \fullOpen & \fullFilled & \fullFilled &  \\
 & T1ce & \fullOpen & \fullFilled & \fullOpen & \fullOpen & \fullFilled & \fullFilled & \fullOpen & \fullOpen & \fullOpen & \fullFilled & \fullFilled & \fullOpen & \fullFilled & \fullFilled & \fullFilled &  \\
 & T2 & \fullFilled & \fullOpen & \fullOpen & \fullOpen & \fullFilled & \fullOpen & \fullOpen & \fullFilled & \fullFilled & \fullOpen & \fullOpen & \fullFilled & \fullFilled & \fullFilled & \fullFilled &  \\
\midrule
\fullSpan{15}{\textbf{WT}} & \smash{RFNet} & 22.07 & 21.47 & 21.93 & 13.61 & 15.32 & 16.72 & 12.02 & 15.26 & 12.48 & 11.27 & 11.12 & 11.05 & 11.74 & 13.74 & 10.41 & 14.68 \\
 & \smash{mmFormer} & 13.46 & 16.61 & 17.34 & 9.56 & 10.59 & 14.70 & 9.35 & 11.02 & 9.03 & 7.94 & 7.61 & 8.47 & 7.31 & 10.47 & 7.40 & 10.72 \\
 & \smash{M$^{3}$AE} & 14.81 & 18.05 & 20.76 & 10.99 & 12.58 & 16.78 & 9.87 & 13.62 & 10.60 & 9.21 & 8.39 & 9.56 & 8.96 & 11.83 & 8.36 & 12.29 \\
 & \smash{M$^{2}$FTrans} & 13.76 & 20.84 & 18.11 & 11.24 & 11.43 & 16.67 & 9.94 & 11.61 & 9.09 & 9.37 & 9.22 & 8.61 & 8.76 & 10.96 & 8.69 & 11.89 \\
\bottomrule
\end{tabular}
\endgroup
\par\vspace{2pt}
\parbox{\linewidth}{\scriptsize\raggedright \textit{Note.} Available and missing modalities are denoted by \fullFilled{} and \fullOpen{}, respectively. \fullSwatch{fullBest}, \fullSwatch{fullSecond}, and \fullSwatch{fullThird} indicate the first-, second-, and third-best results, respectively. Avg. denotes the mean HD95 across all 15 modality combinations. Lower values are better.}
\end{minipage}\par
\endgroup
}
\suppTablePage{\pdfbookmark[2]{HD95: BraTS-2025-MET}{supp-hd95-brats-2025-met}}{%
\begingroup
\noindent\begin{minipage}{\linewidth}
\suppTableCaptionType
\caption{\textbf{Performance comparison (HD95 /mm) on BraTS-2025-MET}}
\label{tab:supp-full-hd95-brats-2025-met-all}
\vspace{-10pt}
\centering
\begingroup
\fontsize{7.5}{8.1}\selectfont
\setlength{\tabcolsep}{1.6pt}
\renewcommand{\arraystretch}{1.04}
\setlength{\aboverulesep}{0.6pt}\setlength{\belowrulesep}{0.6pt}
\newcommand{\fullResultWidth}{\dimexpr(\linewidth-26pt-63pt-36\tabcolsep-3\arrayrulewidth)/16\relax}
\begin{tabular}{>{\centering\arraybackslash}m{26pt}|>{\centering\arraybackslash}m{63pt}|*{15}{>{\centering\arraybackslash}m{\fullResultWidth}}|>{\centering\arraybackslash}m{\fullResultWidth}}
\toprule
\fullSpan{4}{\textbf{Region}} & FLAIR & \fullOpen & \fullOpen & \fullOpen & \fullFilled & \fullOpen & \fullOpen & \fullFilled & \fullOpen & \fullFilled & \fullFilled & \fullFilled & \fullFilled & \fullFilled & \fullOpen & \fullFilled & \fullSpan{4}{\textbf{Avg.}} \\
 & T1 & \fullOpen & \fullOpen & \fullFilled & \fullOpen & \fullOpen & \fullFilled & \fullFilled & \fullFilled & \fullOpen & \fullOpen & \fullFilled & \fullFilled & \fullOpen & \fullFilled & \fullFilled &  \\
 & T1ce & \fullOpen & \fullFilled & \fullOpen & \fullOpen & \fullFilled & \fullFilled & \fullOpen & \fullOpen & \fullOpen & \fullFilled & \fullFilled & \fullOpen & \fullFilled & \fullFilled & \fullFilled &  \\
 & T2 & \fullFilled & \fullOpen & \fullOpen & \fullOpen & \fullFilled & \fullOpen & \fullOpen & \fullFilled & \fullFilled & \fullOpen & \fullOpen & \fullFilled & \fullFilled & \fullFilled & \fullFilled &  \\
\midrule
\fullSpan{15}{\textbf{WT}} & \smash{RFNet} & 118.42 & 44.40 & 136.01 & 94.28 & 49.32 & 41.72 & 92.31 & 109.98 & 94.59 & 43.45 & 40.69 & 89.88 & 44.53 & 44.50 & 42.58 & 72.44 \\
 & \smash{mmFormer} & 133.10 & 50.77 & 144.55 & 91.72 & 53.64 & 48.55 & 93.10 & 119.97 & 93.91 & 48.03 & 46.72 & 91.54 & 48.36 & 48.44 & 47.96 & 77.36 \\
 & \smash{M$^{3}$AE} & 135.90 & 50.83 & 141.46 & 94.71 & 49.59 & 47.05 & 90.53 & 114.55 & 88.68 & 45.94 & 46.07 & 90.34 & 47.66 & 45.62 & 47.22 & 75.74 \\
 & \smash{M$^{2}$FTrans} & 125.97 & 44.51 & 135.41 & 93.93 & 48.37 & 42.68 & 92.51 & 113.25 & 95.07 & 41.88 & 41.45 & 92.82 & 44.08 & 47.39 & 45.72 & 73.67 \\
\bottomrule
\end{tabular}
\endgroup
\par\vspace{2pt}
\parbox{\linewidth}{\scriptsize\raggedright \textit{Note.} Available and missing modalities are denoted by \fullFilled{} and \fullOpen{}, respectively. \fullSwatch{fullBest}, \fullSwatch{fullSecond}, and \fullSwatch{fullThird} indicate the first-, second-, and third-best results, respectively. Avg. denotes the mean HD95 across all 15 modality combinations. Lower values are better.}
\end{minipage}\par
\endgroup
}
\suppTablePage{\pdfbookmark[2]{HD95: Multi-tumor summary and pooled combinations}{supp-hd95-goat-pooled}}{%
\par\noindent\begin{minipage}{\linewidth}
    \suppTableCaptionType
    \caption{\textbf{Performance comparison (HD95 /mm) for multi-tumor segmentation and external generalization}}
    \label{tab:supp-summary-hd95-goat}
    \vspace{-5pt}
    \centering
    \begingroup
        \fontsize{8}{9.3}\selectfont
    \renewcommand{\arraystretch}{1.04}
    \setlength{\tabcolsep}{1.6pt}
    \setlength{\aboverulesep}{1pt}\setlength{\belowrulesep}{1pt}
    \newcommand{\SummaryWidth}{\dimexpr(\linewidth-78pt-34\tabcolsep-6\arrayrulewidth)/16\relax}
\begin{tabular}{>{\centering\arraybackslash}m{78pt}|*{3}{>{\centering\arraybackslash}m{\SummaryWidth}}|*{3}{>{\centering\arraybackslash}m{\SummaryWidth}}|*{3}{>{\centering\arraybackslash}m{\SummaryWidth}}|*{3}{>{\centering\arraybackslash}m{\SummaryWidth}}|*{3}{>{\centering\arraybackslash}m{\SummaryWidth}}|>{\centering\arraybackslash}m{\SummaryWidth}}
        \toprule[1pt]
        \SummarySpan{\textbf{Method}} & \multicolumn{3}{c|}{\textbf{GLI}} & \multicolumn{3}{c|}{\textbf{MEN}} & \multicolumn{3}{c|}{\textbf{MET}} & \multicolumn{3}{c|}{\textbf{SSA}} & \multicolumn{3}{c|}{\textbf{UCSF}} & \SummarySpan{\textbf{Avg.}}                                                                                                                                                                                                                                               \\
        \cmidrule(lr){2-4}\cmidrule(lr){5-7}\cmidrule(lr){8-10}\cmidrule(lr){11-13}\cmidrule(lr){14-16}
                                      & \textbf{WT}                       & \textbf{TC}                       & \textbf{ET}                       & \textbf{WT}                       & \textbf{TC}                        & \textbf{ET}                 & \textbf{WT}           & \textbf{TC}           & \textbf{ET}           & \textbf{WT}          & \textbf{TC}           & \textbf{ET}           & \textbf{WT}          & \textbf{TC}           & \textbf{ET}           &                       \\
        \midrule
        RFNet                         & 10.56                             & 13.28                             & 16.83                             & 125.33                            & 138.02                             & 137.65                      & 77.13                 & 96.32                 & 95.16                 & 16.11                & 18.71                 & 17.41                 & 13.05                & 91.57                 & 86.74                 & 63.59                 \\
\end{tabular}
    \par\vspace{2pt}
    \parbox{\linewidth}{\scriptsize\raggedright\textit{Note.} \SummarySwatch{SummaryBestColor}, \SummarySwatch{SummarySecondColor}, and \SummarySwatch{SummaryThirdColor} indicate the first-, second-, and third-best results, respectively. Scores are averaged over all modality combinations.}
    \endgroup
\end{minipage}\par
  \par\vspace{12pt}%
\begingroup
\noindent\begin{minipage}{\linewidth}
\suppTableCaptionType
\caption{\textbf{Performance comparison (HD95 /mm) on pooled multi-tumor and external generalization scans}}
\label{tab:supp-full-hd95-brats-2024-goat-macro}
\vspace{-10pt}
\centering
\begingroup
\fontsize{7.5}{8.1}\selectfont
\setlength{\tabcolsep}{1.6pt}
\renewcommand{\arraystretch}{1.04}
\setlength{\aboverulesep}{0.6pt}\setlength{\belowrulesep}{0.6pt}
\newcommand{\fullResultWidth}{\dimexpr(\linewidth-26pt-63pt-36\tabcolsep-3\arrayrulewidth)/16\relax}

\endgroup
\par\vspace{2pt}
\parbox{\linewidth}{\scriptsize\raggedright \textit{Note.} For each region and modality combination, scores are averaged equally across all 529 pooled scans from GLI, MEN, MET, SSA, and UCSF. Available and missing modalities are denoted by \fullFilled{} and \fullOpen{}, respectively. \fullSwatch{fullBest}, \fullSwatch{fullSecond}, and \fullSwatch{fullThird} indicate the first-, second-, and third-best results, respectively. Avg. denotes the mean HD95 across all 15 modality combinations. Lower values are better.}
\end{minipage}\par
\endgroup
}

\end{document}